\documentclass[12pt,a4wide]{article}

\usepackage[letterpaper, left=1truein, right=1truein, top = 1truein, bottom = 1truein]{geometry}
\usepackage{extarrows}

\usepackage{amsmath}
\allowdisplaybreaks

\usepackage{amssymb, amsfonts, enumerate,amsbsy, amsthm, epsfig, graphicx,rotating}
\usepackage{mathtools,bm}
\usepackage[usenames]{color}
\usepackage{enumerate,enumitem}
\usepackage{setspace}
\RequirePackage[hidelinks]{hyperref}
\usepackage{natbib}
\usepackage[normalem]{ulem}
\usepackage{multirow,booktabs}
 \usepackage{fancyhdr}
\usepackage{tabularx}
\usepackage{tabulary}
\usepackage{ragged2e}
\newcolumntype{C}{>{\Centering\arraybackslash}X} %

\usepackage[table]{xcolor}

\usepackage{caption}
\usepackage{subcaption}

\usepackage{algcompatible}
\usepackage{algorithm}

\usepackage{etoolbox}
\usepackage{enumerate}

\usepackage{threeparttablex}
\usepackage{longtable}

\makeatletter
\newcommand\fs@myruledtop{\def\@fs@cfont{\bfseries}\let\@fs@capt\floatc@ruled
  \def\@fs@pre{\hrule height.8pt depth0pt \kern2pt}%
  \def\@fs@post{\kern2pt}%
  \def\@fs@mid{\kern2pt\hrule\kern2pt}%
  \let\@fs@iftopcapt\iftrue}
\newcommand\fs@myruledbottom{\def\@fs@cfont{\bfseries}\let\@fs@capt\floatc@ruled
  \def\@fs@pre{\kern2pt}%
  \def\@fs@post{\kern2pt\hrule\relax}%
  \def\@fs@mid{}%
  \let\@fs@iftopcapt\iftrue}
\makeatother

\newif\ifalgobreak
\newif\ifalgobreaksecond

\AtBeginEnvironment{algorithm}{
\ifalgobreak
  \floatstyle{myruledtop}
  \restylefloat{algorithm}
\fi
\ifalgobreaksecond
  \floatstyle{myruledbottom}
  \restylefloat{algorithm}
\else
\fi
}

\AfterEndEnvironment{algorithm}{%
  \algobreakfalse\algobreaksecondfalse
  \floatstyle{ruled}
  \restylefloat{algorithm}%
}

\usepackage{url}

\label{equation notation}
\numberwithin{equation}{section}
\def\be{\begin{equation}}
\def\ee{\end{equation}}
\def\bea{\begin{eqnarray}}
\def\eea{\end{eqnarray}}
\def\bd{\begin{displaymath}}
\def\ed{\end{displaymath}}
\def\bda{\begin{eqnarray*}}
\def\eda{\end{eqnarray*}}

\newcommand{\beq}{\begin{eqnarray*}}
\newcommand{\eeq}{\end{eqnarray*}}

\newcommand{\beqn}{\begin{eqnarray}}
\newcommand{\eeqn}{\end{eqnarray}}

\def\bsm{\begin{small}}
\def\esm{\end{small}}

\usepackage{pgfplots}
\usepackage{tikz}
\usetikzlibrary{patterns,arrows, decorations.markings, arrows.meta, decorations.pathmorphing}
\usepgfplotslibrary{fillbetween}

\label{parenthesis notation}
 \def\lsk{\left(}
\def\rsk{\right)}
\def\lbk{\left \{ }
\def\rbk{\right \} }

\def\t0{\theta_0}

\def\ha1{\hat \beta_1}

\newcommand{\bone}{\mbox{\bf 1}}

\def\bnt{\begin{enumerate}}
\def\ent{\end{enumerate}}
\def\T{{ \mathrm{\scriptscriptstyle T} }}

\def\bsc{\begin{scriptsize}}
\def\esc{\end{scriptsize}}

\label{theorem notation}
\newtheorem{theorem}{Theorem}[section]
\newtheorem{lemma}{Lemma}[section]

\newtheorem{definition}{Definition}[section]
\newtheorem{as}{Condition}[section]

\newtheorem{proposition}{Proposition}[section]

\makeatletter
\newcommand{\figcaption}{\def\@captype{figure}\caption}
\newcommand{\tabcaption}{\def\@captype{table}\caption}
\makeatother

\newcommand{\diag}{{\rm diag}}

\newcommand{\tr}{\mbox{tr}}

\label{Var notation}
\newcommand{\var}{\mbox{$\mathrm{Var}$}}

\newcommand{\cov}{{\rm \mathbb{C}ov}}

\newcommand{\e}{\mathbb{E}}
\newcommand{\p}{\mathbb{P}}

\newcommand{\mI}{{\mathbb I}}

\label{ABC notation}
\newcommand{\bA}{{\mathbf A}}
\newcommand{\bB}{{\mathbf B}}

\newcommand{\bD}{{\mathbf D}}

\newcommand{\bI}{{\mathbf I}}

\newcommand{\bM}{{\mathbf M}}

\newcommand{\bP}{{\mathbf P}}

\newcommand{\bU}{{\mathbf U}}
\newcommand{\bV}{{\mathbf V}}
\newcommand{\bW}{{\mathbf W}}
\newcommand{\bX}{{\mathbf X}}
\newcommand{\bY}{{\mathbf Y}}
\newcommand{\bZ}{{\mathbf Z}}

\label{abc notation}
\newcommand{\ba}{{\mathbf a}}
\newcommand{\bb}{{\mathbf b}}

\newcommand{\bfe}{{\mathbf e}}

\newcommand{\bs}{{\mathbf s}}

\newcommand{\bu}{{\mathbf u}}

\label{Greek letter notation}

\newcommand{\bdelta} {\boldsymbol{\delta}}

\newcommand{\bepsilon}{\boldsymbol{\varepsilon}}
\newcommand{\bgamma}{\boldsymbol{\gamma}}

\newcommand{\bmu} {\boldsymbol{{\mathbf \mu}}}
\newcommand{\bzeta} {\boldsymbol{\zeta}}
\newcommand{\bnu}{\boldsymbol{\nu}}

\newcommand{\bOmega}{\boldsymbol{\Omega}}
\newcommand{\bSigma}{{\mathbf \Sigma}}

\newcommand{\mt}{^{\T}}
\newcommand{\inverse}{^{-1}}

\newcommand{\bzero}{{\mathbf 0}}

\newcommand{\olst}{t_{\mathrm{nr}}}

\newcommand{\lzt}{t_{\mathrm{cr}}}

\newcommand{\convPzero}{o_{\mathbb{P}}(1)}

\newcommand{\R}{\mathbb{R}}
\newcommand{\E}{\mathbb{E}}

\def\T{{ \mathrm{\scriptscriptstyle T} }}

\DeclareMathOperator*{\argmin}{arg\,min}

\newcommand{\Perp}{\perp \! \! \! \perp}

\usepackage{scalerel,stackengine}
\stackMath
\newcommand\reallywidecheck[1]{%
\savestack{\tmpbox}{\stretchto{%
  \scaleto{%
    \scalerel*[\widthof{\ensuremath{#1}}]{\kern-.6pt\bigwedge\kern-.6pt}%
    {\rule[-\textheight/2]{1ex}{\textheight}}%
  }{\textheight}%
}{0.5ex}}%
\stackon[1pt]{#1}{\scalebox{-1}{\tmpbox}}%
}

\makeatletter
\def\@makefnmark{%
  \leavevmode
  \raise.9ex\hbox{\fontsize\sf@size\z@\normalfont\tiny\@thefnmark}}
\makeatother

\makeatletter
    \let\@fnsymbol\@arabic
\makeatother

\makeatletter
\tikzset{
    nomorepostaction/.code=\makeatletter\let\tikz@postactions\pgfutil@empty, %
    my axis/.style={
        postaction={
            decoration={
                markings,
                mark=at position 1 with {
                    \arrow[ultra thick]{latex}
                }
            },
            decorate,
            nomorepostaction
        },
        thin,
        -, %
        every path/.append style=my axis %
    }
}
\makeatother

\begin{document}

\title{Two Routes to Validity: Nonstandard Standard Errors Are More Robust Than We Think\thanks{The authors are listed in alphabetical order. The corresponding authors are Lihua Lei (\mbox{\href{mailto:lihualei@stanford.edu}{lihualei@stanford.edu}}) and Zifeng Zhang (\href{mailto:zifeng.zhang@yale.edu}{zifeng.zhang@yale.edu}). Peng Ding is grateful for the support of NSF DMS-2514234. Lihua Lei is grateful for the support of NSF DMS-2338464.}}

\author{
Peng Ding$^{\S}$, ~Lihua Lei$^{*}$, ~Zifeng Zhang$^{\sharp}$, and Wen Zhou$^{\ddag}$ \\[3ex]
\normalsize  $^{\S}$ Department of Statistics, University of California, Berkeley,\\ \normalsize  Berkeley, CA, U.S.A. \\[0.5ex]
\normalsize  $^{*}$ Stanford Graduate School of Business, Stanford University, Stanford, CA, U.S.A. \\[0.5ex]
\normalsize  $^{\sharp}$ Department of Biostatistics, Yale School of Public Health, Yale University, \\ \normalsize  New Haven, CT, U.S.A. \\[0.5ex]
\normalsize  $^{\ddag}$ Department of Biostatistics, School of Global Public Health, New York University, \\ \normalsize  New York, NY, U.S.A.
}

\date{}
\maketitle

\begin{abstract}
Nonstandard standard errors, a term coined by \cite{angrist2009mostly}, were developed to accommodate heteroskedasticity and dependence in regression errors, yet many works have shown they continue to deliver valid inference without these assumptions when other restrictions are imposed on the regressor of interest, as common in design-based inference. Are these isolated surprises, or do they follow from a general principle? We provide a simple unified explanation for this robustness. Placing model-based and design-based inference in a common framework that does not require the observations to be independent or identically distributed, we establish an approximate symmetry of the regression $t$-statistic in the regressor of interest and the errors after adjusting for additional covariates. This symmetry yields two routes to validity: conditioning on the regressor and restricting the errors, or conditioning on the errors and imposing analogous restrictions on the regressor. We formalize the validity, in the form of asymptotic exactness or conservativeness, for regression $t$-tests with one-way clustered, two-way clustered, temporal HAC, and spatial correlation robust standard errors under parallel low-level assumptions. Importantly, the theoretical symmetry reveals a practical asymmetry: restrictions on unobserved errors are often difficult to justify, whereas the observed regressor and institutional knowledge of its assignment mechanism may offer a more transparent basis for choosing standard errors. We illustrate this alternative route in four applications with clustered, temporal, and spatial dependence.

\end{abstract}

\begin{quote}
\end{quote}

\maketitle

\onehalfspacing

\section{Introduction}
\label{sec: Intro}

\subsection{Nonstandard standard errors in model-based inference}\label{subsec:model-based}

Inference for the linear model has been widely studied over a century.
Almost every modern textbook on statistical inference covers the following model:
\begin{equation}
\bY = \bX \beta + \bZ \bgamma + \bepsilon,
\label{eqn: bY = bX beta + bZ bgamma + beps}
\end{equation}
where $\bY = (Y_1, \dots,Y_n)\mt \in \mathbb{R}^n$ is the outcome vector/dependent variable,
$\bX = (X_1,\dots,X_n)\mt \in \mathbb{R}^n$ is the regressor of primary interest,
$\bZ = (\bZ_1,\dots,\bZ_n)\mt \in \mathbb{R}^{n \times d}$ collects additional covariates/controls including the intercept term, and $\bepsilon = (\epsilon_1,\dots,\epsilon_n)\mt \in \mathbb{R}^n$ is the error term that captures the unexplained variation in the outcome. Under \eqref{eqn: bY = bX beta + bZ bgamma + beps}, $\beta\in \R$ is the primary effect of interest. With the ordinary least squares (OLS) estimator $\hat{\beta}$:
\[(\hat{\beta}, \hat{\gamma}) = \argmin_{\beta\in \R, \gamma\in \R^d} \|\bY - \bX \beta - \bZ \bgamma\|_2^2,\]
where $\|\cdot\|_2$ denotes the $\ell_2$ norm, the goal is to make statistical inference on the unknown true parameter $\beta$.

A common question is to assess if the data provide sufficient statistical evidence that $\beta$ differs from zero, which would indicate a  significant association between the primary variable of interest and the outcome. Intuitively, the assertion can be made if the estimate $\hat{\beta}$ is much larger in magnitude than its ``intended scale" due to chance. Equivalently, we would want to compare a normalized estimate in the form of $\hat{\beta} / \mathrm{se}(\hat{\beta})$ against some predetermined cutoff (e.g. $1.96$ or other quantiles of the standard normal distribution $N(0,1)$). Often, the normalizer is a \emph{standard error}, which intends to measure the variability of the estimator.

To compute the standard error, statistical assumptions are needed to model the source of randomness. In the earliest treatments of linear models in the 1920s, the dominating framework to analyze linear models assumes the Gauss--Markov framework where $\bepsilon$ has independent, homoskedastic, and mean-zero components conditional on $(\bX, \bZ)$, which are often treated as fixed regressors (\citealt{fisher1922goodness, Fisher24, fisher1925statistical}; see Appendix B of \citet{lei2021assumption} for a detailed review). Under this assumption, the standard error is given by $\hat{\sigma}/\sqrt{\bX\mt (\bI_n - \bP_{\bZ})\bX}$
where $\hat{\sigma}$ is an estimate of the error variance and $\bP_{\bZ} = \bZ (\bZ\mt \bZ)\inverse \bZ\mt$ denotes the projection matrix (a.k.a. hat matrix) onto the column space of $\bZ$.

Over the following decades, empirical evidence against homoskedasticity and independence had accumulated, raising concerns about the validity of the aforementioned standard error. Since the 1980s, research on “robust” standard errors has expanded substantially, especially in econometrics. In their Chapter 8, \cite{angrist2009mostly} refer to the new estimators as \emph{nonstandard standard errors}.

A major milestone, which took more than two decades to develop and popularize, was the heteroskedasticity-robust standard error, also known as the Eicker--Huber--White standard error \citep{eicker1963asymptotic, huber1967behavior, white1980heteroskedasticity}. It allows the components of $\bepsilon$ to have heterogeneous variances, provided that no variance is disproportionately large relative to the others. This was a striking discovery as the variance of $\hat{\beta}$ is consistently estimated even if the number of unknown parameters, $n$ error variances plus $p+1$ regression coefficients, is larger than the sample size.

The second wave of studies focused on addressing dependence among the error terms. One common structure is clustering. For example, students in the same school or workers in the same firm may be exposed to common unobserved shocks, so their errors are likely dependent. \citet{liang1986longitudinal} and \citet{arellano1987computing} developed the cluster-robust standard error that remains consistent under heteroskedasticity and cluster dependence. This correction has proved paramount in many economic applications, as documented by \citet{bertrand2004much}. Another source of dependence is due to the temporal dimension. For time series and panel data, errors may be serially auto-correlated because observations close in time are exposed to persistent shocks. \citet{newey1987simple} and \citet{andrews1991heteroskedasticity} proposed the heteroskedasticity-and-autocorrelation-consistent (HAC) standard error.

This literature has since expanded to accommodate many other forms of dependence. For panel and repeated cross section data, the dependence may manifest in multiple dimensions. For example, firm-level observables may be correlated over years within the same firm and across firms within the same year. This motivates two-way and, more generally, multiway cluster-robust standard errors, which allow for arbitrary dependence within multiple nonnested clusters \citep{cameron2011robust,thompson2011simple}. In spatial settings where units are indexed by geographic locations, nearby ones may be exposed to common shocks even if they do not belong to the same administrative cluster. Spatial HAC standard errors address this issue by allowing the correlation between errors to depend on the spatial distance \citep{conley1999gmm,driscoll1998consistent,kelejian2007hac,bester2011inference}. Other dependence structures arise when the observations themselves are relational. For dyadic data, such as trade flows or bilateral agreements, each observation corresponds to a pair of units. Two pairs may be correlated when they share a common member, in which case standard one-way or two-way clustering fail to capture all dependence. This motivates dyadic-robust standard errors \citep{fafchamps2007formation,aronow2015cluster,tabord2019inference,graham2020dyadic}. More recently, robust standard errors have also been developed for network data. In these applications, a unit's outcome may depend not only on its own treatment but also on those of their neighbors in a network. Network-robust standard errors account for the resulting graph-induced dependence, allowing valid inference under richer forms of spillovers than those captured by conventional clustering \citep{lei2024least}.

In short, robust standard errors were designed to make inference less sensitive to the distributional structure of the error term $\bepsilon$ in the model \eqref{eqn: bY = bX beta + bZ bgamma + beps}, insofar as $\bepsilon$ is random with $\E[\bepsilon \mid   \bX, \bZ] = 0$. This is often referred to as the model-based inference, because the assumptions imply a model restriction on the conditional mean of the outcome vector: $\E[\bY\mid   \bX, \bZ] = \bX \beta + \bZ\bgamma$. But is this the end of the story? Not quite. Since the 2010s, further surprises have emerged, primarily in the area of experimental analysis and design-based inference.

\subsection{Nonstandard standard errors in design-based inference}\label{subsec:design-based}

\citet{lin2013agnostic} studies estimation of the average treatment effect (ATE) using regression adjustment in completely randomized experiments with a binary treatment. Responding to \citet{freedman2008regression}, who showed that conventional analysis of covariance (ANCOVA)  adjustment can increase the variance of the ATE estimator, \citet{lin2013agnostic} showed that a regression specification that fully interacts the treatment indicator with covariates is asymptotically no less efficient than the unadjusted difference-in-means estimator, regardless of the true outcome model. Perhaps more surprisingly, he also showed that the heteroskedasticity-robust standard error is asymptotically conservative for the regression estimator.

Importantly, \cite{lin2013agnostic} works in a framework quite different from the linear model \eqref{eqn: bY = bX beta + bZ bgamma + beps} with random $\bepsilon$. Instead, he adopts the Neyman's potential outcomes framework \citep{neyman1923edited}, where $X_i \in \{0, 1\}$ denotes a binary treatment, the observed outcome $Y_i = Y_i(1) X_i + Y_i(0)(1 - X_i)$ for potential outcomes $\bY(1) \triangleq (Y_1(1), \ldots, Y_n(1))\mt$ and $\bY(0) \triangleq   (Y_1(0), \ldots, Y_n(0))\mt$, and $Z_i$ represents other pretreatment covariates. The analysis treats $(Z_i, Y_i(1), Y_i(0))$ as fixed and the only source of randomness is the random assignment $X_i$. For completely randomized experiments, this assignment is equivalent to selecting a fixed number of units for treatment uniformly at random.

The unexpected appearance of the heteroskedasticity-robust standard error in a seemingly different setting quickly attracted considerable attention. For cluster-randomized experiments, \citet{su2021model} developed OLS estimators for the ATE based on working regression specifications of the form \eqref{eqn: bY = bX beta + bZ bgamma + beps} and showed that cluster-robust standard errors yield conservative inference. \citet{abadie2023should} proved the validity and conservativeness of cluster-robust standard errors in a similar setting where $\bX$ can be continuous. \citet{lin2025unifying} studied time-series experiments in which a binary treatment is assigned independently across periods, showing that HAC standard errors are asymptotically conservative for certain causal effects under temporal carryover. Similar conclusions have been obtained under more complex assignment mechanisms, including spatial experiments with binary \citep{wang2025design} and continuous treatments \citep{xu2022design} and network experiments with binary treatments \citep{gao2025causal}.

On the other hand, \citet{barrios2012clustering} showed that, even when errors exhibit spatial correlation across units, the non-robust standard error can remain consistent if the regressor is assigned completely at random across units. \citet{chetverikov2023standard} considered i.i.d. $X_i$ together with weakly correlated $\epsilon_i$.
They showed the validity of the non-robust standard error when the errors are independent of the regressors, and the validity of the robust standard error when the errors are affected by the regressors under suitable conditions.  Similar robustness of non-robust standard error was found by \cite{zhang2024random} when $\bX$ is multivariate Gaussian and independent of $\bepsilon$ that might be strongly correlated. The result was recently generalized by \cite{xia2026regression} showing that regression $F$-tests continue to be valid when $(\bX, \bZ)$ is closed to be uniformly distributed after applying a suitable column space-preserving orthogonalization.

As in \cite{lin2013agnostic}, many of the aforementioned analyses assume a finite-population framework which is fully conditional on potential outcomes (and covariates $\bZ$) under mild moment conditions. Other works assume a random $\bX$ as opposed to the classical model-based inference. This falls into the category of design-based inference,\footnote{The more general design-based inference does not have to conditional on the potential outcomes or treat them as fixed \citep{barrios2012clustering, cattaneo2021extrapolating, card2022design, borusyak2023nonrandom, borusyak2024negative, arkhangelsky2024design, borusyak2025design}.} which leverages a stochastic model on $\bX$. While no linear model is assumed, this setup can be written in the form of \eqref{eqn: bY = bX beta + bZ bgamma + beps} by defining $\bepsilon$ through $(\bY(1), \bY(0), \bX, \bZ)$. To illsutrate, consider the simple complete randomization of a binary treatment with pretreatment covariates
$\boldsymbol{W} = ( \boldsymbol{W}_1, \ldots, \boldsymbol{W}_n)^\top$, centered so that $\sum_{i=1}^n\boldsymbol{W}_i=0$.
For $x\in \{0,1\}$, define
\[(\mu_x, \bnu_x) = \argmin_{\mu\in \R, \bnu \in \R^d} \|\bY(x) - \mu\bone_n - \boldsymbol{W} \bnu \|_2^2, ~ \bepsilon(x) = \bY(x) - \mu_x\bone_n - \boldsymbol{W} \bnu_x,\]
where $\bone_n = (1,\dots,1)\mt \in \mathbb{R}^n$ is the vector of all 1's. Then \eqref{eqn: bY = bX beta + bZ bgamma + beps} holds by construction with
\begin{equation}\label{eq:induced_epsilon}
\beta = \mu_1 - \mu_0, ~ \bZ_i^\top = (1, \boldsymbol{W}_i^\top, X_i \boldsymbol{W}_i^\top), ~ \epsilon_i = \epsilon_i(1) X_i + \epsilon_i(0) (1 - X_i).
\end{equation}

With centered covariates, it is easy to see that $\mu_x=n^{-1}\sum_{i=1}^n Y_i(x)$, so $\beta$ in \eqref{eq:induced_epsilon} is the finite-population ATE. Since $\bepsilon$ is defined mechanically through projections of potential outcomes on covariates, it is allowed to exhibit unrestricted heterogeneity and dependence across units. From the classical model-based perspective, none of aforementioned robust standard errors appear to be robust enough since they require some restrictions on the correlation structure of the outcome, after adjusting for the treatment $\bX$ and covariates $\bZ$. The striking lesson from the design-based perspective is that these same robust standard errors can continue to deliver valid, often conservative, inference when $\bX$ is randomly assigned.

\subsection{Challenges in bridging the two worlds}
\label{subsec: challenges in bridging the two worlds}

The preceding discussion suggests that robust standard errors may be more robust than originally anticipated. Across all these examples, a given robust standard error appears to remain valid when the relevant distributional structure is satisfied either by the error term $\bepsilon$ or by the variable of interest $\bX$. This insight is not new: \cite{bartlett1935some} showed that, for two independent AR(1)-type series under a zero-correlation null, the non-robust standard error works if one sequence is a white noise; \cite{greenwald1983general} proved that the non-robust standard error may continue to work for heteroskedastic linear models under certain assumptions on the interaction between $\bX$ and $\bepsilon$; \cite{angrist2009mostly} pointed out in Chapter 8 of their textbook that ``if the $x_{ig}$ values are uncorrelated within groups, the grouped error structure does not matter for standard errors", suggesting the widely known intuition that clustering is unnecessary when assignment is non-clustered.
Similarly, \citet{adao2019shift} show that shift-share inference does not require clustering on sectors when the sectoral shifters are conditionally independent, even when the regression residuals are arbitrarily correlated across regions.
For the general method of moments that nest the OLS as a special case, \cite{hansen1982large} in his Theorem 3.1 revealed that what matters for inference is the correlation among the product of $\bX$ and $\bepsilon$ upon residualization.

However, formalizing this intuition is not straightforward due to the distinctions between the model-based and design-based frameworks. Two major differences are noteworthy.
\begin{itemize}
\item Source of randomness: model-based inference often relies on the randomness of $\bepsilon$ and treats $\bX$ as fixed, while design-based inference often relies on the randomness of $\bX$ and treats potential outcomes $\bY(x)$ as fixed.
\item Role of linear model: model-based inference typically assumes an explicit linear model in the form of \eqref{eqn: bY = bX beta + bZ bgamma + beps}, while design-based inference typically does not make such modeling assumptions.
\end{itemize}
While the distinctions have generated a lot of debate, we view them as largely conventional, reflecting different practices across fields rather than substantive differences, since it is easy to unify them. Indeed, such a unification has been discussed sporadically in earlier work and is implicit in several strands of the literature.

\noindent \textbf{Unified view of randomness. } In a nutshell, we can view $(\bY, \bX, \bZ)$ as a random object that may not be independent or identically distributed across units. When some elements are assumed to be fixed, it is equivalent to assuming they have a degenerate distribution, or the inference is conducted conditional on them. This is nothing but a special stochastic assumption. Below we briefly review the essential restrictions under this unified perspective for various forms of model-/design-based inference.

\begin{itemize}
\item Classical ANOVA \citep[e.g.][]{fisher1925statistical} assumes a fixed $(\bX, \bZ)$ and Gaussian $\bY$ conditional on $(\bX, \bZ)$ with independent and homoskedastic coordinates.\footnote{As discussed in \cite{box1980ra} (see also \cite{zhang2026duality}), Fisher effectively took a design-based view that only relied on spherical symmetry instead of full Gaussianity \citep{fisher1922goodness}, though his own textbook \citep{fisher1925statistical} and later textbooks of ANOVA focuses on the simpler Gaussian case} ANOVA motivates a vast literature on fixed-design regressions; see e.g. the extensive literature review in Appendix B of \cite{lei2021assumption}. Some ANOVA regressions consider a fixed $\bX$ and random $\bZ$ \citep[e.g.][]{bryant1976extension}.

\item Time series regressions, or more generally regressions with stochastic regressors \citep[e.g.][]{mann1943statistical, hurwicz1950least, anderson1959asymptotic, rao1961consistency, anderson1979strong}, assume both $\bY$ and $\bX$ are random with serial dependence. Identical distribution or stationarity is not always necessary \citep[e.g.][]{white1958limiting, phillips1986understanding}.
\item The best linear approximation view of linear regression \citep[e.g.][]{white1980using, angrist2009mostly, lee2016exact, buja2019models} assumes $(\bY, \bX, \bZ)$ has i.i.d. rows without conditioning on any element. After the 1980s, it is also popular to consider a random-design linear model \eqref{eqn: bY = bX beta + bZ bgamma + beps} where the rows of $(\bX, \bZ, \bepsilon)$ are i.i.d. \citep[e.g.][]{maronna1981asymptotic, bickel1982adaptive, mammen1993bootstrap, el2013robust, donoho2016high}.
\item Classical Fisherian inference \citep[e.g.][]{fisher1925statistical} and Neymanian inference \citep[e.g.][]{neyman1923edited} assume $\bX$ follows a known distribution, but not necessarily independent or identically distributed across units, and treats potential outcomes $\bY(x)$ and $\bZ$ as fixed. In this setting, $\bY = \bY(\bX)$ is random only through $\bX$. We refer to \cite{ding2024first} for a detailed discussion on this massive literature.
\item Doubly robust inference \citep[e.g.][]{robins1994estimation, kang2007demystifying} treats $\bX$ as random similar to classical randomization inference, but assumes the randomness of $\bY$ does not only come from $\bX$. Moreover, it often assumes $(\bY, \bX, \bZ)$ has i.i.d. rows. Some recent works allow for cross-sectional or temporal dependence and non-identical distributions \citep[e.g.][]{arkhangelsky2024design}.
\end{itemize}

In this paper, we will treat $(\bY, \bX, \bZ)$ as a whole and make additional statistical assumptions only when necessary. we refer to \cite{abadie2020sampling} and \cite{arkhangelsky2024design} for a more thorough modern  discussion on the unification of model- and design-based inference.

\noindent \textbf{Unified framework for different roles of linear models. } The second challenge is about the role of the linear model itself. The
representation \eqref{eqn: bY = bX beta + bZ bgamma + beps} does not impose any
restriction on the distribution of $(\bY, \bX, \bZ)$ by itself. Indeed, for any coefficients
$(\beta,\gamma)$, we can define
$\bepsilon = \bY - \bX \beta - \bZ \gamma$. The substance comes from the
restrictions on the dependence between $\varepsilon$ and $(\bX, \bZ)$. Throughout the history of linear models, there are three dominant assumptions on the dependence structure, leading to different interpretations of a linear model. Note that none of these conditions assume the units to be independent or identically distributed.
\begin{enumerate}[label=(\alph*), ref=(\alph*)]
\item $\displaystyle \e[\epsilon_i\mid  X_i,Z_i]=0, \,\, (i=1,\ldots,n)$;
\item \label{cond: unit-level orthogonality}
$\displaystyle \e[X_i\epsilon_i]=0,\,\, \e[Z_i\epsilon_i]=0,
\,\, (i=1,\ldots,n)$;
\item \label{cond: aggregate orthogonality}
$\displaystyle \frac{1}{n}\sum_{i=1}^n \e[X_i\epsilon_i]=0,~
\frac{1}{n}\sum_{i=1}^n \e[Z_i\epsilon_i]=0$.
\end{enumerate}
Clearly, (a) implies (b), and (b) implies (c). In general, the converse implications fail.

Condition (a) implies linearity on the conditional mean of
the outcome:
\[
\e[Y_i\mid  X_i,Z_i]=X_i\beta+Z_i^\top\gamma.
\]
Under this interpretation, the linear model is a substantive assumption
about how the outcome varies with the regressors. The classical
work before the 1980s often considers this assumption or the stronger one
$\e[\varepsilon\mid  \bX,\bZ]=0$.

Condition (b) weakens the conditional mean constraint to orthogonality
between the error and regressors. The conditional mean may
be nonlinear and $\e[\epsilon_i| X_i,Z_i]$ need not be zero. This orthogonality condition has been the default assumption for most econometric research, popularized by \cite{angrist2009mostly}. It permits
robust inference without a correctly-specified linear conditional
mean, which is deemed unrealistic in most economic applications.

Condition (c) further relaxes (b) by only requiring an aggregate orthogonality. Under the standard moment and rank conditions, (c) always holds with
\[
(\beta,\gamma)
=
\arg\min_{b\in\mathbb R,\;c\in\mathbb R^d}
\e\!\left[\|\bY-\bX b-\bZ c\|_2^2\right].
\]
Here, the linear model is a definition of the target of estimation
rather than a restriction on the conditional mean or cross moments. The coefficients
describe the best linear approximation under the average distribution
of the observations. Importantly, they need not provide the best approximation for
each observation separately. \citet{kuchibhotla2018model} develop this
perspective and explicitly distinguish it from the individual orthogonality, namely the condition (2) above.

Most papers or textbooks do not distinguish (b) and (c) because they explicitly or implicitly consider the super-population model where $(\bY, \bX, \bZ)$ has i.i.d. rows, in which case the conditions (c) is equivalent to (b). This is the familiar best linear approximation
interpretation reviewed above
\citep{white1980using,angrist2009mostly,buja2019models}. Once identical
distributions are dropped, however, the distinction becomes
substantive even if the rows are independent. In fact, the finite-population framework in Section \ref{subsec:design-based} provides a direct
example, because, under the definition \eqref{eq:induced_epsilon}, (c) always holds and (b) generally fails.

A direct consequence from the distinction between (b) and (c) is that the $t$-test, equipped with the right standard error, is asymptotically exact under (b) but only asymptotically conservative under (c). Early examples arise in variance estimation for stratified sampling with one sampled unit per stratum \citep{hansen1953sample}, with subsequent
works in regression-based
estimation for survey sampling \citep{hartley1969variance,rust1987strategies}. Analogous results appear in the analysis of matched-pair and finely stratified experiments \citep{imai2008variance,fogarty2018mitigating,bai2022inference,bai2024matchedtuples,cytrynbaum2024finely,bai2026efficiency}, regression
adjustment in randomized experiments \citep{lin2013agnostic}, and the
comparison of sampling-based and design-based uncertainty
\citep{abadie2020sampling}. Nevertheless, most of these observations were made on a case-by-case basis without attribution to the distinction between (b) and (c). We are aware of three exceptions. The first is \citet{white1983corrigendum}, a corrigendum of \citet{white1982maximum} to address a comment by Gregory Chow \citep{chow1984maximum}. The other two are \citet{abadie2014inference} and \citet{kuchibhotla2018model}. The first two consider the i.i.d. case and the last one considers the independent but non-identically distributed case. In this paper, we will consider the general case where $(\bY,\bX, \bZ)$ is treated as a whole as discussed above.

\subsection{Our paper: why are nonstandard standard errors so robust?}

The above discussion places model-based and design-based inference in a common framework, but leaves an important question unanswered: why can the same (nonstandard) standard error be valid under restrictions on either the errors or the regressors? Is this merely a coincidence? After all, most of the studies discussed above establish validity on a case-by-case basis, presenting their findings as surprises rather than as consequences of a general principle.

In this paper, we provide a surprisingly simple answer to this long-standing question. The key is an approximated symmetry of the regression $t$-statistic in $\bepsilon$ and $\bX$ under rather mild regularity conditions without substantive restrictions on the dependence structure of $(\bY, \bX, \bZ)$. Let $\bW=\bW^{(n)}$ be the symmetric weight matrix that encodes the dependence structure for the standard error.
More specifically, we show that, for all nonstandard standard errors discussed above, the corresponding $t$-statistics can be approximated by
\[\frac{\widetilde{\bX}_\perp\mt \widetilde{\bepsilon}_\perp}{\sqrt{(\widetilde{\bX}_\perp \odot \widetilde{\bepsilon}_\perp )\mt \bW (\widetilde{\bX}_\perp \odot \widetilde{\bepsilon}_\perp )}},\]
where $\widetilde{\bX}_\perp$ and $\widetilde{\bepsilon}_\perp$ are appropriate projection residuals of $\widetilde{\bX}$ and $\widetilde{\bepsilon}$ on other regressors $\bZ$.

This symmetry implies two routes to validity of $t$-statistics. The conventional Random-$\bepsilon$ route conditions on the residualized regressor $\widetilde{\bX}_\perp$ and imposes restrictions on the conditional dependence of the residualized errors. The alternative Random-$\bX$ route reverses the conditioning and imposes analogous restrictions on the residualized regressor $\widetilde{\bX}_\perp$. We call this property \emph{dual validity}.\footnote{Dual validity and double robustness share the idea that one of two non-nested assumptions guarantees inferential validity. In causal inference, double robustness concerns nuisance functions for treatment assignment and the conditional outcome distribution. Correct specification of either nuisance model can suffice for consistency \citep[see][]{kang2007demystifying}. Dual validity concerns the conditional dependence of the residualized regressor or the residualized errors across observations. Unlike double robustness, it does not involve estimating any parameters.} Loosely speaking, the symmetry allows us to migrate all model-based asymptotic exactness results to design-based settings by imposing the same dependence assumptions on $\bX$. Similarly, all design-based asymptotic conservativeness results carry over to model-based settings under the same dependence assumptions on $\bepsilon$.

To demonstrate the potential of this symmetry, we formalize the dual validity for $t$-statistics normalized by one-way clustered, two-way clustered, temporal HAC, and spatial correlation robust standard errors by providing exact low-level assumptions. In particular, we present two sets of parallel assumptions, one conditional on $\widetilde{\bX}_\perp$ and the other conditional on $\widetilde{\bepsilon}_\perp$. Under either set, inference is asymptotically exact under a conditional version of condition~\ref{cond: unit-level orthogonality} and asymptotically valid under a conditional version of condition~\ref{cond: aggregate orthogonality}.

\medskip
\noindent \textbf{Practical implications.} In model-based inference, justifying the choice of nonstandard standard errors often requires substantial domain knowledge about the dependence structure across observations. Yet, this justification typically concerns the error term $\bepsilon$ that captures unobservables, which are often difficult to test directly. Our dual validity result provides an alternative: the choice can be justified through the dependence structure of the regressor $\bX$ after adjusting for $\bZ$. Unlike the errors $\bepsilon$, the regressors $(\bX, \bZ)$ are observed, and the mechanisms generating their dependence may be better understood. For example, when $\bX$ is a treatment in an RCT, the subject of most design-based inference, the distribution of $\bX$ conditional on pretreatment covariates and potential outcomes is exactly known by design; when $\bX$ represents an economic shock, domain experts often have substantive institutional details that inform the underlying assignment mechanism and dependence structure. While such evidence does not verify all conditions required by our theory, just like a goodness-of-fit test does not confirm the correctness of a model, it can complement domain knowledge in assessing the credibility of a proposed standard error.

As a consequence, the \emph{theoretical symmetry} reveals a \emph{practical asymmetry}: researchers need not justify standard errors solely through dependence structure among unobserved errors when the dependence in the observed regressor offers a more transparent basis for inference. Section \ref{sec: simulation studies} illustrates this way of reasoning in four applications with clustered, temporal, and spatial dependence. Under our dual-validity framework, such an adjustment can remain valid even when it is difficult to justify from the errors alone or when the errors are known to have complex dependence. In such cases, our result provides applied researchers with an alternative basis for choosing standard errors.

\medskip
\noindent \textbf{Rest of the paper. } Section~\ref{sec: Model Set-up} introduces the model and a general framework for $t$-statistics.
Section~\ref{sec: theoretical overview} presents the key algebraic symmetry between the regressor of interest and the error term, and uses this symmetry to formulate the dual-validity principle.
Section~\ref{sec: double validity of cluster t} establishes dual validity for robust and cluster-robust standard errors, and Section~\ref{sec: hac validity} develops the corresponding results for HAC standard error.
{Sections~\ref{sec: two-way cluster validity} and \ref{sec: spatial validity} extend dual validity to two-way clustered and spatial correlation robust standard errors, respectively.}
Section~\ref{subsec: the double validity of olst} gives the corresponding result for the non-robust standard error.
{Section~\ref{sec: simulation studies} discusses the practical relevance of the theory and presents four empirical illustrations.}
All proofs are collected in the supplementary material.

\section{Preliminaries}
\label{sec: Model Set-up}

We consider the model \eqref{eqn: bY = bX beta + bZ bgamma + beps}, where the parameter of interest is the scalar coefficient $\beta$ and $\bgamma \in \mathbb{R}^d$ is a nuisance parameter.
The regressor $X_i \in \mathbb{R}$ may be discrete or continuous,
and the covariates $\bZ_i$ may be fixed or random, and may include an intercept.
Throughout the paper, the dimension $d$ is held fixed as the sample size $n$ grows.
The error $\epsilon_i \in \mathbb{R}$ is allowed to exhibit various forms of heteroskedasticity and dependence, as discussed in Section~\ref{sec: Intro}.
For notational convenience, let $\bM = (\bX, \bZ) \in \mathbb{R}^{n \times (1+d)}$ denote the full design matrix.
The matrix form of \eqref{eqn: bY = bX beta + bZ bgamma + beps} is
\begin{equation*}
\bY = \bM (\beta, \bgamma\mt)\mt + \bepsilon.
\end{equation*}
We assume throughout that $\bM$ has full column rank.
The OLS estimator is $(\widehat{\beta}, \widehat{\bgamma}\mt )\mt =  (\bM\mt \bM)^{-1} \bM\mt \bY$,
with associated residuals $\widehat{\bepsilon} = (\widehat{\bepsilon}_1\mt, \dots, \widehat{\bepsilon}_n\mt)\mt = \bY - \bX \widehat{\beta} - \bZ \widehat{\bgamma} = (\bI_n - \bP_\bM) \bepsilon \in \mathbb{R}^n$, where $\bP_\bM = \bM (\bM\mt\bM)\inverse\bM\mt$ is the projection matrix onto the column space of $\bM$.

To isolate the variation in $\bX$ that is orthogonal to the covariates $\bZ$,
define the residualized regressor
\begin{equation*}
 \bX_\perp
 =
 (X_{1,\perp},\dots,X_{n, \perp})\mt
 = (\bI_n - \bP_{\bZ})\bX
 = \bX - \bZ \widehat{\boldsymbol{\eta}} \in \mathbb{R}^n,
 \label{eqn: bXperp}
\end{equation*}
where $\bP_{\bZ} = \bZ (\bZ\mt \bZ)\inverse \bZ\mt$ is the projection matrix onto the column space of $\bZ$. The OLS coefficient from regressing $\bX$ on $\bZ$ is
\begin{equation}
\widehat{\boldsymbol{\eta}} = (\bZ\mt\bZ)\inverse \bZ\mt \bX \in \mathbb{R}^d.
\label{eqn: hat(eta)}
\end{equation}
Similarly, we define the residualized error as
\begin{equation*}
 \bepsilon_\perp
 =(\epsilon_{1,\perp},\dots,\epsilon_{n,\perp})\mt
 = (\bI_n - \bP_{\bZ}) \bepsilon
 = \bepsilon - \bZ \widehat{\bzeta} \in \mathbb{R}^n,
 \label{eqn: bepsperp}
\end{equation*}
with
\begin{equation}
\widehat{\bzeta} = (\bZ\mt\bZ)\inverse\bZ\mt \bepsilon \in \mathbb{R}^d.
\label{eqn: hat(zeta)}
\end{equation}

\begingroup
\displaywidowpenalty=10000
For each $n$, assume that $(X_i,\bZ_i,\epsilon_i)$ have finite second moments for $i=1,\ldots,n$ and that $\e(\bZ\mt\bZ)$ is nonsingular. Define the deterministic OLS coefficients $\boldsymbol{\eta},\bzeta\in\mathbb{R}^d$ as
\begin{equation}
\boldsymbol{\eta} = \{\e(\bZ\mt\bZ)\}\inverse \e(\bZ\mt\bX),
\quad
\bzeta = \{\e(\bZ\mt\bZ)\}\inverse \e(\bZ\mt\bepsilon).
\label{eqn: population OLS reference coefficients}
\end{equation}
\endgroup
We suppress their dependence on $n$.
The coefficients in \eqref{eqn: population OLS reference coefficients} minimize $\e(\|\bX-\bZ b\|_2^2)$ and $\e(\|\bepsilon-\bZ b\|_2^2)$ over $b\in\mathbb{R}^d$, respectively.
Each objective is a sum of rowwise expectations, so the rows may be dependent and have different distributions.

Define the corresponding reference residuals as
\begin{equation}
\widetilde{\bX}_\perp = (\widetilde{X}_{1, \perp}, \dots, \widetilde{X}_{n, \perp})\mt =  \bX - \bZ \boldsymbol{\eta} \in \mathbb{R}^n,
~
\widetilde{\bepsilon}_\perp = (\widetilde{\epsilon}_{1, \perp}, \dots, \widetilde{\epsilon}_{n, \perp})\mt = \bepsilon - \bZ \bzeta \in \mathbb{R}^n.
\label{eqn: tilde(X)perp and tilde(epsilon)perp}  \end{equation}
The first-order conditions for the OLS coefficients in \eqref{eqn: population OLS reference coefficients} give
\begin{equation}
\e(\bZ\mt\widetilde{\bX}_\perp)=\e(\bZ\mt\widetilde{\bepsilon}_\perp)=\bzero_d.
\label{eqn: population OLS first-order conditions}
\end{equation}
In the sections below, we show that $\widetilde{\bX}_\perp$ and $\widetilde{\bepsilon}_\perp$ play symmetric roles in the asymptotic behavior of the $t$-statistic.
This symmetry underlies our dual validity property and helps explain why nonstandard standard errors remain valid beyond their conventional settings.

\subsection{A unified expression of nonstandard standard errors}
\label{subsec: standard error adjustments}

We now introduce a unified representation of several commonly used standard error adjustments.

We consider a general class of sandwich variance estimators for $(\widehat{\beta}, \widehat{\bgamma}\mt)\mt$, given by
\begin{equation}
\widehat{\bV}
=
\widehat{\cov}
\lbk
(\widehat{\beta}, \widehat{\bgamma}\mt)\mt
\rbk
=
(\bM\mt\bM)\inverse
\lbk
\bM\mt (\widehat{\bepsilon}\widehat{\bepsilon}\mt \odot \bW ) \bM
\rbk
(\bM\mt\bM)\inverse,
\label{eqn: cov(bethat, gammhat) estimator sandwich form}
\end{equation}
where $\odot$ denotes the Hadamard product, {and $\bW \in \mathbb{R}^{n \times n}$ is a deterministic symmetric weight matrix.}
Write $\bW_{ij}$ for the $(i,j)$th entry of $\bW$. In the conventional setting, the entries are chosen to encode the dependence structure of the errors.
A central message of this paper is that the same weight matrix can also be justified when it correctly captures the dependence structure of the (residualized) regressor of interest.
The standard error of $\widehat{\beta}$ is the square root of the first diagonal entry in $\widehat{\bV}$.

This formulation nests several commonly used standard errors.
In particular, we consider the following cases:
\begin{enumerate}

    \item Heteroskedasticity-robust standard error $\mathrm{SE}_{\mathrm{r}}$  \citep{white1980heteroskedasticity}:
    Under heteroskedasticity, %
    a canonical choice is $\bW   = \bI_n$.
    There are alternative small-sample corrections \citep{mackinnon1985some, hausman2012heteroskedasticity, cattaneo2018inference, lei2021regression}.
    We focus on the canonical version because these corrections are asymptotically equivalent in the settings considered here.

    \item Cluster-robust standard error $\mathrm{SE}_{\mathrm{cr}}$ \citep{liang1986longitudinal}:
    If $n$ units are partitioned into $G$ clusters, with dependence within clusters and independence across clusters,
    then
    \begin{equation}
     \bW = \diag\{ \bone_{n_1}\bone_{n_1}\mt, \dots,\bone_{n_G} \bone_{n_G}\mt \},
    \label{eqn: bWn diag blk for Liang-Zeger}
    \end{equation}
    i.e., a block-diagonal matrix with diagonal blocks $\bone_{n_g}\bone_{n_g}\mt \in \mathbb{R}^{n_g \times n_g}$, $g=1,\dots,G$,
    where $n_g$ is the cluster size such that $\sum_{g=1}^G n_g = n$.
    If the design matrix and residuals are partitioned by clusters as $\bM = (\bM_1,\dots, \bM_G)\mt$ and $\widehat{\bepsilon} = (\widehat{\bepsilon}_1\mt,\dots, \widehat{\bepsilon}_G\mt)\mt$, with $\bM_g \in \mathbb{R}^{(1+d) \times n_g}$, $\widehat{\bepsilon}_g \in \mathbb{R}^{n_g}$,
    then
    \[
    \widehat{\bV} = (\bM\mt\bM)\inverse
    \lbk \sum_{g=1}^G \bM_g \widehat{\bepsilon}_g \widehat{\bepsilon}_g\mt \bM_g\mt \rbk
    (\bM\mt\bM)\inverse.
    \]

    \item HAC standard error $\mathrm{SE}_{\mathrm{hac}}$ \citep{newey1987simple, andrews1991heteroskedasticity}:
    The $(i,j)$th entry in $\bW \in \mathbb{R}^{n \times n}$ is
    \begin{equation}
    \bW_{ij}=K_{L_n}(|i-j|),
    \label{eqn: hac kernel weights}
    \end{equation}
    where $K_{L_n}(\cdot)$ is the kernel function with bandwidth $L_n$ \citep{andrews1991heteroskedasticity}.
    For example, the Newey-West estimator \citep{newey1987simple} uses the Bartlett kernel:
     \begin{equation}
    \bW_{ij} = \max \{ 1 - |i-j| / (L_n+1), 0 \},    \label{eqn: Bartlett Wn*}
     \end{equation}
     where $L_n \geq 1$ is the maximum lag.

    \item {
    Spatial correlation robust standard error $\mathrm{SE}_{\mathrm{spatial}}$ \citep{conley1999gmm}:
    Let $d_{ij}$ be the Euclidean distance between the locations of observations $i$ and $j$.
    For a kernel $K$ and a bandwidth $h_n>0$, the weights are
    \begin{equation}
    \bW_{ij}=K(d_{ij}/h_n).
    \label{eqn: spatial kernel weights}
    \end{equation}
    \par}

    \item {
    Two-way clustered standard error $\mathrm{SE}_{\mathrm{tw}}$ \citep{cameron2011robust}:
    Let $g_i$ and $h_i$ be the two cluster labels for observation $i$, and write $\mathbb{I}(\cdot)$ for an indicator.
    The weights are
    \begin{equation}
    \bW_{ij}
    =\mathbb{I}(g_i=g_j)+\mathbb{I}(h_i=h_j)
     -\mathbb{I}(g_i=g_j,\, h_i=h_j).
    \label{eqn: two-way cluster weights}
    \end{equation}
    The subtraction in \eqref{eqn: two-way cluster weights} counts pairs that share both labels only once.
    \par}

\end{enumerate}

\subsection{Notation}
\label{subsec: other notation}

For sequences $\{a_n\}$ and $\{b_n\}$,
we write $a_n = o_n(b_n)$ if $ \lim_{n \to \infty} a_n / b_n = 0$.
We write $a_n = o(1)$ if $\lim_{n \to \infty} a_n = 0$.
We write $a_n = O_n(b_n)$ if $ |a_n / b_n | \leq C$ for some constant $C > 0$ and sufficiently large $n$.
We write $a_n \asymp b_n$ if there are constants $c_m$, $C_M$ such that $0<c_m<|a_n/b_n|<C_M<\infty$ for sufficiently large $n$.
For a vector $\ba$, let $\Vert\ba\Vert_\infty$ and $\Vert\ba\Vert_2$ denote the $\ell_\infty$ and $\ell_2$ norms, respectively.
{Let $\|\cdot\|_{\mathrm{op}}$ denote the Euclidean operator norm.}
For the covariate matrix $\bZ$, write $\|\bZ\|_{2\to\infty} = \max_{1 \leq i \leq n} \|\bZ_i\|_2$.
{For a matrix $\bM$, let $\operatorname{vec}(\bM)$ denote the vector obtained by stacking its columns.}
For a symmetric matrix $\bM$, let $\lambda_{\min}(\bM)$ and $\lambda_{\max}(\bM)$ denote the minimum and maximum eigenvalues of $\bM$, respectively.
Let $X_n = \convPzero$ denote $X_n \overset{\mathbb{P}}{\longrightarrow} 0$.
We write $X_n = O_{\mathbb{P}}(a_n)$ if $\{ X_n / a_n \}$ is bounded in probability.
For $\alpha \in [0, 1]$, let $z_{\alpha / 2} \in [0, \infty]$ denote the normal quantile such that $\p \{  N(0,1) \geq z_{\alpha / 2} \} = \alpha /2$, where $N(0,1)$ is the standard normal distribution.

\section{Theory of Dual Validity}
\label{sec: theoretical overview}

\subsection{Symmetry of regression \texorpdfstring{$t$}{t}-statistics}
\label{subsec: symmetry from algebraic results}

Proposition~\ref{prop: FWL form of t_star} shows that, after residualizing on $\bZ$, the regressor and the error enter the $t$-statistic in nearly symmetric ways.

We index the standard errors by $\mathcal{A}\in\{\mathrm{r},\mathrm{cr},\mathrm{hac},\mathrm{spatial},\mathrm{tw},\mathrm{nr}\}$. Section~\ref{subsec: standard error adjustments} defines the five sandwich standard errors, and $\mathrm{nr}$ denotes the non-robust standard error in Section~\ref{subsec: the double validity of olst}. The corresponding $t$-statistic is
\begin{equation}
t_{\mathcal{A}} = \frac{\widehat{\beta} - \beta}{\mathrm{SE}_{\mathcal{A}}}.
\label{eqn: t_mathcalA}
\end{equation}
\begin{proposition}\label{prop: FWL form of t_star}
For the sandwich standard errors $\mathcal{A}\in\{\mathrm{r},\mathrm{cr},\mathrm{hac},\mathrm{spatial},\mathrm{tw}\}$, the statistic in \eqref{eqn: t_mathcalA} admits the representation
\begin{equation}
t_{\mathcal{A}}
=
\frac{\bX_\perp\mt\bepsilon_\perp}{\sqrt{(\bX_\perp\odot\widehat{\bepsilon})\mt\bW(\bX_\perp\odot\widehat{\bepsilon})}}.
\label{eqn: FWL t_mathcalA = inner product over quadratic form}
\end{equation}
\end{proposition}

The numerator in \eqref{eqn: FWL t_mathcalA = inner product over quadratic form} is the inner product between the residualized regressor $\bX_\perp$ and the residualized error $\bepsilon_\perp$. The denominator is a quadratic form in the elementwise product of $\bX_\perp$ and the OLS residuals $\widehat{\bepsilon}$.
Note that
\begin{equation}
\widehat{\bepsilon} = (\bI_n - \bP_{\bM}) \bepsilon,
\quad
\bepsilon_\perp = (\bI_n - \bP_{\bZ}) \bepsilon.
\label{eqn: OLS and residualized error projections}
\end{equation}
By \eqref{eqn: OLS and residualized error projections}, the two residual vectors differ only through the additional projection on $\bX$.
Under mild regularity conditions, we will show that $\bX_\perp \approx \widetilde{\bX}_\perp$ and $\widehat{\bepsilon} \approx \bepsilon_\perp \approx \widetilde{\bepsilon}_\perp$.
For the sandwich standard errors, this suggests the approximation
\begin{equation}
\tilde{t}_{\mathcal{A}} = \frac{\widetilde{\bX}_\perp\mt\widetilde{\bepsilon}_\perp}{\sqrt{(\widetilde{\bX}_\perp\odot\widetilde{\bepsilon}_\perp)\mt\bW(\widetilde{\bX}_\perp\odot\widetilde{\bepsilon}_\perp)}}.
\label{eqn: tilde(t)mathcal(A)}
\end{equation}
For fixed $\bW$, the statistic $\tilde{t}_{\mathcal{A}}$ in \eqref{eqn: tilde(t)mathcal(A)} is symmetric in $\widetilde{\bX}_\perp$ and $\widetilde{\bepsilon}_\perp$.
The non-robust statistic and its reference counterpart are given in \eqref{eqn: tOLS FWL} and \eqref{eqn: tnr*}, respectively.

Motivated by the symmetric form of $\tilde{t}_{\mathcal{A}}$, we formally introduce the concept of \textit{dual \mbox{validity}}.\footnote{\looseness=-1\relax
Since $\widetilde{\bX}_\perp\mt \widetilde{\bepsilon}_\perp = \bone_n\mt (\widetilde{\bX}_\perp \odot \widetilde{\bepsilon}_\perp)$, the approximation by $\tilde{t}_{\mathcal{A}}$ in \eqref{eqn: tilde(t)mathcal(A)} also suggests a route to asymptotic validity based on the unconditional distribution of the products.
It suffices that the sum of the products divided by its standard deviation converges to $N(0,1)$ and that the quadratic form with $\bW$ is ratio-consistent for the variance of the sum.
This parallels the role of the long-run covariance of the moment conditions in \citet[Theorem~3.1]{hansen1982large}.
In empirical applications, we find it more straightforward to reason about the conditional distribution of $\widetilde{\bepsilon}_\perp$ given $\widetilde{\bX}_\perp$, or of $\widetilde{\bX}_\perp$ given $\widetilde{\bepsilon}_\perp$, than about the unconditional distribution of $\widetilde{\bX}_\perp \odot \widetilde{\bepsilon}_\perp$.}

\begin{definition}
For a sandwich standard error, we say that $t_{\mathcal{A}}$ has {dual validity} if it is asymptotically valid in the sense that
\[
\liminf_{n \to \infty} \p \{ |t_{\mathcal{A}}| \leq z_{\alpha/2} \} \geq 1 - \alpha
\]
whenever the weight matrix $\bW$ correctly captures either the dependence structure of $\widetilde{\bepsilon}_\perp$ conditional on $\widetilde{\bX}_\perp$, or the dependence structure of $\widetilde{\bX}_\perp$ conditional on $\widetilde{\bepsilon}_\perp$.
\label{def: double validity}
\end{definition}

The first route is the classical Random-$\bepsilon$ route, which conditions on the residualized regressor and parallels the model-based perspective in Section~\ref{subsec:model-based}.
The second is the Random-$X$ route, which conditions on the residualized error and parallels the design-based perspective in Section~\ref{subsec:design-based}.
Once we justify using $\tilde{t}_{\mathcal{A}}$ to approximate the original statistic $t_{\mathcal{A}}$, its symmetry explains the case-by-case dual validity discussed in Section~\ref{sec: Intro}.

{
\subsection{Formal conditions and results}
\label{subsec: general conditions}

In this section, we state formal assumptions for dual validity. We emphasize that no independence or identical distribution is assumed for the rows of $(\bX, \bZ, \bepsilon)$.

We start with the two most substantive assumptions, as analogues of conditions~\ref{cond: aggregate orthogonality} and \ref{cond: unit-level orthogonality} in Section~\ref{subsec: challenges in bridging the two worlds}, respectively.
We use $(\bA,\bB)$ for either $(\widetilde{\bX}_\perp,\widetilde{\bepsilon}_\perp)$ or $(\widetilde{\bepsilon}_\perp,\widetilde{\bX}_\perp)$.
We write $\bA = (A_1,\dots,A_n)\mt$, $\bB = (B_1,\dots,B_n)\mt$.

\begin{as}
\label{cond: (A,B) moments}
$\sum_{i=1}^n\e(A_iB_i\mid\bB)=0$ almost surely for every $n$.
\end{as}

\begin{as}
\label{cond: (A,B) entry-wise zero mean}
$\e(A_i\mid\bB)=0$ almost surely for $i=1,\dots,n$ and all $n$.
\end{as}

Condition~\ref{cond: (A,B) moments} only requires aggregate orthogonality between $\widetilde{\bX}_\perp$ and $\widetilde{\bepsilon}_\perp$, while Condition~\ref{cond: (A,B) entry-wise zero mean} requires individual orthogonality. See Section~\ref{subsec: challenges in bridging the two worlds} for a more detailed discussion.

We state regularity conditions that will be shared across all examples.

\begin{as}
\label{cond: approximation general}
For constants $0<c<C<\infty$, the unconditional fourth-moment bounds hold for every $n$. The sample Gram bound, the norm bounds, and the conditional bounds hold jointly with probability $1-o(1)$ for the chosen $(\bA,\bB)$.
\begin{enumerate}[label=(\roman*), ref=(\roman*), leftmargin=*]
\item \label{cond: approximation Gram bound}
$c<\lambda_{\min}(\bZ\mt\bZ/n)\leq\lambda_{\max}(\bZ\mt\bZ/n)<C$.
For every $i=1,\dots,n$, $\e(\|\bZ_i\|_2^4)\leq C$.
\item \label{cond: approximation upper norms}
For a nonrandom sequence $m_n = o_n(\sqrt{n})$,
$\max\{\|\widetilde{\bX}_\perp\|_\infty,\|\widetilde{\bepsilon}_\perp\|_\infty,\|\bZ\|_{2\to\infty}\}\leq Cm_n$.
\item \label{cond: approximation lower norms}
$c\sqrt{n}\leq \|\widetilde{\bX}_\perp\|_2\leq C\sqrt{n}$ and
$c\sqrt{n}\leq \|\widetilde{\bepsilon}_\perp\|_2\leq C\sqrt{n}$.
\item \label{cond: approximation fourth moments}
For $i=1,\dots,n$, $\e(\widetilde{X}_{i,\perp}^4)\leq C$ and $\e(\widetilde{\epsilon}_{i,\perp}^4)\leq C$.
\item \label{cond: approximation conditional moments}
$\displaystyle\max_{1\leq i\leq n}\e(A_i^4\mid\bB)\leq C,\quad
\var(\widetilde{\bX}_\perp\mt\widetilde{\bepsilon}_\perp\mid\bB)\geq cn$.
\end{enumerate}
\end{as}

Condition~\ref{cond: approximation general}\ref{cond: approximation Gram bound} bounds the eigenvalues of $\bZ\mt\bZ/n$ above and away from zero with probability tending to one.
Condition~\ref{cond: approximation general}\ref{cond: approximation upper norms} controls the maximal magnitudes of the residualized regressor, residualized errors, and covariates.
For instance, $m_n = O_n(\sqrt{\log n})$ under sub-Gaussianity.
Condition~\ref{cond: approximation general}\ref{cond: approximation lower norms} bounds the $\ell_2$ norms of the residualized regressor and errors above and away from zero after scaling by $\sqrt n$.
Parts \ref{cond: approximation upper norms} and \ref{cond: approximation lower norms} of Condition~\ref{cond: approximation general} give $c\leq\|\widetilde{\bX}_\perp\|_2/\sqrt n\leq\|\widetilde{\bX}_\perp\|_\infty\leq Cm_n$ with probability tending to one. Since $m_n$ is nonrandom, $m_n\geq c/C$ for all sufficiently large $n$.
The same parts give $\|\widetilde{\bX}_\perp\|_\infty/\|\widetilde{\bX}_\perp\|_2=O_{\mathbb P}(m_n/\sqrt n)$ and $\|\widetilde{\bepsilon}_\perp\|_\infty/\|\widetilde{\bepsilon}_\perp\|_2=O_{\mathbb P}(m_n/\sqrt n)$. Since $m_n=o_n(\sqrt n)$, both ratios converge to zero in probability.
Condition~\ref{cond: approximation general}\ref{cond: approximation conditional moments} bounds the conditional fourth moments and keeps the conditional variance of $\widetilde{\bX}_\perp\mt\widetilde{\bepsilon}_\perp$ divided by $n$ bounded away from zero with probability $1-o(1)$.

{
We state three additional high-level assumptions in Appendix~\ref{subsec: additional assumptions for general dual validity}. These assumptions will be verified for each standard error discussed in Sections~\ref{sec: double validity of cluster t}--\ref{sec: spatial validity}. The proof of the general result below is presented in Appendix~\ref{sec: notation and FWL}.

\begin{theorem}
\label{Thm: general dual validity}
Suppose Condition~\ref{cond: approximation general} and Conditions~\ref{cond: conditional score CLT}--\ref{cond: joint approximation rate} in Section~\ref{subsec: additional assumptions for general dual validity} of the supplement hold for one choice of $(\bA,\bB)$.
For each $\alpha\in(0,1)$, consider the confidence interval based on $|t_{\mathcal A}|\leq z_{\alpha/2}$.
\begin{enumerate}[label=(\roman*), ref=(\roman*), leftmargin=*]
\item \label{thm: general asymptotic validity}
If Condition~\ref{cond: (A,B) moments} holds for the chosen $(\bA,\bB)$, the interval is asymptotically valid.
\item \label{thm: general asymptotic exactness}
If Condition~\ref{cond: (A,B) entry-wise zero mean} holds for the chosen $(\bA,\bB)$, $t_{\mathcal A}$ converges in distribution to $N(0,1)$ and the interval is asymptotically exact.
\end{enumerate}
\end{theorem}

Sections~\ref{sec: double validity of cluster t}--\ref{sec: spatial validity} give the corresponding results for cluster-robust, HAC standard errors, two-way clustered standard errors, and spatial correlation robust standard errors, respectively.}
Section~\ref{subsec: the double validity of olst} establishes dual validity for the non-robust standard error.
All proofs are presented in Appendix~\ref{sec: proofs}.

\subsection{Cluster-robust standard error}
\label{sec: double validity of cluster t}

Let $\bW$ be the cluster weight matrix in \eqref{eqn: bWn diag blk for Liang-Zeger}.
Write $(\bY_g,\bX_g,\bZ_g)$ for the data in cluster $g$ and $\bA_g$ and $\bB_g$ for the corresponding subvectors.
Define
\begin{equation}
L_n=\max_{1\leq g\leq G}n_g.
\label{eqn: maximum cluster size}
\end{equation}
The largest eigenvalue of block $\bone_{n_g}\bone_{n_g}\mt$ is $n_g$, so for $\kappa_n$ in \eqref{eqn: weight matrix operator norm}, $L_n\asymp\kappa_n$, with $L_n=\kappa_n$ for these weights.

\begin{theorem}
\label{Thm: AN of tLZ}
Suppose Condition~\ref{cond: approximation general} and the following assumptions hold for one choice of $(\bA,\bB)$.
\begin{enumerate}[label=(\arabic*), ref=(\arabic*), leftmargin=*]
\item \label{cond: (A,B) conditional indep clusters}
For each $n$, the vectors $(\bY_1,\bX_1,\bZ_1),\ldots,(\bY_G,\bX_G,\bZ_G)$ are independent.
\item \label{cond: approximation lzt}
For $m_n$ as in Condition~\ref{cond: approximation general}\ref{cond: approximation upper norms},
\[
L_n^2m_n=o_n(\sqrt n).
\]
\end{enumerate}
For this choice and $\mathcal A=\mathrm{cr}$, the conclusion of Theorem~\ref{Thm: general dual validity}\ref{thm: general asymptotic validity} holds under Condition~\ref{cond: (A,B) moments}, and that of Theorem~\ref{Thm: general dual validity}\ref{thm: general asymptotic exactness} holds under Condition~\ref{cond: (A,B) entry-wise zero mean}.
\end{theorem}

Assumption~\ref{cond: (A,B) conditional indep clusters} of Theorem~\ref{Thm: AN of tLZ} is the standard assumption that allows arbitrary dependence within a cluster. Assumption~\ref{cond: approximation lzt} bounds the size of the largest cluster. In the literature, a bound of a similar kind is known to be necessary \citep[e.g.,][]{hansen2019clustered}, as $L_n$ controls the effective sample size. For our theorem, if $m_n$ is bounded, the largest cluster may grow at any rate $L_n=o_n(n^{1/4})$. For bounded cluster sizes, Assumption~\ref{cond: approximation lzt} follows from $m_n=o_n(\sqrt n)$ in Condition~\ref{cond: approximation general}\ref{cond: approximation upper norms}.

\subsection{HAC standard error}
\label{sec: hac validity}

Let $\bW$ be the HAC weight matrix in \eqref{eqn: hac kernel weights}, with maximum lag $L_n\geq 1$.
Write $\omega_\ell^{(n)}=K_{L_n}(\ell)$ for $\ell=0,\ldots,L_n$, so $\bW_{ij}=\omega_{|i-j|}^{(n)}$ if $|i-j|\leq L_n$ and $\bW_{ij}=0$ otherwise.
Let $\alpha(t)$ and $\alpha_{\bb}(t)$ be the unconditional and conditional $\alpha$-mixing coefficients in Definition~\ref{def: mixing} of the supplement.

\begin{theorem}
\label{Thm: AN of tHAC}
Suppose Condition~\ref{cond: approximation general} and the following assumptions hold for one choice of $(\bA,\bB)$.
\begin{enumerate}[label=(\arabic*), ref=(\arabic*), leftmargin=*]
\item \label{cond: (A, B) mixing and moments}
There are constants $a>2$ and $C>0$ such that for each $n$ and $\mathcal L(\bB)$-almost every $\bb$,
\begin{equation}
\max\{\alpha(t),\alpha_{\bb}(t)\}\leq Ct^{-a}
\quad\text{for every integer }1\leq t<n.
\label{eqn: HAC alpha mixing}
\end{equation}
\item \label{cond: hac weight}
Assume $L_n\to\infty$ and $\bW$ is positive semidefinite.
For a constant $C>0$, $0<\omega_\ell^{(n)}\leq C$ for $\ell=0,\ldots,L_n$, and $\omega_\ell^{(n)}\to 1$ for each fixed $\ell$.
\item \label{cond: HAC observed data mixing}
The products $\bZ_i\widetilde X_{i,\perp}$ and $\bZ_i\widetilde\epsilon_{i,\perp}$ have uniformly bounded fourth moments.
\item \label{cond: approximation hact}
Assume that $m_n=o(n^{\kappa})$ for every $\kappa>0$ and $m_nL_n=o_n(\sqrt n)$.
\end{enumerate}
For this choice and $\mathcal A=\mathrm{hac}$, the conclusion of Theorem~\ref{Thm: general dual validity}\ref{thm: general asymptotic validity} holds under Condition~\ref{cond: (A,B) moments}, and that of Theorem~\ref{Thm: general dual validity}\ref{thm: general asymptotic exactness} holds under Condition~\ref{cond: (A,B) entry-wise zero mean}.
\end{theorem}

Assumption~\ref{cond: (A, B) mixing and moments} of Theorem~\ref{Thm: AN of tHAC} allows weak serial dependence in the observed outcome, regressor, and controls, and in one residualized series conditional on the other. The $\alpha$-mixing characterization is standard in the literature \citep[e.g.][]{rosenblatt1956central}. The Bartlett weights of \citet{newey1987simple} satisfy assumption~\ref{cond: hac weight} and give less weight to observations farther apart in time. Assumption~\ref{cond: HAC observed data mixing} is a mild regularity condition which holds if $X_i$, $\bZ_i$, and $\epsilon_i$ all have bounded eighth moments. Assumption~\ref{cond: approximation hact} holds when $m_n$ is bounded and $L_n=O(n^{1/4})$, as in the standard Newey--West estimator \citep{newey1987simple}.

\subsection{Two-way clustered standard error}
\label{sec: two-way cluster validity}

Recall the definition of $\bW$ in \eqref{eqn: two-way cluster weights}. Define
\begin{equation}
D_n=\max_{1\leq i\leq n}\#\{j:g_j=g_i\text{ or }h_j=h_i\}
=\max_{1\leq i\leq n}\sum_{j=1}^n \bW_{ij}.
\label{eqn: two-way cluster neighborhood size}
\end{equation}
\begin{theorem}
\label{Thm: two-way cluster dual validity}
Suppose Condition~\ref{cond: approximation general} and the following assumptions hold for one choice of $(\bA,\bB)$.
\begin{enumerate}[label=(\arabic*), ref=(\arabic*), leftmargin=*]
\item \label{cond: two-way conditional independence}
For disjoint index sets $I$ and $J$ with $g_i\ne g_j$ and $h_i\ne h_j$ for every $i\in I$ and $j\in J$, assume
\[
(Y_i,X_i,\bZ_i)_{i\in I}\mathrel{\Perp}(Y_j,X_j,\bZ_j)_{j\in J}
\quad\text{and}\quad
(A_i)_{i\in I}\mathrel{\Perp}(A_j)_{j\in J}\mid\bB.
\]
\item \label{cond: local neighborhood rates}
For $m_n$ as in Condition~\ref{cond: approximation general}\ref{cond: approximation upper norms},
\begin{equation}
D_n^2m_n^3=o_n(\sqrt n).
\label{eqn: local dependence approximation rates}
\end{equation}
\item \label{cond: local conditional mean quadratic}
The conditional mean satisfies
\begin{equation}
\frac{1}{n}\min\big\{[\e(\bA\mid\bB)\odot\bB]\mt\bW
 [\e(\bA\mid\bB)\odot\bB],\,0\big\}=\convPzero.
\label{eqn: local negative mean contribution}
\end{equation}
\end{enumerate}
For this choice and the weights in \eqref{eqn: two-way cluster weights}, the conclusion of Theorem~\ref{Thm: general dual validity}\ref{thm: general asymptotic validity} holds under Condition~\ref{cond: (A,B) moments}, and that of Theorem~\ref{Thm: general dual validity}\ref{thm: general asymptotic exactness} holds under Condition~\ref{cond: (A,B) entry-wise zero mean}.
\end{theorem}

Assumption~\ref{cond: two-way conditional independence} of Theorem~\ref{Thm: two-way cluster dual validity} applies the two-way clustering structure of \citet{cameron2011robust} to (a) the observations unconditionally and (b) either the residualized regressor or the residualized error conditional on the other. Assumption~\ref{cond: local neighborhood rates} bounds the number of the units correlated with any given unit. When $m_n$ is bounded, this neighborhood size can grow as $o(n^{1/4})$. Assumption~\ref{cond: local conditional mean quadratic} always holds under Condition~\ref{cond: (A,B) entry-wise zero mean} since $\e(\bA\mid\bB)=\bzero$. Under Condition~\ref{cond: (A,B) moments} alone, $\e(\bA\mt\bB\mid\bB)=0$. Assumption~\ref{cond: local conditional mean quadratic} bounds how negative the $\bW$-weighted quadratic form of $\e(\bA\odot\bB\mid\bB)$ can be.

\subsection{Spatial correlation robust standard error}
\label{sec: spatial validity}

Let $\bW$ be the spatial weight matrix in \eqref{eqn: spatial kernel weights}.
The observation locations are fixed points in $\mathbb R^{d_0}$, with $d_0$ independent of $n$.

Let $\bar\alpha(r)$ and $\bar\alpha_{\bb}(r)$ be the unconditional and conditional spatial $\alpha$-mixing coefficients in Definition~\ref{def: spatial alpha mixing} of the supplement.

\begin{theorem}
\label{Thm: spatial dual validity}
Suppose Condition~\ref{cond: approximation general} and the following assumptions hold for one choice of $(\bA,\bB)$.
\begin{enumerate}[label=(\arabic*), ref=(\arabic*), leftmargin=*]
\item \label{cond: spatial alpha mixing}
The locations are uniformly separated, with $d_{ij}\geq c_0>0$ for all $i\ne j$ and all $n$. There are constants $C,c_1>0$ such that for each $n$ and $\mathcal L(\bB)$-almost every $\bb$,
\begin{equation}
\max\{\bar\alpha(r),\bar\alpha_{\bb}(r)\}\leq C e^{-c_1r}
\quad\text{for every }r>0.
\label{eqn: spatial alpha mixing}
\end{equation}
\item \label{cond: spatial weights}
Let $h_n\to\infty$ and let $K:[0,\infty)\to[0,1]$ satisfy $K(0)=1$, $K(u)=0$ for $u>1$, and $1-K(u)\leq Cu$ for $0\leq u\leq1$.
\item \label{cond: spatial neighborhood rates} Let $\rho_n=2\log(n+1)/c_1$ and define
\begin{equation}
D_n=\max_{1\leq i\leq n}\#\{j:d_{ij}\leq \max\{h_n,\rho_n\}\}.
\label{eqn: spatial neighborhood size}
\end{equation}
For this $D_n$, the rate in \eqref{eqn: local dependence approximation rates} in Theorem~\ref{Thm: two-way cluster dual validity} holds.
\item \label{cond: spatial conditional mean quadratic} With the spatial weights $\bW$, \eqref{eqn: local negative mean contribution} in Theorem~\ref{Thm: two-way cluster dual validity} holds.
\end{enumerate}
For this choice and the weights in \eqref{eqn: spatial kernel weights}, the conclusion of Theorem~\ref{Thm: general dual validity}\ref{thm: general asymptotic validity} holds under Condition~\ref{cond: (A,B) moments}, and that of Theorem~\ref{Thm: general dual validity}\ref{thm: general asymptotic exactness} holds under Condition~\ref{cond: (A,B) entry-wise zero mean}.
\end{theorem}

As in the spatial framework of \citet{conley1999gmm}, assumption~\ref{cond: spatial alpha mixing} of Theorem~\ref{Thm: spatial dual validity} places a weak dependence assumption. It generalizes Assumption~\ref{cond: (A, B) mixing and moments} of Theorem~\ref{Thm: AN of tHAC} to the spatial dimension. Assumption~\ref{cond: spatial weights} is analogous to the condition on the kernel function in Theorem~\ref{Thm: AN of tHAC}. Assumptions~\ref{cond: spatial neighborhood rates} and~\ref{cond: spatial conditional mean quadratic} are analogs of Assumptions~\ref{cond: local neighborhood rates} and~\ref{cond: local conditional mean quadratic} in Theorem~\ref{Thm: two-way cluster dual validity}.

\subsection{An extension to non-robust standard error}
\label{subsec: the double validity of olst}

Lastly, we revisit the non-robust standard error, which does not have the form of the denominator of \eqref{eqn: FWL t_mathcalA = inner product over quadratic form}.
Let $\widehat{\sigma}^2=n\inverse\|\widehat{\bepsilon}\|_2^2$ and let $\bfe_1$ be the first standard basis vector in $\mathbb R^{1+d}$.
The non-robust standard error satisfies
$\mathrm{SE}_{\mathrm{nr}}^2=\widehat{\sigma}^2\bfe_1\mt(\bM\mt\bM)\inverse\bfe_1$.
\mbox{The corresponding $t$-statistic is}
\begin{equation}
t_{\mathrm{nr}}
=\frac{\widehat{\beta}-\beta}{\mathrm{SE}_{\mathrm{nr}}}
=\frac{\sqrt n\,\bX_\perp\mt\bepsilon_\perp}
{\|\bX_\perp\|_2\|\widehat{\bepsilon}\|_2},
\label{eqn: tOLS FWL}
\end{equation}
with reference counterpart
\begin{equation}
\tilde t_{\mathrm{nr}}
=\frac{\sqrt n\,\widetilde{\bX}_\perp\mt\widetilde{\bepsilon}_\perp}
{\|\widetilde{\bX}_\perp\|_2\|\widetilde{\bepsilon}_\perp\|_2}.
\label{eqn: tnr*}
\end{equation}

\begin{theorem}
\label{Thm: AN of tnr}
Suppose Condition~\ref{cond: approximation general} and the following assumptions hold for one choice of $(\bA,\bB)$.
\begin{enumerate}[label=(\arabic*), ref=(\arabic*), leftmargin=*]
\item For each $n$, $(Y_i,X_i,\bZ_i)$ are independent across $i$.
\item \label{cond: (A,B) homoskedasticity}
For each $n$, there is a function $\sigma:\mathbb R^n\to[0,\infty)$ such that
\[
\e(A_i^2\mid\bB)=\sigma^2(\bB)
\quad\text{almost surely for }i=1,\dots,n.
\]
\end{enumerate}
For this choice, the conclusion of Theorem~\ref{Thm: general dual validity}\ref{thm: general asymptotic validity} holds under Condition~\ref{cond: (A,B) moments}, and that of Theorem~\ref{Thm: general dual validity}\ref{thm: general asymptotic exactness} holds under Condition~\ref{cond: (A,B) entry-wise zero mean}, with $t_{\mathcal A}$ replaced by $\olst$.
\end{theorem}

Theorem~\ref{Thm: AN of tnr} assumes independent observations and equal conditional second moments. For example, with only an intercept as a control, a binary treatment assigned independently of the errors with common probability $p$ has conditional second moment $p(1-p)$ after centering, even if error variances differ across units. The Gaussian random design of \citet{zhang2024random} provides another example with $\bA=\widetilde{\bX}_\perp$ and $\bB=\widetilde{\bepsilon}_\perp$.

\par}

\section{Practical Relevance and Empirical Illustration}
\label{sec: simulation studies}

\subsection{Practical relevance}
\label{subsec: practical relevance}

Recall the practical asymmetry discussed in Section~\ref{sec: Intro}.
Our theory shows that the residualized regressor and the residualized error play symmetric roles in determining the validity of $t$-statistics.
In empirical applications, the two components are often not equally transparent.
The dependence structure of the error is usually unobserved, since the errors are themselves unobserved.
As a result, the researcher must justify the choice based on substantive domain knowledge.
By contrast, the dependence structure of the regressor can be easier to test as it only involves observables.
In experiments or quasi-experiments, it can be motivated by the design.
This asymmetry suggests a practical principle: when the error dependence is hard to justify, researchers may instead choose the nonstandard standard error to match the dependence structure of the regressor.
The following four illustrations examine this principle for cluster-robust, HAC, two-way clustered, and spatial correlation robust standard errors.

\subsection{Cluster-robust standard error}
\label{subsec: PUMS data}

\subsubsection{Empirical data background}

To illustrate the practical asymmetry between $\bX$ and $\bepsilon$ and the finite-sample implications of the dual-validity principle in $\lzt$, we study the relationship between
personal income and household property value using the 2024 1-Year data from the American Community Survey.\footnote{The Public Use Microdata Sample (PUMS) is available at \url{https://www.census.gov/programs-surveys/acs/microdata/access.html}.}
Since property value is measured at the household level, we retain the member with the highest income in each household.
We exclude individuals younger than 18 and households with zero income or zero property value. The resulting sample contains $n = 980{,}254$ representative individuals.

In our analysis, $\bX \in \mathbb{R}^n$ denotes log personal income, $\bY \in
\mathbb{R}^n$ denotes log household property value, and $\bZ \in \mathbb{R}^{n
\times 33}$ includes an intercept and controls for educational attainment, age,
sex, marital status, disability status, race, household language indicators,
units in structure, number of rooms, and housing vintage categories.

The PUMS data have a nested geographic structure. The United States is partitioned into
nine census divisions; each division contains multiple states; and each state
contains multiple Public Use Microdata Areas (PUMAs), each covering at least
100,000 individuals. Following the simplified clustering framework in
\citet{barrios2012clustering}, we consider the linear model
$\bY = \bX \beta + \bZ \bgamma + \bepsilon$ together with the decomposition
$\bX = \bZ \boldsymbol{\eta} + \widetilde{\bX}_\perp$, where
$\bepsilon \sim \mathcal{N}(\bzero_n, \bOmega_\epsilon)$ and
$\widetilde{\bX}_\perp \sim \mathcal{N}(\bzero_n, \bOmega_X)$.
We specify $\bOmega_\epsilon$ for $\bepsilon$ using a nested variance-components structure:
\begin{equation}
\bOmega_\epsilon
=
\begin{cases}
\sigma_{\epsilon,e}^2 + \sigma_{\epsilon,P}^2 + \sigma_{\epsilon,S}^2 + \sigma_{\epsilon,D}^2, & i=j,\\
\sigma_{\epsilon,P}^2 + \sigma_{\epsilon,S}^2 + \sigma_{\epsilon,D}^2, & i\neq j,\ P_i=P_j,\\
\sigma_{\epsilon,S}^2 + \sigma_{\epsilon,D}^2, & P_i \neq P_j,\ S_i=S_j,\\
\sigma_{\epsilon,D}^2, & S_i \neq S_j,\ D_i=D_j,\\
0, & \text{otherwise},
\end{cases}
\label{eqn: spatial Omega}
\end{equation}
where $P_i$, $S_i$, and $D_i$ denote the PUMA, state, and division for individual $i$.
The covariance matrix $\bOmega_X$ for $\widetilde{\bX}_\perp$ is defined analogously, with variance components $\sigma_{X,e}^2$, $\sigma_{X,P}^2$, $\sigma_{X,S}^2$, and $\sigma_{X,D}^2$.

Using least squares residuals $\widehat{\bepsilon}$ and ${\bX}_\perp$ as approximations to $\bepsilon$ and $\widetilde{\bX}_\perp$, respectively, we estimate the variance components in $\bOmega_\epsilon$ and $\bOmega_X$ by maximum likelihood.
Table~\ref{tab: sigma P S D e} reports the estimated variance components.
Overall, $\bOmega_X$ displays substantially weaker spatial dependence than $\bOmega_\epsilon$.
In particular, $\sigma_{X,D}$ is small
relative to $\sigma_{\epsilon,D}$, which indicates weak spatial dependence across states within the divisions in $\widetilde{\bX}_\perp$.

\begin{table}[h]
    \centering
    \caption{Variance Components}
    \begin{tabular}{c c | c c}
    \toprule
     Parameter &  Estimate  & Parameter &  Estimate  \\
     \midrule
     $\sigma_{\epsilon, e}$ & 0.862 & $\sigma_{X, e}$ & 0.789 \\
     $\sigma_{\epsilon, P}$ & 0.184 &  $\sigma_{X, P}$ & 0.137 \\
     $\sigma_{\epsilon, S}$ & 0.195 & $\sigma_{X, S}$ & 0.093 \\
     $\sigma_{\epsilon, D}$ & 0.253 & $\sigma_{X, D}$ & 0.079 \\
     \bottomrule
    \end{tabular}
    \label{tab: sigma P S D e}
\end{table}

\subsubsection{Semi-synthetic simulation based on PUMS data}

We conduct a semi-synthetic simulation calibrated to the PUMS estimates.
We vary $\sigma_{X,D}$ over $0$, its point estimate $0.079$ in Table~\ref{tab: sigma P S D e}, and the endpoints of its $68\%$ and $95\%$ profile likelihood confidence intervals.
All other variance components in $\bOmega_\epsilon$ and $\bOmega_X$ remain fixed at their estimates in Tables~\ref{tab: sigma P S D e}.
We estimate $\beta=0.276$, $\bgamma$, and $\boldsymbol{\eta}$ from the empirical data and hold them fixed across replications.
We also hold the covariate matrix $\bZ\in\mathbb{R}^{n \times 33}$ fixed at its empirical values.

For each replication, we draw $\widetilde{\bX}_\perp \sim \mathcal{N}(\bzero_n, \bOmega_X)$ and set $\bX = \bZ\boldsymbol{\eta} + \widetilde{\bX}_\perp$.
We generate $\bepsilon \sim \mathcal{N}(\bzero_n, \bOmega_\epsilon)$ and then set the outcome to $\bY = \bX\beta + \bZ\bgamma + \bepsilon$.

\begin{figure}[!htb]
        \begin{subfigure}[b]{0.45\textwidth}
         \includegraphics[width=\linewidth]{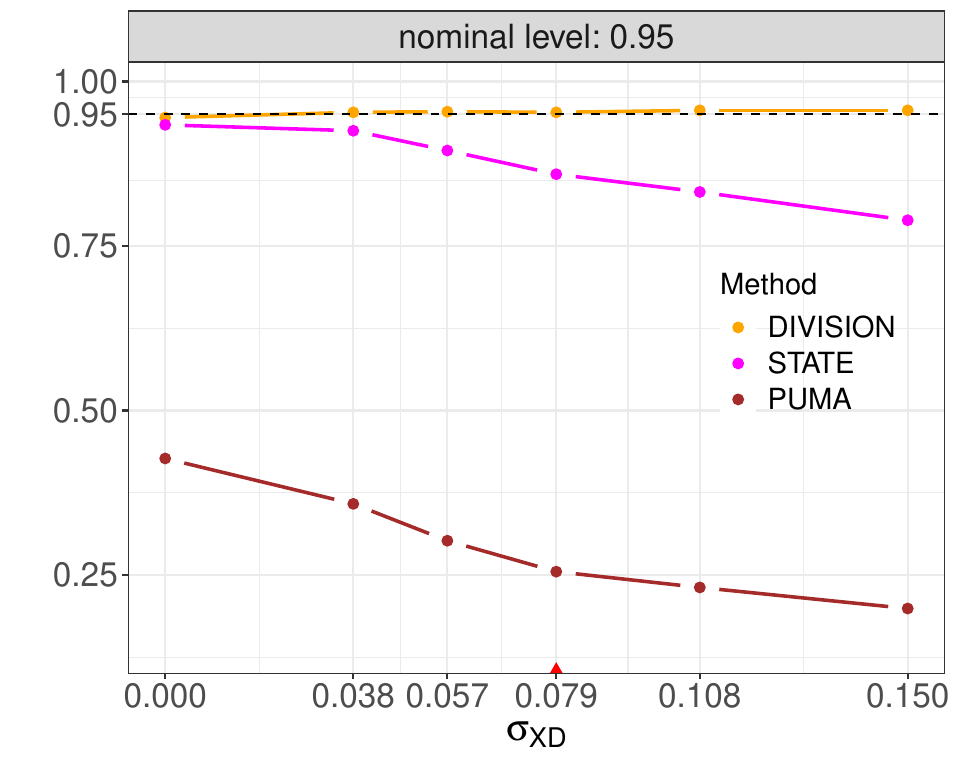}
                \caption{}
                \label{fig: PUMS_BM_cp}
        \end{subfigure}%
        \begin{subfigure}[b]{0.45\textwidth}
          \includegraphics[width=\linewidth]{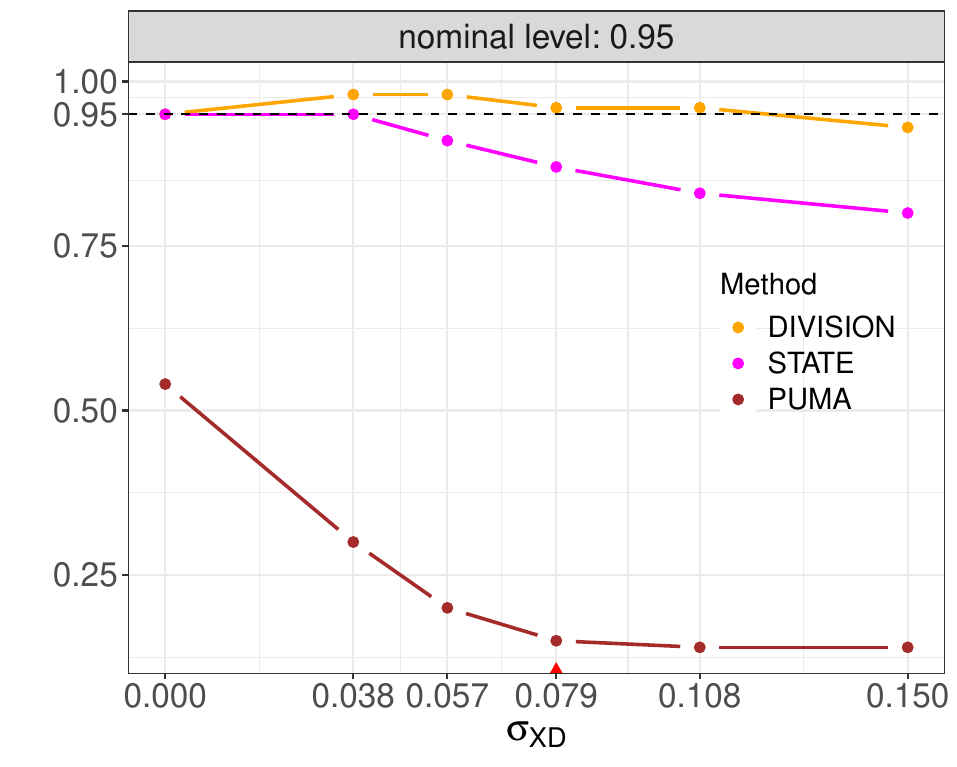}
                \caption{}
               \label{fig: PUMS_WCB_cp}
        \end{subfigure}%

        \caption{
        Coverage probabilities under varying $\sigma_{X,D}$ using cluster-robust
standard errors at the division (orange), PUMA (brown), and state (magenta) levels with the Bell-McCaffrey adjustment in (a) and wild cluster bootstrap in (b).
        }
       \label{fig: PUMS_Simu}
\end{figure}

We evaluate coverage for cluster-robust inference when clustering at the division, state, and PUMA levels.
Specifically, the weight matrix $\bW$ in \eqref{eqn: cov(bethat, gammhat) estimator sandwich form} is block diagonal with blocks $\bone\bone\mt$, where the number of clusters equals 9 at the division level, 51 at the state level, and 2{,}462 at the PUMA level.
Figure~\ref{fig: PUMS_Simu} reports empirical coverage based on 1{,}000 replications.
To address unbalanced cluster sizes and the small number of divisions, we implement the Bell--McCaffrey adjustment \citep{bell2002bias} and the wild cluster bootstrap \citep{roodman2019fast, mackinnon2023fast}.

Our theory implies that inference remains valid when $\bW$ captures the cluster structure in either $\widetilde{\bX}_\perp$ or $\widetilde{\bepsilon}_\perp$. Figure~\ref{fig: PUMS_Simu} is consistent with this expectation.
Division-level clustering performs best, because the division structure is present in both $\widetilde{\bX}_\perp$ and $\widetilde{\bepsilon}_\perp$, so the corresponding $\bW$ aligns with the dependence in both components.

State-level clustering is valid when $\sigma_{X,D}=0$, and coverage declines as $\sigma_{X,D}$ increases. When $\sigma_{X,D}=0$, $\widetilde{\bX}_\perp$ exhibits independence across states, while $\widetilde{\bepsilon}_\perp$ remains dependent.
State-level clustering therefore correctly captures the design-side clusters, and dual validity yields near-nominal coverage.
As $\sigma_{X,D}$ increases, dependence in $\widetilde{\bX}_\perp$ extends across states.
Because $\widetilde{\bepsilon}_\perp$ already contains strong dependence within divisions, states, and PUMAs, state-level clustering no longer matches the dependence in either $\widetilde{\bX}_\perp$ or $\widetilde{\bepsilon}_\perp$, and coverage deteriorates.

Notably, as $\sigma_{X,D}$ increases, the state-level coverage declines only gradually.
When both the design and the error components exhibit cross-state dependence, the behavior of $\lzt$ is driven by the \emph{weaker} of the two dependence structures.
In this setting, strong dependence in $\widetilde{\bepsilon}_\perp$ does not invalidate inference; instead, coverage deteriorates only as dependence in $\widetilde{\bX}_\perp$ becomes non-negligible gradually.
This adaptive behavior, where inference is governed by the weaker source of dependence, illustrates the practical content of dual validity, and also echoes the rule of thumb that one should ``cluster" at the level of variation of the regressor of interest \citep{angrist2009mostly,barrios2012clustering,adao2019shift,abadie2023should}.

Finally, PUMA-level clustering performs poorly. In this design, the dependence across PUMAs is present in both $\widetilde{\bX}_\perp$ and $\widetilde{\bepsilon}_\perp$, so the PUMA-level $\bW$ fails to isolate a valid cluster structure in either component, leading to low coverage.

\subsection{HAC standard error}
\label{subsec: HAC for Union Data}

\subsubsection{Empirical data background}

In this section, we consider a panel-data setting based on the empirical analysis in Section~V.C of \citet{farber2021unions}, which studies
the relationship between union density and income inequality across U.S.\ states.
We take the top-10\% income share as the outcome variable $Y$ and union density as the regressor of interest $X$.
The additional covariates $\bZ$ consist of two components:
(i) 19 continuous or categorical controls, including skill shares, industry employment shares, log income, tax-related variables, minimum wage,
the top marginal tax rate, a policy liberalism index, and an indicator for Democratic control of state government; and
(ii) 199 fixed effects capturing state effects, year effects, and South-by-year interactions.

The data have a panel structure with observations measured at the state--year level for 47 U.S.\ states from 1938 to 2014.
So we view the sample as 47 time series with 77 time points.
For state $s$, the model $\bY_s = \bX_s \beta + \bZ_s \bgamma + \bepsilon_s$ has $\bY_s, \bX_s \in \mathbb{R}^{77}$, which denote the top-10\% income share and union density for state $s$ over 77 years, respectively.
The covariate matrix $\bZ_s \in \mathbb{R}^{77 \times d}$ contains the remaining controls, with $d=218$.
The full dataset includes $47 \times 77 = 3{,}619$ state--year observations.

\begin{figure}[!htb]
        \begin{subfigure}[b]{0.45\textwidth}
         \includegraphics[width=\linewidth]{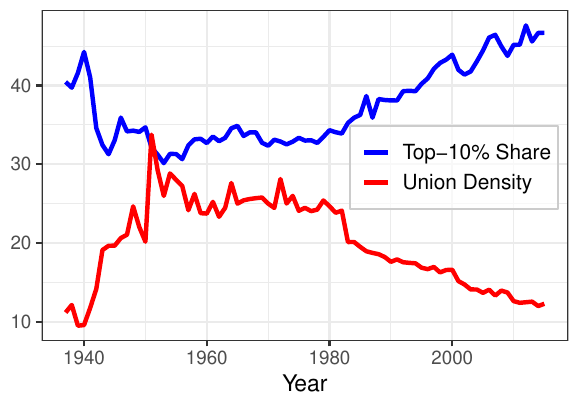}
                \caption{}
                \label{fig: UnionDensity_vs_Top10Share}
        \end{subfigure}%
        \begin{subfigure}[b]{0.45\textwidth}
          \includegraphics[width=\linewidth]{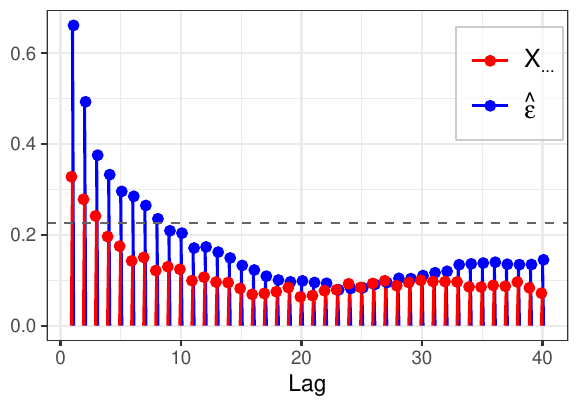}
                \caption{}
               \label{fig: abs(ACF)_ave_across_states_c}
        \end{subfigure}%

        \caption{
        (a) The negative effect of union density on the income inequality.
        (b) State-averaged absolute values of the ACFs of $\widehat{\bepsilon}_s$ and $\widehat{\bX}_{s,\perp}$.
        }
       \label{fig: Union Data}
\end{figure}

Figure~\ref{fig: UnionDensity_vs_Top10Share} reproduces the negative association between union density and income inequality documented by \citet{farber2021unions}.
The plotted time series represent annual averages of the top-10\% income share and union density across states.

We assume that $\bX_s = \bZ_s \boldsymbol{\eta} + \widetilde{\bX}_{s,\perp}$.
Using the empirical data, we obtain residuals $\widehat{\bepsilon}_s$ and $\bX_{s,\perp}$ from the corresponding outcome and design regressions.
For each state $s=1,\dots,47$, we compute the autocorrelation functions (ACFs) $\widehat{\rho}_{\epsilon,s}(\ell)$ and $\widehat{\rho}_{X,s}(\ell)$ at lag $\ell$ based on $\widehat{\bepsilon}_s$ and $\bX_{s,\perp}$, respectively.
Figure~\ref{fig: abs(ACF)_ave_across_states_c} reports the average absolute ACFs across states for lags $\ell=1,\dots,40$.
It shows substantially stronger serial correlation in the residuals than the regressor, which highlights the practical asymmetry between the regressor and the error.
The dependence structure in the error is considerably more challenging to model than that in the regressor.

\subsubsection{Semi-synthetic simulation based on the panel data}

In our simulation, we extract $\beta=-2.59$, along with $\bgamma$, $\boldsymbol{\eta}$, and the covariates $\bZ_s$, from the real data and hold them fixed across replications.
In each replication, the stochastic components $\bepsilon_s$ and $\widetilde{\bX}_{s,\perp}$ are regenerated.

Specifically, for each state $s$, the sequence $\widetilde{\bX}_{s,\perp} = (\widetilde{X}_{\perp,s,1},\dots, \widetilde{X}_{\perp,s,77})$ is generated from an AR(1) process $\widetilde{X}_{\perp,s,t} = \phi_X \widetilde{X}_{\perp,s,t-1} + U_{X,s,t}$, with $U_{X,s,t} \sim N(0,\sigma_X^2)$, where $\phi_X=0.31$ and $\sigma_X=0.07$ are estimated from the data.
The processes $\widetilde{\bX}_{s,\perp}$ are generated independently across states for simplicity.
Similarly, the errors $\bepsilon_s$ follow independent AR(1) processes with $\phi_\epsilon=0.66$ and innovation variance $\sigma_\epsilon^2=2.15$.

To introduce additional dependence, besides the AR(1) process, we add two common shocks, $f_1,f_2 \stackrel{i.i.d.}{\sim} N(0,1)$, to either $\bepsilon$ or $\widetilde{\bX}_\perp$.
These shocks mimic, respectively, the diffusion of the internet across western states after 1983, and the financial crisis affecting northeastern states after 2009.
Specifically, we add $\kappa^{1/2}\sigma_\epsilon (f_1 \boldsymbol{l}_1 + f_2 \boldsymbol{l}_2)$ to $\bepsilon$, or, $\kappa^{1/2}\sigma_X (f_1 \boldsymbol{l}_1 + f_2 \boldsymbol{l}_2)$ to $\widetilde{\bX}_\perp$, where $\kappa>0$ controls the shock magnitude, and the indicator vectors $\boldsymbol{l}_1$ and $\boldsymbol{l}_2$ identify the affected state--year observations.
With $\bX_s = \bZ_s \boldsymbol{\eta} + \widetilde{\bX}_{s,\perp}$, the outcome is generated as $\bY_s = \bX_s \beta + \bZ_s \bgamma + \bepsilon_s$.

\begin{figure}[!htb]
\centering
 \includegraphics[width=0.5\linewidth]{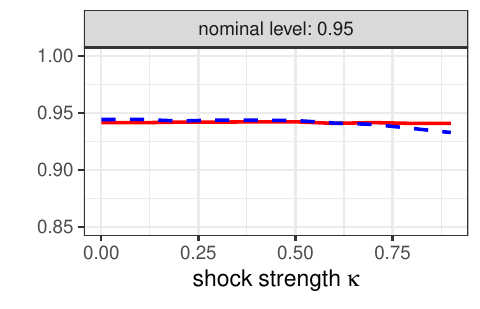}
        \caption{
        Coverage probabilities under varying shock strengths $\kappa$ when the shocks are added to $\bepsilon$ (solid) or $\bX$ (dashed).
        }
       \label{fig: 1121_cp_L1L5L20_0.05_sameseed}
\end{figure}

Although these common shocks induce strong cross-sectional dependence in $\bepsilon$ or $\widetilde{\bX}_\perp$ that cannot be captured by conventional standard error adjustments, the serial correlation in the other side can be addressed by HAC standard errors.
So we construct $\bW=\mathrm{diag}(\bW_1,\dots,\bW_{47})$, where each $\bW_s$ uses Bartlett weights with lag $L = 20$.
Given the relatively short time dimension, we apply the HC1 adjustment \citep{mackinnon1985some} with critical value from $t$-distribution with Satterthwaite effective degrees-of-freedom correction based on state-level contributions \citep{satterthwaite1946approximate}.
Figure~\ref{fig: 1121_cp_L1L5L20_0.05_sameseed} reports coverage probabilities based on 10,000 replications for different shock magnitudes $\kappa$.

Consistent with Theorem~\ref{Thm: AN of tHAC}, inference remains valid so long as
the weighting matrix captures dependence in either the design or the error.
When the common shocks are added to $\bepsilon$, HAC weighting fails to capture dependence in $\bepsilon$ but successfully accommodates serial correlation in $\widetilde{\bX}_{s,\perp}$.
Conversely, adding shocks to $\bX$ breaks the HAC accommodation in it but HAC remains successfully in capturing the serial correlation in $\epsilon_{s}$.
As a result, coverage remains stable even as the shock strength $\kappa$ increases.

{
\subsection{Two-way clustered standard error}
\label{subsec: kimia two-way clustering}

\subsubsection{Empirical data background}

\citet{henn2025monopoly} study how the Congolese army's Kimia II campaign affected attacks on civilians by the Forces d\'emocratiques de lib\'eration du Rwanda (FDLR). We consider the lagged-outcome specification with a targeted-village trend in their Supplementary Table~B.6, column~(4). The sample consists of 3,281 village--year observations from 193 villages in North and South Kivu. The outcome $Y_{vt}$ indicates whether an FDLR attack was reported in village $v$ in year $t$. Let $D_v$ indicate whether village $v$ was targeted by Kimia II. The regressor of interest is $X_{vt}=D_v\mI\{t>2009\}$. The controls $\bZ$ include an intercept, the lagged attack indicator $Y_{v,t-1}$, an indicator for targeted villages from 2005 onward, $D_v\mI\{t>2004\}$, and the targeted-village linear trend $D_vt$. We obtain $\widehat\beta=0.2016$ using the authors' \href{https://doi.org/10.5281/zenodo.8370126}{replication package}. The authors cluster the standard errors by village and by chiefdom--year.

\subsubsection{Testing the added clustering dimension}

Let $g_i\in\{1,\ldots,G\}$ denote the chiefdom--year of observation $i$ and $h_i$ its village. For either choice of $(\bA,\bB)$ in Section~\ref{subsec: general conditions}, write $\bA_g=(A_i)_{i:g_i=g}$. The null of one-way clustering by chiefdom--year is
\begin{equation}
\begin{aligned}
H_0\colon\quad &\e(\bA\mid\bB)=\mathbf{0}_n,\quad\text{and}\\
&\bA_1,\ldots,\bA_G\text{ are mutually independent conditional on }\bB .
\end{aligned}
\label{eqn: chiefdom-year clustering null}
\end{equation}

Under \eqref{eqn: chiefdom-year clustering null}, observations $i$ and $j$ with $h_i=h_j$ and $g_i\ne g_j$ satisfy $\e(A_iA_j\mid\bB)=\e(A_i\mid\bB)\e(A_j\mid\bB)=0$. To test the null hypothesis, we use the studentized score-variance statistic of \citet[Remark~9]{mackinnon2023testing}. For a score vector $\ba=(a_1,\ldots,a_n)\mt$, note that
\begin{equation}
\underbrace{\sum_h \left(\sum_{i:\,h_i=h} a_i\right)^2}_{\text{by village}}
-
\underbrace{\sum_h\sum_{g=1}^G
  \left(\sum_{i:\,h_i=h,\ g_i=g} a_i\right)^2}_{\text{by village and chiefdom--year}}
=
\sum_{\substack{i,j:\,h_i=h_j\\g_i\ne g_j}} a_i a_j .
\label{eqn: village score sums}
\end{equation}
Expanding the squares in \eqref{eqn: village score sums} cancels all products from the same village and chiefdom--year, leaving only pairs from the same village in different chiefdom--years. For the Kimia II coefficient, the score vector is $\bX_\perp\odot\widehat{\bepsilon}$. We also apply the statistic separately to $\bX_\perp$ and $\widehat{\bepsilon}$.

Following their Algorithm~1, we draw independent Rademacher multipliers $\xi_{r,1},\ldots,\xi_{r,G}$, one per chiefdom--year, in each of $R=10{,}000$ wild bootstrap draws. The refitted vectors are
\begin{equation}
\ba_r^\star =
\begin{cases}
(\bI_n-\bP_{\bZ})(\xi_{r,g_i}a_i)_{i=1}^n, & \ba=\bX_\perp,\\
(\bI_n-\bP_{\bM})(\xi_{r,g_i}a_i)_{i=1}^n, & \ba=\widehat{\bepsilon}.
\end{cases}
\label{eqn: cluster bootstrap projections}
\end{equation}
For the coefficient score, we hold $\bX_\perp$ fixed and multiply it entrywise by the refitted residuals in \eqref{eqn: cluster bootstrap projections}. Let $H$ be the number of villages. Set $k=d$ for the regressor test and $k=d+1$ for the residual tests. For $m$ clusters, the finite-sample correction is $c_m=\{m/(m-1)\}\{(n-1)/(n-k)\}$. Each observed village--chiefdom--year cell contains one observation, so there are $n$ such cells. For a score vector $\bs=(s_1,\ldots,s_n)\mt$, the studentized statistic is
\begin{equation}
T(\bs)=
\frac{c_H\displaystyle\sum_{h=1}^{H}\left(\sum_{i:\,h_i=h}s_i\right)^2
      -c_n\displaystyle\sum_{i=1}^{n}s_i^2}
     {\left(4\displaystyle\sum_{\substack{i<j:\,h_i=h_j}}s_i^2s_j^2\right)^{1/2}} .
\label{eqn: kimia studentized statistic}
\end{equation}
The numerator in \eqref{eqn: kimia studentized statistic} applies the two finite-sample corrections to \eqref{eqn: village score sums}. The denominator sums over distinct pairs of observations in the same village. For the observed scores $\ba$ and the corresponding bootstrap scores $\ba_r^\star$, we compute $\widehat\tau=T(\ba)$ and $\widehat\tau_r^\star=T(\ba_r^\star)$. The two-sided bootstrap $p$-value is
\begin{equation}
\widehat p = \frac{1}{R}\sum_{r=1}^R
\mathbb I\bigl\{|\widehat\tau_r^\star|>|\widehat\tau|\bigr\}.
\label{eqn: kimia bootstrap p-value}
\end{equation}

\begin{table}[!htbp]
\centering
\caption{Two-sided wild bootstrap $p$-values and standard errors for the Kimia II coefficient. One-way clustering is by chiefdom--year.}
\label{tab: kimia clustering diagnostics}
\begin{tabular}{rrrrr}
\toprule
\multicolumn{3}{c}{Bootstrap $p$-value} & \multicolumn{2}{c}{Standard error} \\
\cmidrule(lr){1-3}\cmidrule(lr){4-5}
$\bX_\perp$ & $\widehat{\bepsilon}$ & Coefficient score & One-way & Two-way \\
\midrule
0.2487 & 0.0294 & 0.1832 & 0.0344 & 0.0547 \\
\bottomrule
\end{tabular}
\end{table}

Table~\ref{tab: kimia clustering diagnostics} reports the bootstrap $p$-values from \eqref{eqn: kimia bootstrap p-value} and finite-sample-adjusted standard errors. Only the residual test rejects at the 5\% level, with a positive statistic. Our dual validity suggests that one-way clustering by chiefdom--year may suffice. It reduces the standard error by 37.1\%.

\subsection{Spatial correlation robust standard error}
\label{subsec: mississippi flood}

\subsubsection{Empirical data background}

\citet{hornbeck2014levee} study how the Great Mississippi Flood of 1927 affected agricultural development in the American South. We adapt the cross-sectional regression used in their Conley calculation for the 1960 estimate in Table~5, column~(6). The sample consists of 163 counties. The outcome $Y$ is the change from 1925 to 1960 in the log value of farmland and buildings per county acre. The regressor of interest $X$ is the number of acres reported flooded by the Red Cross in 1927 divided by county acreage in 1920. We include the mapped fraction of the county flooded as an additional control. We selected this specification after examining alternative flood measures, samples, and bandwidths. The remaining controls in $\bZ$ include an intercept, state fixed effects, log farmland and building values in 1900, 1910, 1920, and 1925, distance to the Mississippi River, cotton and corn suitability, terrain ruggedness, county centroid coordinates, and log per capita spending in five New Deal program categories. We obtain $\widehat\beta=0.2705$ for the coefficient on Red Cross flood share using the authors' \href{https://doi.org/10.3886/E112749V1}{replication package}.

\subsubsection{Testing for spatial dependence}

For either choice of $(\bA,\bB)$ in Section~\ref{subsec: general conditions}, the null of conditional independence across counties is
\begin{equation}
\begin{aligned}
H_0\colon\quad &\e(\bA\mid\bB)=\mathbf{0}_n,\quad\text{and}\\
&A_1,\ldots,A_n\text{ are mutually independent conditional on }\bB .
\end{aligned}
\label{eqn: flood spatial independence null}
\end{equation}

Let $(s_{i1},s_{i2})$ be the projected centroid coordinates of county $i$ in miles. We use the bandwidth $h=200$ miles considered by \citet[footnote~24]{hornbeck2014levee}. The authors' Conley calculation uses the product of two Bartlett weights,
\begin{equation}
\bW_{ij}(h)=\prod_{k=1}^2 \max\{1-|s_{ik}-s_{jk}|/h,0\}.
\label{eqn: flood spatial weights}
\end{equation}
Under \eqref{eqn: flood spatial independence null}, $\e(A_i A_j\mid\bB)=0$ for every $i\ne j$. For a centered vector $\ba=(a_1,\ldots,a_n)\mt$, we use Moran's statistic \citep{moran1950notes} with the weights in \eqref{eqn: flood spatial weights},
\begin{equation}
I_h(\ba)=\frac{n}{\sum_{i\ne j}\bW_{ij}(h)}
          \frac{\sum_{i\ne j}\bW_{ij}(h)a_i a_j}{\sum_i a_i^2}.
\label{eqn: flood Moran statistic}
\end{equation}
Equation~\eqref{eqn: flood Moran statistic} measures the weighted association between entries at nearby counties.

We evaluate \eqref{eqn: flood Moran statistic} at $\bX_\perp$ and at the OLS residuals $\widehat{\bepsilon}$. For each regression, we use the residual-based wild bootstrap of \citet{lin2011size}. Let $h_i$ be the leverage score of unit $i$. Following equation~(3) of \citet{lin2011size}, we define the adjusted residual for county $i$ as
\begin{equation}
\widetilde a_i
=\sqrt{\frac{n}{n-1}}\left(
\frac{a_i}{\sqrt{1-h_i^2}}
-\frac{1}{n}\sum_{j=1}^n\frac{a_j}{\sqrt{1-h_j^2}}
\right).
\label{eqn: flood adjusted residual}
\end{equation}

We implement the wild bootstrap procedure of \citet{lin2011size} as follows. In draw $r$, we sample indices $J_{r1},\ldots,J_{rn}$ independently and uniformly from $\{1,\ldots,n\}$. Thus county $i$ receives the adjusted residual $\widetilde a_{J_{ri}}$ from \eqref{eqn: flood adjusted residual}. Independently of these indices, we draw independent multipliers $\xi_{r1},\ldots,\xi_{rn}$. The symmetric (Rademacher) multiplier takes the values $-1$ and $1$ with equal probability. The asymmetric (Mammen) multiplier takes the value $(1-\sqrt{5})/2$ with probability $(1+\sqrt{5})/(2\sqrt{5})$ and $(1+\sqrt{5})/2$ otherwise. Refitting with the original design gives
\begin{equation}
\ba_r^\star =
\begin{cases}
(\bI_n-\bP_{\bZ})(\xi_{ri}\widetilde a_{J_{ri}})_{i=1}^n, & \ba=\bX_\perp,\\
(\bI_n-\bP_{\bM})(\xi_{ri}\widetilde a_{J_{ri}})_{i=1}^n, & \ba=\widehat{\bepsilon}.
\end{cases}
\label{eqn: flood bootstrap refit}
\end{equation}

For each distribution, the two-sided equal-tail $p$-value from $R=10{,}000$ draws is
\begin{equation}
\frac{2}{R}\min\left\{
\sum_{r=1}^R\mathbb I\{I_h(\ba_r^\star)\le I_h(\ba)\},\,
\sum_{r=1}^R\mathbb I\{I_h(\ba_r^\star)>I_h(\ba)\}
\right\}.
\label{eqn: flood spatial bootstrap p-value}
\end{equation}
Standardizing Moran's statistic as in \citet{lin2011size} gives the same $p$-value in \eqref{eqn: flood spatial bootstrap p-value} because the design and spatial weights are fixed across draws.

\begin{table}[!htbp]
\centering
\caption{Moran's statistic and two-sided wild bootstrap $p$-values for the Red Cross flood-share specification. The spatial bandwidth is 200 miles.}
\label{tab: flood spatial diagnostics}
\begin{tabular}{lrrr}
\toprule
 & & \multicolumn{2}{c}{Bootstrap $p$-value} \\
\cmidrule(lr){3-4}
 & Moran's statistic & Symmetric & Asymmetric \\
\midrule
$\bX_\perp$ & $-0.0145$ & 0.1772 & 0.1732 \\
$\widehat{\bepsilon}$ & 0.0265 & 0.0000 & 0.0000 \\
\bottomrule
\end{tabular}
\end{table}

\begin{samepage}
Table~\ref{tab: flood spatial diagnostics} shows that only the residual test rejects spatial independence at the 5\% level with a 200-mile bandwidth. However, neither test for $\bX_\perp$ rejects. Our theory then suggests that the EHW standard error may suffice. Its value of 0.2242 is 22.4\% smaller than the Conley standard error (0.2891).
\par\end{samepage}}

\section{Conclusion}
\label{sec: conclusion}

This paper establishes a dual validity principle for several widely used regression $t$-statistics.
In particular, we show that heteroskedasticity-robust, one-way clustered, two-way clustered, temporal HAC, and spatial correlation robust inference can remain asymptotically valid when the associated nonstandard standard error correctly captures the dependence structure in either the residualized errors or the residualized regressor.
The dual validity is based on a regressor-error symmetry that can unify and extend many existing works yet has not been systematically developed in the robust inference literature.
Dual validity broadens the practical applicability of nonstandard standard errors.
Researchers can examine dependence in the residualized regressor of interest alongside domain-specific evidence about error dependence and choose the simpler adjustment supported by either dependence structure.
Assessing dependence in the residualized regressor uses only observed data, which often makes the justification for the corresponding adjustment more transparent. This leads to a practical asymmetry of dual validity.

\clearpage
\bibliography{ref}

\begin{thebibliography}{}

\bibitem[\protect\citeauthoryear{Abadie, Athey, Imbens, and Wooldridge}{Abadie
  et~al.}{2020}]{abadie2020sampling}
Abadie, A., S.~Athey, G.~W. Imbens, and J.~M. Wooldridge (2020).
\newblock Sampling-based versus design-based uncertainty in regression
  analysis.
\newblock {\em Econometrica\/}~{\em 88\/}(1), 265--296.

\bibitem[\protect\citeauthoryear{Abadie, Athey, Imbens, and Wooldridge}{Abadie
  et~al.}{2023}]{abadie2023should}
Abadie, A., S.~Athey, G.~W. Imbens, and J.~M. Wooldridge (2023).
\newblock When should you adjust standard errors for clustering?
\newblock {\em Q. J. Econ.\/}~{\em 138\/}(1), 1--35.

\bibitem[\protect\citeauthoryear{Abadie, Imbens, and Zheng}{Abadie
  et~al.}{2014}]{abadie2014inference}
Abadie, A., G.~W. Imbens, and F.~Zheng (2014).
\newblock Inference for misspecified models with fixed regressors.
\newblock {\em Journal of the American Statistical Association\/}~{\em
  109\/}(508), 1601--1614.

\bibitem[\protect\citeauthoryear{Adao, Koles{\'a}r, and Morales}{Adao
  et~al.}{2019}]{adao2019shift}
Adao, R., M.~Koles{\'a}r, and E.~Morales (2019).
\newblock Shift-share designs: Theory and inference.
\newblock {\em The Quarterly Journal of Economics\/}~{\em 134\/}(4),
  1949--2010.

\bibitem[\protect\citeauthoryear{Anderson and Taylor}{Anderson and
  Taylor}{1979}]{anderson1979strong}
Anderson, T. and J.~B. Taylor (1979).
\newblock Strong consistency of least squares estimates in dynamic models.
\newblock {\em The annals of Statistics\/}~{\em 7\/}(3), 484--489.

\bibitem[\protect\citeauthoryear{Anderson}{Anderson}{1959}]{anderson1959asymptotic}
Anderson, T.~W. (1959).
\newblock On asymptotic distributions of estimates of parameters of stochastic
  difference equations.
\newblock {\em The Annals of Mathematical Statistics\/}~{\em 30\/}(3),
  676--687.

\bibitem[\protect\citeauthoryear{Andrews}{Andrews}{1991}]{andrews1991heteroskedasticity}
Andrews, D.~W. (1991).
\newblock Heteroskedasticity and autocorrelation consistent covariance matrix
  estimation.
\newblock {\em Econometrica\/}, 817--858.

\bibitem[\protect\citeauthoryear{Angrist and Pischke}{Angrist and
  Pischke}{2009}]{angrist2009mostly}
Angrist, J.~D. and J.-S. Pischke (2009).
\newblock {\em Mostly Harmless Econometrics: An Empiricist's Companion}.
\newblock Princeton University Press.

\bibitem[\protect\citeauthoryear{Arellano et~al.}{Arellano
  et~al.}{1987}]{arellano1987computing}
Arellano, M. et~al. (1987).
\newblock Computing robust standard errors for within-groups estimators.
\newblock {\em Oxford Bulletin of Economics and Statistics\/}~{\em 49\/}(4),
  431--434.

\bibitem[\protect\citeauthoryear{Arkhangelsky, Imbens, Lei, and
  Luo}{Arkhangelsky et~al.}{2024}]{arkhangelsky2024design}
Arkhangelsky, D., G.~W. Imbens, L.~Lei, and X.~Luo (2024).
\newblock Design-robust two-way-fixed-effects regression for panel data.
\newblock {\em Quantitative Economics\/}~{\em 15\/}(4), 999--1034.

\bibitem[\protect\citeauthoryear{Aronow, Samii, and Assenova}{Aronow
  et~al.}{2015}]{aronow2015cluster}
Aronow, P.~M., C.~Samii, and V.~A. Assenova (2015).
\newblock Cluster-robust variance estimation for dyadic data.
\newblock {\em Political Analysis\/}~{\em 23\/}(4), 564--577.

\bibitem[\protect\citeauthoryear{Bai, Liu, Shaikh, and Tabord-Meehan}{Bai
  et~al.}{2026}]{bai2026efficiency}
Bai, Y., J.~Liu, A.~M. Shaikh, and M.~Tabord-Meehan (2026).
\newblock On the efficiency of highly stratified experiments.
\newblock {\em The Annals of Statistics\/}~{\em 54\/}(4), 1979--2004.

\bibitem[\protect\citeauthoryear{Bai, Liu, and Tabord-Meehan}{Bai
  et~al.}{2024}]{bai2024matchedtuples}
Bai, Y., J.~Liu, and M.~Tabord-Meehan (2024).
\newblock Inference for matched tuples and fully blocked factorial designs.
\newblock {\em Quantitative Economics\/}~{\em 15\/}(2), 279--330.

\bibitem[\protect\citeauthoryear{Bai, Romano, and Shaikh}{Bai
  et~al.}{2022}]{bai2022inference}
Bai, Y., J.~P. Romano, and A.~M. Shaikh (2022).
\newblock Inference in experiments with matched pairs.
\newblock {\em Journal of the American Statistical Association\/}~{\em
  117\/}(540), 1726--1737.

\bibitem[\protect\citeauthoryear{Barrios, Diamond, Imbens, and
  Koles{\'a}r}{Barrios et~al.}{2012}]{barrios2012clustering}
Barrios, T., R.~Diamond, G.~W. Imbens, and M.~Koles{\'a}r (2012).
\newblock Clustering, spatial correlations, and randomization inference.
\newblock {\em J. Am. Stat. Assoc.\/}~{\em 107\/}(498), 578--591.

\bibitem[\protect\citeauthoryear{Bartlett}{Bartlett}{1935}]{bartlett1935some}
Bartlett, M.~S. (1935).
\newblock Some aspects of the time-correlation problem in regard to tests of
  significance.
\newblock {\em Journal of the Royal Statistical Society\/}~{\em 98\/}(3),
  536--543.

\bibitem[\protect\citeauthoryear{Bell and McCaffrey}{Bell and
  McCaffrey}{2002}]{bell2002bias}
Bell, R.~M. and D.~F. McCaffrey (2002).
\newblock Bias reduction in standard errors for linear regression with
  multi-stage samples.
\newblock {\em Survey Methodology\/}~{\em 28\/}(2), 169--182.

\bibitem[\protect\citeauthoryear{Bertrand, Duflo, and Mullainathan}{Bertrand
  et~al.}{2004}]{bertrand2004much}
Bertrand, M., E.~Duflo, and S.~Mullainathan (2004).
\newblock How much should we trust differences-in-differences estimates?
\newblock {\em The Quarterly journal of economics\/}~{\em 119\/}(1), 249--275.

\bibitem[\protect\citeauthoryear{Bester, Conley, and Hansen}{Bester
  et~al.}{2011}]{bester2011inference}
Bester, C.~A., T.~G. Conley, and C.~B. Hansen (2011).
\newblock Inference with dependent data using cluster covariance estimators.
\newblock {\em Journal of Econometrics\/}~{\em 165\/}(2), 137--151.

\bibitem[\protect\citeauthoryear{Bickel}{Bickel}{1982}]{bickel1982adaptive}
Bickel, P.~J. (1982).
\newblock On adaptive estimation.
\newblock {\em The Annals of Statistics\/}, 647--671.

\bibitem[\protect\citeauthoryear{Bobkov}{Bobkov}{2023}]{bobkov2023refinements}
Bobkov, S.~G. (2023).
\newblock Refinements of berry--esseen inequalities in terms of lyapunov
  coefficients.
\newblock {\em Journal of Fourier Analysis and Applications\/}~{\em 29\/}(6),
  72.

\bibitem[\protect\citeauthoryear{Borusyak and Hull}{Borusyak and
  Hull}{2023}]{borusyak2023nonrandom}
Borusyak, K. and P.~Hull (2023).
\newblock Nonrandom exposure to exogenous shocks.
\newblock {\em Econometrica\/}~{\em 91\/}(6), 2155--2185.

\bibitem[\protect\citeauthoryear{Borusyak and Hull}{Borusyak and
  Hull}{2024}]{borusyak2024negative}
Borusyak, K. and P.~Hull (2024).
\newblock Negative weights are no concern in design-based specifications.
\newblock In {\em AEA Papers and Proceedings}, Volume 114, pp.\  597--600.
  American Economic Association 2014 Broadway, Suite 305, Nashville, TN 37203.

\bibitem[\protect\citeauthoryear{Borusyak, Hull, and Jaravel}{Borusyak
  et~al.}{2025}]{borusyak2025design}
Borusyak, K., P.~Hull, and X.~Jaravel (2025).
\newblock Design-based identification with formula instruments: A review.
\newblock {\em The Econometrics Journal\/}~{\em 28\/}(1), 83--108.

\bibitem[\protect\citeauthoryear{Box}{Box}{1980}]{box1980ra}
Box, J.~F. (1980).
\newblock Ra fisher and the design of experiments, 1922--1926.
\newblock {\em The American Statistician\/}~{\em 34\/}(1), 1--7.

\bibitem[\protect\citeauthoryear{Bryant and Paulson}{Bryant and
  Paulson}{1976}]{bryant1976extension}
Bryant, J.~L. and A.~Paulson (1976).
\newblock An extension of tukey's method of multiple comparisons to
  experimental designs with random concomitant variables.
\newblock {\em Biometrika\/}~{\em 63\/}(3), 631--638.

\bibitem[\protect\citeauthoryear{Buja, Brown, Berk, George, Pitkin, Traskin,
  Zhang, and Zhao}{Buja et~al.}{2019}]{buja2019models}
Buja, A., L.~Brown, R.~Berk, E.~George, E.~Pitkin, M.~Traskin, K.~Zhang, and
  L.~Zhao (2019).
\newblock Models as approximations i.
\newblock {\em Statistical Science\/}~{\em 34\/}(4), 523--544.

\bibitem[\protect\citeauthoryear{Cameron, Gelbach, and Miller}{Cameron
  et~al.}{2011}]{cameron2011robust}
Cameron, A.~C., J.~B. Gelbach, and D.~L. Miller (2011).
\newblock Robust inference with multiway clustering.
\newblock {\em Journal of Business \& Economic Statistics\/}~{\em 29\/}(2),
  238--249.

\bibitem[\protect\citeauthoryear{Card}{Card}{2022}]{card2022design}
Card, D. (2022).
\newblock Design-based research in empirical microeconomics.
\newblock {\em American Economic Review\/}~{\em 112\/}(6), 1773--1781.

\bibitem[\protect\citeauthoryear{Caron}{Caron}{2019}]{caron2019asymptotic}
Caron, E. (2019).
\newblock Asymptotic distribution of least square estimators for linear models
  with dependent errors.
\newblock {\em Statistics\/}~{\em 53\/}(4), 885--902.

\bibitem[\protect\citeauthoryear{Cattaneo, Jansson, and Newey}{Cattaneo
  et~al.}{2018}]{cattaneo2018inference}
Cattaneo, M.~D., M.~Jansson, and W.~K. Newey (2018).
\newblock Inference in linear regression models with many covariates and
  heteroscedasticity.
\newblock {\em Journal of the American Statistical Association\/}~{\em
  113\/}(523), 1350--1361.

\bibitem[\protect\citeauthoryear{Cattaneo, Keele, Titiunik, and
  Vazquez-Bare}{Cattaneo et~al.}{2021}]{cattaneo2021extrapolating}
Cattaneo, M.~D., L.~Keele, R.~Titiunik, and G.~Vazquez-Bare (2021).
\newblock Extrapolating treatment effects in multi-cutoff regression
  discontinuity designs.
\newblock {\em Journal of the American Statistical Association\/}~{\em
  116\/}(536), 1941--1952.

\bibitem[\protect\citeauthoryear{Chetverikov, Hahn, Liao, and
  Santos}{Chetverikov et~al.}{2023}]{chetverikov2023standard}
Chetverikov, D., J.~Hahn, Z.~Liao, and A.~Santos (2023).
\newblock Standard errors when a regressor is randomly assigned.
\newblock {\em arXiv:2303.10306\/}.

\bibitem[\protect\citeauthoryear{Chow}{Chow}{1984}]{chow1984maximum}
Chow, G.~C. (1984).
\newblock Maximum-likelihood estimation of misspecified models.
\newblock {\em Economic Modelling\/}~{\em 1\/}(2), 134--138.

\bibitem[\protect\citeauthoryear{Conley}{Conley}{1999}]{conley1999gmm}
Conley, T.~G. (1999).
\newblock {GMM} estimation with cross sectional dependence.
\newblock {\em Journal of Econometrics\/}~{\em 92\/}(1), 1--45.

\bibitem[\protect\citeauthoryear{Cytrynbaum}{Cytrynbaum}{2024}]{cytrynbaum2024finely}
Cytrynbaum, M. (2024).
\newblock Finely stratified rerandomization designs.
\newblock {\em arXiv preprint arXiv:2407.03279\/}.

\bibitem[\protect\citeauthoryear{Ding}{Ding}{2024a}]{ding2024first}
Ding, P. (2024a).
\newblock {\em A first course in causal inference}.
\newblock CRC Press.

\bibitem[\protect\citeauthoryear{Ding}{Ding}{2024b}]{Ding2024}
Ding, P. (2024b).
\newblock Linear {M}odel and {E}xtensions.
\newblock {\it arXiv}: 2401.00649.

\bibitem[\protect\citeauthoryear{Djogbenou, MacKinnon, and Nielsen}{Djogbenou
  et~al.}{2019}]{djogbenou2019asymptotic}
Djogbenou, A.~A., J.~G. MacKinnon, and M.~{\O}. Nielsen (2019).
\newblock Asymptotic theory and wild bootstrap inference with clustered errors.
\newblock {\em Journal of Econometrics\/}~{\em 212\/}(2), 393--412.

\bibitem[\protect\citeauthoryear{Donoho and Montanari}{Donoho and
  Montanari}{2016}]{donoho2016high}
Donoho, D. and A.~Montanari (2016).
\newblock High dimensional robust m-estimation: Asymptotic variance via
  approximate message passing.
\newblock {\em Probability Theory and Related Fields\/}~{\em 166\/}(3),
  935--969.

\bibitem[\protect\citeauthoryear{Driscoll and Kraay}{Driscoll and
  Kraay}{1998}]{driscoll1998consistent}
Driscoll, J.~C. and A.~C. Kraay (1998).
\newblock Consistent covariance matrix estimation with spatially dependent
  panel data.
\newblock {\em The Review of Economics and Statistics\/}~{\em 80\/}(4),
  549--560.

\bibitem[\protect\citeauthoryear{Eicker}{Eicker}{1963}]{eicker1963asymptotic}
Eicker, F. (1963).
\newblock Asymptotic normality and consistency of the least squares estimators
  for families of linear regressions.
\newblock {\em The annals of mathematical statistics\/}~{\em 34\/}(2),
  447--456.

\bibitem[\protect\citeauthoryear{El~Karoui, Bean, Bickel, Lim, and
  Yu}{El~Karoui et~al.}{2013}]{el2013robust}
El~Karoui, N., D.~Bean, P.~J. Bickel, C.~Lim, and B.~Yu (2013).
\newblock On robust regression with high-dimensional predictors.
\newblock {\em Proceedings of the National Academy of Sciences\/}~{\em
  110\/}(36), 14557--14562.

\bibitem[\protect\citeauthoryear{Fafchamps and Gubert}{Fafchamps and
  Gubert}{2007}]{fafchamps2007formation}
Fafchamps, M. and F.~Gubert (2007).
\newblock The formation of risk sharing networks.
\newblock {\em Journal of development Economics\/}~{\em 83\/}(2), 326--350.

\bibitem[\protect\citeauthoryear{Farber, Herbst, Kuziemko, and Naidu}{Farber
  et~al.}{2021}]{farber2021unions}
Farber, H.~S., D.~Herbst, I.~Kuziemko, and S.~Naidu (2021).
\newblock Unions and inequality over the twentieth century: New evidence from
  survey data.
\newblock {\em The Quarterly Journal of Economics\/}~{\em 136\/}(3),
  1325--1385.

\bibitem[\protect\citeauthoryear{Fisher}{Fisher}{1925}]{fisher1925statistical}
Fisher, R. (1925).
\newblock Statistical methods for research workers.

\bibitem[\protect\citeauthoryear{Fisher}{Fisher}{1922}]{fisher1922goodness}
Fisher, R.~A. (1922).
\newblock The goodness of fit of regression formulae, and the distribution of
  regression coefficients.
\newblock {\em Journal of the Royal Statistical Society\/}, 597--612.

\bibitem[\protect\citeauthoryear{Fisher}{Fisher}{1924}]{Fisher24}
Fisher, R.~A. (1924).
\newblock On a distribution yielding the error functions of several well-known
  statistics.
\newblock {\em Proceedings of the International Congress of
  Mathematicians\/}~{\em 2}, 805--–813.

\bibitem[\protect\citeauthoryear{Fogarty}{Fogarty}{2018}]{fogarty2018mitigating}
Fogarty, C.~B. (2018).
\newblock On mitigating the analytical limitations of finely stratified
  experiments.
\newblock {\em Journal of the Royal Statistical Society: Series B (Statistical
  Methodology)\/}~{\em 80\/}(5), 1035--1056.

\bibitem[\protect\citeauthoryear{Freedman}{Freedman}{1981}]{freedman1981bootstrapping}
Freedman, D.~A. (1981).
\newblock Bootstrapping regression models.
\newblock {\em The annals of statistics\/}~{\em 9\/}(6), 1218--1228.

\bibitem[\protect\citeauthoryear{Freedman}{Freedman}{2008}]{freedman2008regression}
Freedman, D.~A. (2008).
\newblock On regression adjustments to experimental data.
\newblock {\em Advances in Applied Mathematics\/}~{\em 40\/}(2), 180--193.

\bibitem[\protect\citeauthoryear{Gao and Ding}{Gao and
  Ding}{2025}]{gao2025causal}
Gao, M. and P.~Ding (2025).
\newblock Causal inference in network experiments: Regression-based analysis
  and design-based properties.
\newblock {\em Journal of Econometrics\/}~{\em 252}, 106119.

\bibitem[\protect\citeauthoryear{Graham}{Graham}{2020}]{graham2020dyadic}
Graham, B.~S. (2020).
\newblock Dyadic regression.
\newblock In B.~S. Graham and A.~de~Paula (Eds.), {\em The Econometric Analysis
  of Network Data}, pp.\  23--40. Academic Press.

\bibitem[\protect\citeauthoryear{Greenwald}{Greenwald}{1983}]{greenwald1983general}
Greenwald, B.~C. (1983).
\newblock A general analysis of bias in the estimated standard errors of least
  squares coefficients.
\newblock {\em Journal of Econometrics\/}~{\em 22\/}(3), 323--338.

\bibitem[\protect\citeauthoryear{Hansen and Lee}{Hansen and
  Lee}{2019}]{hansen2019clustered}
Hansen, B.~E. and S.~Lee (2019).
\newblock Asymptotic theory for clustered samples.
\newblock {\em Journal of Econometrics\/}~{\em 210\/}(2), 268--290.

\bibitem[\protect\citeauthoryear{Hansen}{Hansen}{1982}]{hansen1982large}
Hansen, L.~P. (1982).
\newblock Large sample properties of generalized method of moments estimators.
\newblock {\em Econometrica\/}~{\em 50\/}(4), 1029--1054.

\bibitem[\protect\citeauthoryear{Hansen, Hurwitz, and Madow}{Hansen
  et~al.}{1953}]{hansen1953sample}
Hansen, M.~H., W.~N. Hurwitz, and W.~G. Madow (1953).
\newblock {\em Sample Survey Methods and Theory}.
\newblock New York: John Wiley \& Sons.
\newblock Vol. I: Methods and Applications; Vol. II: Theory.

\bibitem[\protect\citeauthoryear{Hartley, Rao, and Kiefer}{Hartley
  et~al.}{1969}]{hartley1969variance}
Hartley, H.~O., J.~N.~K. Rao, and G.~Kiefer (1969).
\newblock Variance estimation with one unit per stratum.
\newblock {\em Journal of the American Statistical Association\/}~{\em
  64\/}(327), 841--851.

\bibitem[\protect\citeauthoryear{Hausman and Palmer}{Hausman and
  Palmer}{2012}]{hausman2012heteroskedasticity}
Hausman, J. and C.~Palmer (2012).
\newblock Heteroskedasticity-robust inference in finite samples.
\newblock {\em Economics Letters\/}~{\em 116\/}(2), 232--235.

\bibitem[\protect\citeauthoryear{Henn, Mugaruka, Ortiz, {S{\'a}nchez de la
  Sierra}, and Wu}{Henn et~al.}{2025}]{henn2025monopoly}
Henn, S.~J., C.~M. Mugaruka, M.~Ortiz, R.~{S{\'a}nchez de la Sierra}, and D.~Q.
  Wu (2025).
\newblock Monopoly of taxation without a monopoly of violence: The weak state's
  trade-offs from taxation.
\newblock {\em The Review of Economic Studies\/}~{\em 92\/}(2), 1126--1156.

\bibitem[\protect\citeauthoryear{Horn and Johnson}{Horn and
  Johnson}{2012}]{horn2012matrix}
Horn, R.~A. and C.~R. Johnson (2012).
\newblock {\em Matrix analysis}.
\newblock Cambridge university press.

\bibitem[\protect\citeauthoryear{Hornbeck and Naidu}{Hornbeck and
  Naidu}{2014}]{hornbeck2014levee}
Hornbeck, R. and S.~Naidu (2014).
\newblock When the levee breaks: Black migration and economic development in
  the {American South}.
\newblock {\em American Economic Review\/}~{\em 104\/}(3), 963--990.

\bibitem[\protect\citeauthoryear{Huber}{Huber}{1967}]{huber1967behavior}
Huber, P.~J. (1967).
\newblock The behavior of maximum likelihood estimates under nonstandard
  conditions.
\newblock In {\em Proceedings of the fifth Berkeley symposium on mathematical
  statistics and probability, volume 1: statistics}, Volume~5, pp.\  221--234.
  University of California Press.

\bibitem[\protect\citeauthoryear{Hurwicz}{Hurwicz}{1950}]{hurwicz1950least}
Hurwicz, L. (1950).
\newblock Least-squares bias in time series.
\newblock In T.~C. Koopmans (Ed.), {\em Statistical Inference in Dynamic
  Economic Models}, Number~10 in Cowles Commission Monograph, pp.\  365--383.
  New York: John Wiley \& Sons.

\bibitem[\protect\citeauthoryear{Imai}{Imai}{2008}]{imai2008variance}
Imai, K. (2008).
\newblock Variance identification and efficiency analysis in randomized
  experiments under the matched-pair design.
\newblock {\em Statistics in Medicine\/}~{\em 27\/}(24), 4857--4873.

\bibitem[\protect\citeauthoryear{Kang and Schafer}{Kang and
  Schafer}{2007}]{kang2007demystifying}
Kang, J. D.~Y. and J.~L. Schafer (2007).
\newblock Demystifying double robustness: A comparison of alternative
  strategies for estimating a population mean from incomplete data.
\newblock {\em Statistical Science\/}~{\em 22\/}(4), 523--539.

\bibitem[\protect\citeauthoryear{Kelejian and Prucha}{Kelejian and
  Prucha}{2007}]{kelejian2007hac}
Kelejian, H.~H. and I.~R. Prucha (2007).
\newblock {HAC} estimation in a spatial framework.
\newblock {\em Journal of Econometrics\/}~{\em 140\/}(1), 131--154.

\bibitem[\protect\citeauthoryear{Kuchibhotla, Brown, Buja, George, and
  Zhao}{Kuchibhotla et~al.}{2018}]{kuchibhotla2018model}
Kuchibhotla, A.~K., L.~D. Brown, A.~Buja, E.~I. George, and L.~Zhao (2018).
\newblock A model free perspective for linear regression: Uniform-in-model
  bounds for post selection inference.
\newblock {\em arXiv preprint arXiv:1802.05801\/}.

\bibitem[\protect\citeauthoryear{Lee, Sun, Sun, and Taylor}{Lee
  et~al.}{2016}]{lee2016exact}
Lee, J.~D., D.~L. Sun, Y.~Sun, and J.~E. Taylor (2016).
\newblock Exact post-selection inference, with application to the lasso.
\newblock {\em The Annals of Statistics\/}~{\em 44\/}(3), 907--927.

\bibitem[\protect\citeauthoryear{Lei, Chen, and Moon}{Lei
  et~al.}{2024}]{lei2024least}
Lei, J., K.~Chen, and H.~Moon (2024).
\newblock Least squares inference for data with network dependency.
\newblock {\em arXiv preprint arXiv:2404.01977\/}.

\bibitem[\protect\citeauthoryear{Lei and Bickel}{Lei and
  Bickel}{2021}]{lei2021assumption}
Lei, L. and P.~J. Bickel (2021).
\newblock An assumption-free exact test for fixed-design linear models with
  exchangeable errors.
\newblock {\em Biometrika\/}~{\em 108\/}(2), 397--412.

\bibitem[\protect\citeauthoryear{Lei and Ding}{Lei and
  Ding}{2021}]{lei2021regression}
Lei, L. and P.~Ding (2021).
\newblock Regression adjustment in completely randomized experiments with a
  diverging number of covariates.
\newblock {\em Biometrika\/}~{\em 108\/}(4), 815--828.

\bibitem[\protect\citeauthoryear{Liang and Zeger}{Liang and
  Zeger}{1986}]{liang1986longitudinal}
Liang, K.-Y. and S.~L. Zeger (1986).
\newblock Longitudinal data analysis using generalized linear models.
\newblock {\em Biometrika\/}~{\em 73\/}(1), 13--22.

\bibitem[\protect\citeauthoryear{Lin, Long, and Ou}{Lin
  et~al.}{2011}]{lin2011size}
Lin, K.-P., Z.-H. Long, and B.~Ou (2011).
\newblock The size and power of bootstrap tests for spatial dependence in a
  linear regression model.
\newblock {\em Computational Economics\/}~{\em 38}, 153--171.

\bibitem[\protect\citeauthoryear{Lin}{Lin}{2013}]{lin2013agnostic}
Lin, W. (2013).
\newblock Agnostic notes on regression adjustments to experimental data:
  Reexamining {Freedman}'s critique.
\newblock {\em Ann. Appl. Stat.\/}~{\em 7\/}(1), 295--318.

\bibitem[\protect\citeauthoryear{Lin and Ding}{Lin and
  Ding}{2025}]{lin2025unifying}
Lin, Z. and P.~Ding (2025).
\newblock Unifying regression-based and design-based causal inference in
  time-series experiments.
\newblock {\em arXiv preprint arXiv:2510.22864\/}.

\bibitem[\protect\citeauthoryear{MacKinnon, Nielsen, and Webb}{MacKinnon
  et~al.}{2023a}]{mackinnon2023fast}
MacKinnon, J.~G., M.~{\O}. Nielsen, and M.~D. Webb (2023a).
\newblock Fast and reliable jackknife and bootstrap methods for cluster-robust
  inference.
\newblock {\em Journal of Applied Econometrics\/}~{\em 38\/}(5), 671--694.

\bibitem[\protect\citeauthoryear{MacKinnon, Nielsen, and Webb}{MacKinnon
  et~al.}{2023b}]{mackinnon2023testing}
MacKinnon, J.~G., M.~{\O}. Nielsen, and M.~D. Webb (2023b).
\newblock Testing for the appropriate level of clustering in linear regression
  models.
\newblock {\em Journal of Econometrics\/}~{\em 235\/}(2), 2027--2056.

\bibitem[\protect\citeauthoryear{MacKinnon and White}{MacKinnon and
  White}{1985}]{mackinnon1985some}
MacKinnon, J.~G. and H.~White (1985).
\newblock Some heteroskedasticity-consistent covariance matrix estimators with
  improved finite sample properties.
\newblock {\em Journal of econometrics\/}~{\em 29\/}(3), 305--325.

\bibitem[\protect\citeauthoryear{Mammen}{Mammen}{1993}]{mammen1993bootstrap}
Mammen, E. (1993).
\newblock Bootstrap and wild bootstrap for high dimensional linear models.
\newblock {\em The annals of statistics\/}~{\em 21\/}(1), 255--285.

\bibitem[\protect\citeauthoryear{Mann and Wald}{Mann and
  Wald}{1943}]{mann1943statistical}
Mann, H.~B. and A.~Wald (1943).
\newblock On the statistical treatment of linear stochastic difference
  equations.
\newblock {\em Econometrica\/}~{\em 11\/}(3/4), 173--220.

\bibitem[\protect\citeauthoryear{Maronna and Yohai}{Maronna and
  Yohai}{1981}]{maronna1981asymptotic}
Maronna, R.~A. and V.~J. Yohai (1981).
\newblock Asymptotic behavior of general m-estimates for regression and scale
  with random carriers.
\newblock {\em Zeitschrift f{\"u}r Wahrscheinlichkeitstheorie und verwandte
  Gebiete\/}~{\em 58\/}(1), 7--20.

\bibitem[\protect\citeauthoryear{McLeish}{McLeish}{1975}]{mcleish1975maximal}
McLeish, D.~L. (1975).
\newblock A maximal inequality and dependent strong laws.
\newblock {\em The Annals of probability\/}~{\em 3\/}(5), 829--839.

\bibitem[\protect\citeauthoryear{Moran}{Moran}{1950}]{moran1950notes}
Moran, P. A.~P. (1950).
\newblock Notes on continuous stochastic phenomena.
\newblock {\em Biometrika\/}~{\em 37\/}(1--2), 17--23.

\bibitem[\protect\citeauthoryear{Newey and West}{Newey and
  West}{1987}]{newey1987simple}
Newey, W.~K. and K.~D. West (1987).
\newblock A simple, positive semi-definite, heteroskedasticity and
  autocorrelation consistent covariance matrix.
\newblock {\em Econometrica\/}~{\em 55}, 703–708.

\bibitem[\protect\citeauthoryear{Neyman}{Neyman}{1923}]{neyman1923edited}
Neyman, J. (1923).
\newblock On the application of probability theory to agricultural experiments.
  essay on principles.
\newblock {\em Annals of Agricultural Sciences\/}, 1--51.

\bibitem[\protect\citeauthoryear{Phillips}{Phillips}{1986}]{phillips1986understanding}
Phillips, P.~C. (1986).
\newblock Understanding spurious regressions in econometrics.
\newblock {\em Journal of econometrics\/}~{\em 33\/}(3), 311--340.

\bibitem[\protect\citeauthoryear{Rao}{Rao}{1961}]{rao1961consistency}
Rao, M.~M. (1961).
\newblock Consistency and limit distributions of estimators of parameters in
  explosive stochastic difference equations.
\newblock {\em The Annals of Mathematical Statistics\/}~{\em 32\/}(1),
  195--218.

\bibitem[\protect\citeauthoryear{Robins, Rotnitzky, and Zhao}{Robins
  et~al.}{1994}]{robins1994estimation}
Robins, J.~M., A.~Rotnitzky, and L.~P. Zhao (1994).
\newblock Estimation of regression coefficients when some regressors are not
  always observed.
\newblock {\em Journal of the American statistical Association\/}~{\em
  89\/}(427), 846--866.

\bibitem[\protect\citeauthoryear{Roodman, Nielsen, MacKinnon, and Webb}{Roodman
  et~al.}{2019}]{roodman2019fast}
Roodman, D., M.~{\O}. Nielsen, J.~G. MacKinnon, and M.~D. Webb (2019).
\newblock Fast and wild: Bootstrap inference in stata using boottest.
\newblock {\em The Stata Journal\/}~{\em 19\/}(1), 4--60.

\bibitem[\protect\citeauthoryear{Rosenblatt}{Rosenblatt}{1956}]{rosenblatt1956central}
Rosenblatt, M. (1956).
\newblock A central limit theorem and a strong mixing condition.
\newblock {\em Proceedings of the national Academy of Sciences\/}~{\em
  42\/}(1), 43--47.

\bibitem[\protect\citeauthoryear{Rust and Kalton}{Rust and
  Kalton}{1987}]{rust1987strategies}
Rust, K. and G.~Kalton (1987).
\newblock Strategies for collapsing strata for variance estimation.
\newblock {\em Journal of Official Statistics\/}~{\em 3\/}(1), 69--81.

\bibitem[\protect\citeauthoryear{Satterthwaite}{Satterthwaite}{1946}]{satterthwaite1946approximate}
Satterthwaite, F.~E. (1946).
\newblock An approximate distribution of estimates of variance components.
\newblock {\em Biometrics bulletin\/}~{\em 2\/}(6), 110--114.

\bibitem[\protect\citeauthoryear{Su and Ding}{Su and Ding}{2021}]{su2021model}
Su, F. and P.~Ding (2021).
\newblock Model-assisted analyses of cluster-randomized experiments.
\newblock {\em Journal of the Royal Statistical Society Series B\/}~{\em
  83\/}(5), 994--1015.

\bibitem[\protect\citeauthoryear{Tabord-Meehan}{Tabord-Meehan}{2019}]{tabord2019inference}
Tabord-Meehan, M. (2019).
\newblock Inference with dyadic data: Asymptotic behavior of the dyadic-robust
  $t$-statistic.
\newblock {\em Journal of Business \& Economic Statistics\/}~{\em 37\/}(4),
  671--680.

\bibitem[\protect\citeauthoryear{Thompson}{Thompson}{2011}]{thompson2011simple}
Thompson, S.~B. (2011).
\newblock Simple formulas for standard errors that cluster by both firm and
  time.
\newblock {\em Journal of Financial Economics\/}~{\em 99\/}(1), 1--10.

\bibitem[\protect\citeauthoryear{Wang, Samii, Chang, and Aronow}{Wang
  et~al.}{2025}]{wang2025design}
Wang, Y., C.~Samii, H.~Chang, and P.~M. Aronow (2025).
\newblock Design-based inference for spatial experiments under unknown
  interference.
\newblock {\em The Annals of Applied Statistics\/}~{\em 19\/}(1), 744--768.

\bibitem[\protect\citeauthoryear{White}{White}{1980a}]{white1980heteroskedasticity}
White, H. (1980a).
\newblock A heteroskedasticity-consistent covariance matrix estimator and a
  direct test for heteroskedasticity.
\newblock {\em Econometrica\/}~{\em 48}, 817--838.

\bibitem[\protect\citeauthoryear{White}{White}{1980b}]{white1980using}
White, H. (1980b).
\newblock Using least squares to approximate unknown regression functions.
\newblock {\em International economic review\/}~{\em 21\/}(1), 149--170.

\bibitem[\protect\citeauthoryear{White}{White}{1982}]{white1982maximum}
White, H. (1982).
\newblock Maximum likelihood estimation of misspecified models.
\newblock {\em Econometrica: Journal of the econometric society\/}, 1--25.

\bibitem[\protect\citeauthoryear{White}{White}{1983}]{white1983corrigendum}
White, H. (1983).
\newblock Corrigendum [maximum likelihood estimation of misspecified models].
\newblock {\em Econometrica\/}~{\em 51\/}(2), 513--513.

\bibitem[\protect\citeauthoryear{White}{White}{1958}]{white1958limiting}
White, J.~S. (1958).
\newblock The limiting distribution of the serial correlation coefficient in
  the explosive case.
\newblock {\em The Annals of Mathematical Statistics\/}, 1188--1197.

\bibitem[\protect\citeauthoryear{Xia, Feng, Feng, Xu, and Samworth}{Xia
  et~al.}{2026}]{xia2026regression}
Xia, L., O.~Y. Feng, Y.~Feng, M.~Xu, and R.~J. Samworth (2026).
\newblock Is the regression $ f $-test doubly robust?
\newblock {\em arXiv preprint arXiv:2609.39905\/}.

\bibitem[\protect\citeauthoryear{Xu and Wooldridge}{Xu and
  Wooldridge}{2022}]{xu2022design}
Xu, R. and J.~M. Wooldridge (2022).
\newblock A design-based approach to spatial correlation.
\newblock {\em arXiv preprint arXiv:2211.14354\/}~{\em 38}.

\bibitem[\protect\citeauthoryear{Yap}{Yap}{2025}]{yap2025asymptotic}
Yap, L. (2025).
\newblock Asymptotic theory for two-way clustering.
\newblock {\em Journal of Econometrics\/}~{\em 249\/}(Part B), 106001.

\bibitem[\protect\citeauthoryear{Zhang, Ding, Zhou, and Shi}{Zhang
  et~al.}{2026}]{zhang2026duality}
Zhang, Z., P.~Ding, W.~Zhou, and C.~Shi (2026).
\newblock A duality of the f distribution.
\newblock {\em arXiv preprint arXiv:2610.28690\/}.

\bibitem[\protect\citeauthoryear{Zhang, Ding, Zhou, and Wang}{Zhang
  et~al.}{2024}]{zhang2024random}
Zhang, Z., P.~Ding, W.~Zhou, and H.~Wang (2024).
\newblock With random regressors, least squares inference is robust to
  correlated errors with unknown correlation structure.
\newblock {\em Biometrika\/}, asae054.

\end{thebibliography}

\clearpage
\appendix
\section*{Appendix}

\noindent\textbf{Roadmap. }Section~\ref{subsec: mixing def and conditions} collects all notation and definitions needed in the proofs.
Section~\ref{subsec: additional assumptions for general dual validity} states the additional conditions for Theorem~\ref{Thm: general dual validity}.
Sections~\ref{subsec: proof of Prop FWL form of t} and \ref{subsec: proof of general dual validity} prove Proposition~\ref{prop: FWL form of t_star} and Theorem~\ref{Thm: general dual validity}, respectively.
Section~\ref{sec: proofs} contains the proofs for specific standard errors.
Sections~\ref{subsec: proofs of conclusions for tLZ}--\ref{subsec: proof of tols} prove Theorems~\ref{Thm: AN of tLZ}--\ref{Thm: AN of tnr}.
Section~\ref{sec: useful propositions and lemmas} collects the technical propositions used in the proofs.

\section{Proofs of Proposition \ref*{prop: FWL form of t_star} and Theorem \ref*{Thm: general dual validity}}
\label{sec: notation and FWL}

\subsection{Notation and definitions}
\label{subsec: mixing def and conditions}

We use the notation in Section~\ref{subsec: other notation} of the main paper.
Let $\bone_n \in \mathbb{R}^n$ denote the vector whose entries are all 1's.
Let $\bfe_i$ denote the vector with a $1$ in the $i$-th position and $0$'s elsewhere.
Let $\diag\{a_1,\dots,a_n\}$ be the diagonal matrix in $\mathbb{R}^{n \times n}$ with diagonal entries $a_1,\ldots, a_n$.
Let $\diag\{ \bA_1, \dots, \bA_n \}$ be the block-diagonal matrix with diagonal blocks $\bA_1, \dots, \bA_n$.
Let $\bP_{\bM}$ denote the projection matrix of the column space of $\bM$, i.e., $\bP_{\bM} = \bM (\bM\mt \bM)\inverse \bM\mt$ if $\bM\mt\bM$ is nonsingular.
For a random variable $X$, let $\| X \|_{L_q(\p)} = \e^{1/q} (|X|^q)$ for $q \geq 1$.
For random vectors $\{\bX_n\}_{n=1}^{\infty}$ and $\bX$,
let $\bX_n \overset{\mathbb{P}}{\longrightarrow} \bX$ and $\bX_n \overset{d}{\longrightarrow} \bX$ denote convergence in probability and convergence in distribution, respectively.

\paragraph{Common conditional notation.}
For $\bA,\bB\in\mathbb R^n$ as in Condition~\ref{cond: (A,B) moments} and $\bb\in\mathbb R^n$, let $\p_{\bb}(\cdot)=\p(\bA\in\cdot\mid\bB=\bb)$ be a regular conditional law. Under $\p_{\bb}$, $A_i$ denotes the $i$th coordinate. Write $\e_{\bb}$, $\var_{\bb}$, and $\cov_{\bb}$ for expectation, variance, and covariance under this law, and let $\bSigma(\bb)=\cov_{\bb}(\bA)$. Define the centered vector by
\begin{equation}
\bA^c(\bb)=\bA-\e_{\bb}(\bA).
\label{eqn: centered coordinates under conditional law}
\end{equation}
Its $i$th coordinate is $A_i^c(\bb)$.

\begin{definition}[Unconditional and conditional $\alpha$-mixing]
\label{def: mixing}
For sub-$\sigma$-fields $\mathcal G,\mathcal H$ on a probability space with law $\p$, define
\begin{equation}
\alpha_{\p}(\mathcal G,\mathcal H)
=
\sup_{\substack{G\in\mathcal G\\ H\in\mathcal H}}
|\p(G\cap H)-\p(G)\p(H)|.
\label{eqn: alpha coefficient for sigma fields}
\end{equation}
For $1\leq t<n$, the conditional coefficient at lag $t$ is
\begin{equation}
\alpha_{\bb}(t)
=\max_{1\leq s\leq n-t}\alpha_{\p_{\bb}}
\bigl(\sigma(A_1,\ldots,A_s),\,\sigma(A_{s+t},\ldots,A_n)\bigr).
\label{eqn: conditional lag mixing coefficient}
\end{equation}
The unconditional coefficient $\alpha(t)$ is given by \eqref{eqn: conditional lag mixing coefficient} with $(Y_i,X_i,\bZ_i)$ in place of $A_i$ and $\p$ in place of $\p_{\bb}$.
\end{definition}

\begin{definition}[Unconditional and conditional spatial $\alpha$-mixing]
\label{def: spatial alpha mixing}
For nonempty $I,J\subseteq\{1,\ldots,n\}$, write $\mathcal G_I=\sigma(A_i:i\in I)$ and $d(I,J)=\min_{i\in I,\,j\in J}d_{ij}$. For $r>0$, define
\begin{equation}
\bar\alpha_{\bb}(r)
=\max_{\substack{I\cap J=\varnothing,\ d(I,J)\geq r\\
                 |I|=1\ \text{or}\ \max\{|I|,|J|\}\leq2}}
\alpha_{\p_{\bb}}(\mathcal G_I,\mathcal G_J).
\label{eqn: conditional spatial mixing coefficient}
\end{equation}
The unconditional coefficient $\bar\alpha(r)$ is given by \eqref{eqn: conditional spatial mixing coefficient} with $\mathcal G_I=\sigma((Y_i,X_i,\bZ_i):i\in I)$ and $\p$ in place of $\p_{\bb}$. Set both coefficients to zero if there are no eligible pairs.
\end{definition}

\subsection{Proof of proposition \ref{prop: FWL form of t_star}}
\label{subsec: proof of Prop FWL form of t}

\begin{proof}[Proof of Proposition \ref{prop: FWL form of t_star}]
{
By symmetry and idempotence of $\bI_n-\bP_{\bZ}$ and $\bP_{\bZ}\bZ=\bZ$,
\begin{equation}
\begin{aligned}
\bX_\perp\mt\bX
  &=\bX\mt(\bI_n-\bP_{\bZ})\bX=\bX_\perp\mt\bX_\perp,\\
\bX_\perp\mt\bZ
  &=\bX\mt(\bI_n-\bP_{\bZ})\bZ=\bzero_d\mt .
\end{aligned}
\label{eqn: FWL projection identities}
\end{equation}
}
By \eqref{eqn: FWL single regressor coefficient} in Proposition~\ref{prop: FWL Thm} {and \eqref{eqn: FWL projection identities}}, the numerator of $t_{\mathcal{A}}$ in \eqref{eqn: t_mathcalA} satisfies
\begin{eqnarray}
\widehat{\beta} - \beta
&=&
(\bX_\perp\mt \bX_\perp)\inverse \bX_\perp\mt \bY - \beta
\nonumber
\\
& \overset{\eqref{eqn: bY = bX beta + bZ bgamma + beps}}{ = } &
(\bX_\perp\mt \bX_\perp)\inverse \bX_\perp\mt \bX \beta + (\bX_\perp\mt \bX_\perp)\inverse \bX_\perp\mt \bZ \bgamma
+ (\bX_\perp\mt \bX_\perp)\inverse \bX_\perp\mt \bepsilon
- \beta
\nonumber
\\
&=&
(\bX_\perp\mt \bX_\perp)\inverse \bX_\perp\mt \bepsilon,
\label{eqn: FWL betahat-beta}
\end{eqnarray}

As discussed in Section \ref{subsec: standard error adjustments}, the denominator of $t_{\mathcal{A}}$, i.e., $\mathrm{SE}_{\mathcal{A}}$, is the square root of the first diagonal entry in $\widehat{\bV}$. Then we have
\beq
\mathrm{SE}_{\mathcal{A}}^2
=
\bfe_1\mt \widehat{\bV} \bfe_1
=
\bfe_1\mt
(\bM\mt \bM)\inverse
[\bM\mt (\widehat{\bepsilon}\widehat{\bepsilon}\mt \odot \bW) \bM] (\bM\mt \bM)\inverse
\bfe_1.
\eeq

Substituting \eqref{eqn: FWL inverse Gram first column} in Proposition~\ref{prop: FWL Thm} gives
\begin{equation}
\begin{aligned}
\mathrm{SE}_{\mathcal{A}}^2
&=(\bX_\perp\mt\bX_\perp)^{-2}
  (1,-\widehat{\boldsymbol{\eta}}\mt)\bM\mt
  (\widehat{\bepsilon}\widehat{\bepsilon}\mt\odot\bW)
  \bM(1,-\widehat{\boldsymbol{\eta}}\mt)\mt\\
&=(\bX_\perp\mt\bX_\perp)^{-2}
  \bX_\perp\mt(\widehat{\bepsilon}\widehat{\bepsilon}\mt\odot\bW)\bX_\perp.
\end{aligned}
\label{eqn: FWL standard error substitution}
\end{equation}
Equation~\eqref{eqn: FWL standard error substitution} uses
$\bX_\perp=\bX-\bZ\widehat{\boldsymbol{\eta}}=\bM(1,-\widehat{\boldsymbol{\eta}}\mt)\mt$.

Since we have
\beq
\bX_\perp\mt ( \widehat{\bepsilon}\widehat{\bepsilon}\mt \odot \bW ) \bX_\perp
=
\sum_{i=1}^n \sum_{j=1}^n
\bW_{ij}
X_{i,\perp} \widehat{\epsilon}_i X_{j, \perp} \widehat{\epsilon}_j
=
(\bX_\perp  \odot  \widehat{\bepsilon})\mt \bW
(\bX_\perp  \odot  \widehat{\bepsilon}),
\eeq
then we have
\begin{equation}
\mathrm{SE}_{\mathcal{A}}^2
=
(\bX_\perp \mt \bX_\perp)^{-2}
(\bX_\perp \odot \widehat{\bepsilon})\mt \bW
(\bX_\perp \odot \widehat{\bepsilon}).
\label{eqn: FWL SE_star}
\end{equation}

Combining \eqref{eqn: FWL betahat-beta} and \eqref{eqn: FWL SE_star} yields \eqref{eqn: FWL t_mathcalA = inner product over quadratic form} in Proposition~\ref{prop: FWL form of t_star}.
\end{proof}

\subsection{Additional assumptions for Theorem \ref*{Thm: general dual validity}}
\label{subsec: additional assumptions for general dual validity}

{
The first condition requires a conditional CLT for $\widetilde{\bX}_\perp\mt\widetilde{\bepsilon}_\perp$ in Kolmogorov distance.

\begin{as}
\label{cond: conditional score CLT}
$\var(\widetilde{\bX}_\perp\mt\widetilde{\bepsilon}_\perp\mid\bB)>0$ with probability $1-o(1)$ and
\begin{equation}
\sup_{x\in\mathbb R}\left|
\p\left(\frac{\widetilde{\bX}_\perp\mt\widetilde{\bepsilon}_\perp
-\e[\widetilde{\bX}_\perp\mt\widetilde{\bepsilon}_\perp\mid\bB]}
{\sqrt{\var(\widetilde{\bX}_\perp\mt\widetilde{\bepsilon}_\perp\mid\bB)}}\leq x\,\middle|\,\bB\right)
-\Phi(x)\right|=\convPzero,
\label{eqn: conditional score normal approximation}
\end{equation}
where $\Phi$ is the standard normal distribution function.
\end{as}

In classical model-based inference, a CLT similar to \eqref{eqn: conditional score normal approximation} with $\bB=\widetilde{\bX}_\perp$ for $\widetilde{\bX}_\perp\mt\widetilde{\bepsilon}_\perp$ has been developed for various standard errors \citep[e.g.][]{freedman1981bootstrapping, djogbenou2019asymptotic,caron2019asymptotic,kelejian2007hac,yap2025asymptotic}.
We establish the corresponding normal approximation for each standard error in Appendix~\ref{sec: proofs}.

{
For either choice of $(\bA,\bB)$, let $\bSigma=\cov(\bA\mid\bB)$, so $\var(\bB\mt\bA\mid\bB)=\bB\mt\bSigma\bB$. Define
\begin{equation}
\begin{aligned}
Q_n &= (\bA\odot\bB)\mt\bW(\bA\odot\bB),\\
Q_n^c &= \{[\bA-\e(\bA\mid\bB)]\odot\bB\}\mt\bW
          \{[\bA-\e(\bA\mid\bB)]\odot\bB\}.
\end{aligned}
\label{eqn: reference score quadratic forms}
\end{equation}
For the symmetric weight matrix $\bW$ associated with $\mathcal A$, define
\begin{equation}
\kappa_n=1\vee\|\bW\|_{\mathrm{op}}.
\label{eqn: weight matrix operator norm}
\end{equation}
The next condition controls the covariance weights and the concentration of $Q_n$ around its conditional mean.
}

\noindent\begin{minipage}{\linewidth}
\begin{as}
\label{cond: primitive variance comparison}
\leavevmode
\begin{enumerate}[label=(\roman*), ref=(\roman*), leftmargin=*]
\item \label{cond: variance covariance matching}
$n^{-1}\sum_{i,j=1}^n |1-\bW_{ij}|\,|B_iB_j\Sigma_{ij}|=\convPzero$.
\item \label{cond: reference quadratic form concentration}
{$\displaystyle\frac{Q_n}{\e(Q_n\mid\bB)}\xrightarrow{\mathbb P}1$.}
\item \label{cond: relative mean quadratic negative part}
{$\displaystyle
\bigl[(\e(\bA\mid\bB)\odot\bB)\mt\bW(\e(\bA\mid\bB)\odot\bB)\bigr]_-
=o_{\mathbb P}(n)$, where $[x]_- = \max\{-x,0\}$.}
\item \label{cond: feasible residual product rate}
{Either $\bW$ is positive semidefinite or
\[
\frac{\kappa_n}{\sqrt n}
\left\|\bX_\perp\odot\widehat{\bepsilon}-\bA\odot\bB\right\|_2
=\convPzero.
\]}
\end{enumerate}
\end{as}
\end{minipage}
\par}

\noindent\begin{minipage}{\linewidth}
Lastly, we need the following bounds involving $\widehat{\boldsymbol{\eta}}$, $\widehat{\bzeta}$, and the weight matrix.

\begin{as}
\label{cond: joint approximation rate}
\leavevmode
\begin{enumerate}[label=(\roman*), ref=(\roman*), leftmargin=*]
\item \label{cond: projection error product rate}
$\sqrt{n} \| \widehat{\boldsymbol{\eta}} - \boldsymbol{\eta} \|_2 \| \widehat{\bzeta} - \bzeta \|_2 = \convPzero$.
\item \label{cond: operator norm projection rates}
{$\sqrt{\kappa_n}\,m_n\|\widehat{\boldsymbol{\eta}}-\boldsymbol{\eta}\|_2=\convPzero$
and $\sqrt{\kappa_n}\,m_n\|\widehat{\bzeta}-\bzeta\|_2=\convPzero$.}
\item \label{cond: operator norm alignment}
{$\sqrt{\kappa_n}\,m_n|\widetilde{\bX}_\perp\mt\widetilde{\bepsilon}_\perp|/n=\convPzero$.}
\item \label{cond: variance diagonal bound}
{For a constant $C>0$, $\max_i \bW_{ii}\leq C$.}
\item \label{cond: approximation denominator bound}
{For a constant $c>0$,
$(\widetilde{\bX}_\perp\odot\widetilde{\bepsilon}_\perp)\mt\bW
(\widetilde{\bX}_\perp\odot\widetilde{\bepsilon}_\perp)\geq cn$
with probability $1-o(1)$.}
\end{enumerate}
\end{as}
\end{minipage}

Condition~\ref{cond: joint approximation rate}\ref{cond: projection error product rate} holds if either $\widehat{\boldsymbol{\eta}}$ or $\widehat{\bzeta}$ converges at the parametric rate while the other is merely consistent.
For example, suppose $(Y_i,X_i,\bZ_i)$ are i.i.d.\ with finite fourth moments and $\e(\bZ_i\bZ_i\mt)$ is nonsingular.
The law of large numbers gives $\bZ\mt\bZ/n \overset{\mathbb P}{\longrightarrow} \e(\bZ_i\bZ_i\mt)$, so $\lambda_{\min}(\bZ\mt\bZ/n)^{-1}=O_{\mathbb P}(1)$.
Since the rows are identically distributed, \eqref{eqn: population OLS first-order conditions} gives $\e(\bZ_i\widetilde{X}_{i,\perp})=\e(\bZ_i\widetilde{\epsilon}_{i,\perp})=\bzero_d$.
By Chebyshev's inequality, $\bZ\mt\widetilde{\bX}_\perp/n$ and $\bZ\mt\widetilde{\bepsilon}_\perp/n$ are both $O_{\mathbb P}(n^{-1/2})$.
By \eqref{eqn: hat(eta)} and \eqref{eqn: hat(zeta)}, multiplying these averages by $(\bZ\mt\bZ/n)^{-1}$ gives $\widehat{\boldsymbol{\eta}}-\boldsymbol{\eta}$ and $\widehat{\bzeta}-\bzeta$, respectively, so both errors are $O_{\mathbb P}(n^{-1/2})$.
Their product times $\sqrt n$ is $O_{\mathbb P}(n^{-1/2})$, which gives Condition~\ref{cond: joint approximation rate}\ref{cond: projection error product rate}.
In this example, the $O_{\mathbb P}(n^{-1/2})$ projection rates give Condition~\ref{cond: joint approximation rate}\ref{cond: operator norm projection rates} if $\sqrt{\kappa_n}m_n=o_n(\sqrt n)$.
Under Condition~\ref{cond: (A,B) moments}, identical distributions and iterated expectations give $\e(\widetilde{X}_{i,\perp}\widetilde{\epsilon}_{i,\perp})=0$.
The products are i.i.d., and their variance is finite by Cauchy--Schwarz. Chebyshev's inequality gives $\widetilde{\bX}_\perp\mt\widetilde{\bepsilon}_\perp=O_{\mathbb P}(\sqrt n)$, so the same growth bound gives Condition~\ref{cond: joint approximation rate}\ref{cond: operator norm alignment}.
Without a finite-sample HC$k$ correction (see \citet{mackinnon1985some}), the canonical weight matrix $\bW$ has unit diagonal and thus satisfies Condition~\ref{cond: joint approximation rate}\ref{cond: variance diagonal bound}.
For the HC1--HC3 corrections, part~\ref{cond: variance diagonal bound} still holds if all leverage scores are uniformly bounded away from~1.
For $\bW=\bI_n$, the reference quadratic form divided by $n$ is $n^{-1}\sum_{i=1}^n\widetilde{X}_{i,\perp}^2\widetilde{\epsilon}_{i,\perp}^2$. By the law of large numbers it converges in probability to $\e(\widetilde{X}_{i,\perp}^2\widetilde{\epsilon}_{i,\perp}^2)$, so Condition~\ref{cond: joint approximation rate}\ref{cond: approximation denominator bound} holds if this expectation is positive.

\subsection{Proof of Theorem \ref{Thm: general dual validity}}
\label{subsec: proof of general dual validity}

For either choice of $(\bA,\bB)$ in Condition~\ref{cond: (A,B) moments}, let
\begin{equation}
S_n=\bB\mt\bA=\widetilde{\bX}_\perp\mt\widetilde{\bepsilon}_\perp,
\qquad
V_n=\var(S_n\mid\bB).
\label{eqn: reference score and conditional variance}
\end{equation}
Condition~\ref{cond: (A,B) moments} gives $\e(S_n\mid\bB)=0$, so $\e(S_n)=0$ by iterated expectations.

We start by proving several useful lemmas. Let
\[
\widehat S_n=\bX_\perp\mt\bepsilon_\perp.
\]

\begin{lemma}
\label{lemma: |Xperp dast epshat - Xperptilde dast epsperptilde| over rootn}
Under Condition~\ref{cond: approximation general}, if $\|\widehat{\boldsymbol{\eta}}-\boldsymbol{\eta}\|_2=\convPzero$, then
\begin{equation}
\begin{aligned}
\|\bX_\perp-\widetilde{\bX}_\perp\|_2/\sqrt n
&\leq O_{\mathbb P}(1)\|\widehat{\boldsymbol{\eta}}-\boldsymbol{\eta}\|_2,\\
\|\widehat{\bepsilon}-\widetilde{\bepsilon}_\perp\|_2/\sqrt n
&\leq O_{\mathbb P}(1)(\|\widehat{\bzeta}-\bzeta\|_2+|\widehat S_n|/n),\\
\|\bX_\perp\odot\widehat{\bepsilon}-\widetilde{\bX}_\perp\odot\widetilde{\bepsilon}_\perp\|_2/\sqrt n
&\leq O_{\mathbb P}(1)m_n(\|\widehat{\boldsymbol{\eta}}-\boldsymbol{\eta}\|_2+\|\widehat{\bzeta}-\bzeta\|_2+|\widehat S_n|/n).
\end{aligned}
\label{eqn: |Xperp dast epshat - Xperptilde dast epsperptilde| over rootn}
\end{equation}
\end{lemma}

\begin{proof}
{
The projection identities give
\begin{equation}
\begin{aligned}
\|\bX_\perp-\widetilde{\bX}_\perp\|_2
 &=\|\bZ(\widehat{\boldsymbol{\eta}}-\boldsymbol{\eta})\|_2
 \leq \|\bZ\|_{\mathrm{op}}\|\widehat{\boldsymbol{\eta}}-\boldsymbol{\eta}\|_2,\\
\|\bepsilon_\perp-\widetilde{\bepsilon}_\perp\|_2
 &=\|\bZ(\widehat{\bzeta}-\bzeta)\|_2
 \leq \|\bZ\|_{\mathrm{op}}\|\widehat{\bzeta}-\bzeta\|_2 .
\end{aligned}
\label{eqn: residual projection norm bounds}
\end{equation}
By \eqref{eqn: residual projection norm bounds}, $\|\bZ\|_{\mathrm{op}}=O_{\mathbb P}(\sqrt n)$, and $\|\widehat{\boldsymbol{\eta}}-\boldsymbol{\eta}\|_2=o_{\mathbb P}(1)$, we have $\|\bX_\perp\|_2\geq c\sqrt n/2$ with probability $1-o(1)$. By \eqref{eqn: OLS and residualized error projections} and \eqref{eqn: FWL projection decomposition} in Proposition~\ref{prop: FWL Thm},
\begin{equation}
\begin{aligned}
\|\widehat{\bepsilon}-\widetilde{\bepsilon}_\perp\|_2
&\leq \|\bepsilon_\perp-\widetilde{\bepsilon}_\perp\|_2
       +\|\bP_{\bX_\perp}\bepsilon_\perp\|_2\\
&\leq \|\bZ\|_{\mathrm{op}}\|\widehat{\bzeta}-\bzeta\|_2
       +|\widehat S_n|/\|\bX_\perp\|_2.
\end{aligned}
\label{eqn: fitted residual norm bound}
\end{equation}
The first two bounds in \eqref{eqn: |Xperp dast epshat - Xperptilde dast epsperptilde| over rootn} in Lemma~\ref{lemma: |Xperp dast epshat - Xperptilde dast epsperptilde| over rootn} follow from \eqref{eqn: residual projection norm bounds} and \eqref{eqn: fitted residual norm bound}. Also $\|\bX_\perp\|_\infty\leq \|\widetilde{\bX}_\perp\|_\infty+\|\bZ\|_{2\to\infty}\|\widehat{\boldsymbol{\eta}}-\boldsymbol{\eta}\|_2=O_{\mathbb P}(m_n)$.
}

\begin{equation}
\bX_\perp\odot\widehat{\bepsilon}-\widetilde{\bX}_\perp\odot\widetilde{\bepsilon}_\perp
=\bX_\perp\odot(\widehat{\bepsilon}-\widetilde{\bepsilon}_\perp)
 +(\bX_\perp-\widetilde{\bX}_\perp)\odot\widetilde{\bepsilon}_\perp.
\label{eqn: feasible score product decomposition}
\end{equation}
{
By \eqref{eqn: feasible score product decomposition},
\begin{equation}
\begin{aligned}
\|\bX_\perp\odot\widehat{\bepsilon}-\widetilde{\bX}_\perp\odot\widetilde{\bepsilon}_\perp\|_2
 &\leq\|\bX_\perp\|_\infty\|\widehat{\bepsilon}-\widetilde{\bepsilon}_\perp\|_2
   +\|\widetilde{\bepsilon}_\perp\|_\infty\|\bX_\perp-\widetilde{\bX}_\perp\|_2\\
 &\leq O_{\mathbb P}(1)m_n\sqrt n\,(\|\widehat{\boldsymbol{\eta}}-\boldsymbol{\eta}\|_2+\|\widehat{\bzeta}-\bzeta\|_2+|\widehat S_n|/n).
\end{aligned}
\label{eqn: feasible score product norm bound}
\end{equation}
The last inequality in \eqref{eqn: feasible score product norm bound} uses \eqref{eqn: residual projection norm bounds} and \eqref{eqn: fitted residual norm bound}.
}
\end{proof}

\begin{lemma}
\label{lemma: conditional moment and norm event}
Under Condition~\ref{cond: approximation general}, there are constants $c,C_0,c_0>0$ and a $\bB$-measurable event $\mathcal E_n$ of probability $1-o(1)$ on which part~\ref{cond: approximation conditional moments} holds and
\begin{equation}
c\sqrt n\leq\|\bB\|_2\leq C_0\sqrt n,\qquad
\|\bB\|_\infty\leq C_0m_n,\qquad
V_n\geq c_0 n .
\label{eqn: conditional score variance lower bound}
\end{equation}
\end{lemma}

\begin{proof}
{
Take the $\bB$-measurable event
\begin{equation}
\begin{aligned}
\mathcal E_n={}&
\{\max_i\e(A_i^4\mid\bB)\leq C,\ V_n\geq c_0n\}\\
&{}\cap\{c\sqrt n\leq\|\bB\|_2\leq C_0\sqrt n,\
                   \|\bB\|_\infty\leq C_0m_n\}.
\end{aligned}
\label{eqn: conditional moment event intersection}
\end{equation}
By \eqref{eqn: reference score and conditional variance}, Condition~\ref{cond: approximation general}\ref{cond: approximation conditional moments} gives $V_n\geq c_0n$ with probability $1-o(1)$ for the constant $c_0=c$ from that condition. Condition~\ref{cond: approximation general} therefore gives $\p(\mathcal E_n)=1-o(1)$ in \eqref{eqn: conditional moment event intersection}, and \eqref{eqn: conditional score variance lower bound} in Lemma~\ref{lemma: conditional moment and norm event} holds on $\mathcal E_n$.
}
\end{proof}

\begin{lemma}
\label{lemma: coverage from variance comparison}
Suppose $V_n,q_n>0$ with probability $1-o(1)$, $S_n/\sqrt{V_n}\overset{d}{\longrightarrow}N(0,1)$, and $t_{\mathcal A}-S_n/\sqrt{q_n}=\convPzero$.
If $(V_n/q_n-1)_+=\convPzero$, the interval based on $|t_{\mathcal A}|\leq z_{\alpha/2}$ is asymptotically valid. If $V_n/q_n=1+\convPzero$, then $t_{\mathcal A}\overset{d}{\longrightarrow}N(0,1)$ and the interval is asymptotically exact.
\end{lemma}

\begin{proof}
{
On $\{V_n,q_n>0\}$, $S_n/\sqrt{q_n}=(S_n/\sqrt{V_n})\sqrt{V_n/q_n}$. If $(V_n/q_n-1)_+=\convPzero$, then
\begin{equation}
\begin{aligned}
|t_{\mathcal A}|
&\leq |S_n/\sqrt{V_n}|\sqrt{V_n/q_n}+o_{\mathbb P}(1)\\
&\leq |S_n/\sqrt{V_n}|\{1+(V_n/q_n-1)_+\}+o_{\mathbb P}(1)\\
&= |S_n/\sqrt{V_n}|+o_{\mathbb P}(1).
\end{aligned}
\label{eqn: upper bound by standardized score}
\end{equation}
The second inequality uses $\sqrt{x}\leq 1+(x-1)_+$ for $x\geq0$. The last uses $S_n/\sqrt{V_n}=O_{\mathbb P}(1)$. By \eqref{eqn: upper bound by standardized score}, for $0<\varepsilon<z_{\alpha/2}$,
}
\begin{equation}
\limsup_{n\to\infty}\p(|t_{\mathcal A}|>z_{\alpha/2})
\leq 2\{1-\Phi(z_{\alpha/2}-\varepsilon)\}.
\label{eqn: variance comparison rejection bound}
\end{equation}
Letting $\varepsilon\downarrow0$ in \eqref{eqn: variance comparison rejection bound} gives validity. If $V_n/q_n=1+\convPzero$, Slutsky's theorem gives $t_{\mathcal A}\overset{d}{\longrightarrow}N(0,1)$ and $\p(|t_{\mathcal A}|\leq z_{\alpha/2})\to1-\alpha$.
\end{proof}

\begin{lemma}
\label{lemma: score variance over reference denominator}
{
Suppose Conditions~\ref{cond: approximation general} and~\ref{cond: primitive variance comparison} hold for the chosen $(\bA,\bB)$. Then
}
\begin{equation}
(V_n/Q_n-1)_+ = \convPzero.
\label{eqn: score variance over reference denominator}
\end{equation}
When Condition~\ref{cond: (A,B) entry-wise zero mean} holds,
\begin{equation}
V_n/Q_n = 1+\convPzero.
\label{eqn: exact score variance ratio}
\end{equation}
\end{lemma}

\begin{proof}
{
Let $\bmu=\e(\bA\mid\bB)$. Since $\e(A_iA_j\mid\bB)=\Sigma_{ij}+\mu_i\mu_j$, \eqref{eqn: reference score quadratic forms} and $V_n=\bB\mt\bSigma\bB$ give
\begin{equation}
\begin{aligned}
\e(Q_n\mid\bB)-V_n
&=\sum_{i,j}(\bW_{ij}-1)B_iB_j\Sigma_{ij}
  +(\bmu\odot\bB)\mt\bW(\bmu\odot\bB).
\end{aligned}
\label{eqn: reference quadratic conditional mean bias}
\end{equation}
By Condition~\ref{cond: primitive variance comparison}\ref{cond: variance covariance matching},
\begin{equation}
\left|\sum_{i,j}(\bW_{ij}-1)B_iB_j\Sigma_{ij}\right|
\leq \sum_{i,j}|1-\bW_{ij}|\,|B_iB_j\Sigma_{ij}|=o_{\mathbb P}(n).
\label{eqn: reference covariance mismatch bound}
\end{equation}
By Condition~\ref{cond: primitive variance comparison}\ref{cond: relative mean quadratic negative part}, \eqref{eqn: reference quadratic conditional mean bias}, and \eqref{eqn: reference covariance mismatch bound},
\begin{equation}
\begin{aligned}
(V_n-\e(Q_n\mid\bB))_+
&\leq \left|\sum_{i,j}(\bW_{ij}-1)B_iB_j\Sigma_{ij}\right|
 +\bigl[(\bmu\odot\bB)\mt\bW(\bmu\odot\bB)\bigr]_-\\
&=o_{\mathbb P}(n).
\end{aligned}
\label{eqn: reference conditional mean shortfall}
\end{equation}
By \eqref{eqn: conditional score variance lower bound} in Lemma~\ref{lemma: conditional moment and norm event}, $V_n\geq c_0n$ with probability $1-o(1)$, so
\begin{equation}
\p\{\e(Q_n\mid\bB)\geq c_0n/2\}\longrightarrow1.
\label{eqn: positive reference conditional mean}
\end{equation}
Equations~\eqref{eqn: reference conditional mean shortfall} and~\eqref{eqn: positive reference conditional mean} give
\begin{equation}
\left(\frac{V_n}{\e(Q_n\mid\bB)}-1\right)_+
=\frac{(V_n-\e(Q_n\mid\bB))_+}{\e(Q_n\mid\bB)}=o_{\mathbb P}(1),
\label{eqn: relative conditional mean shortfall}
\end{equation}
where the equality holds on $\{\e(Q_n\mid\bB)>0\}$. Condition~\ref{cond: primitive variance comparison}\ref{cond: reference quadratic form concentration} now gives $Q_n>0$ with probability $1-o(1)$ and $\e(Q_n\mid\bB)/Q_n=1+o_{\mathbb P}(1)$. Thus
\[
\frac{V_n}{Q_n}
\leq \left\{1+\left(\frac{V_n}{\e(Q_n\mid\bB)}-1\right)_+\right\}
       \frac{\e(Q_n\mid\bB)}{Q_n}
=1+o_{\mathbb P}(1)
\]
on the event $\{Q_n>0\}\cap\{\e(Q_n\mid\bB)>0\}$, which holds with probability $1-o(1)$. Thus \eqref{eqn: score variance over reference denominator} is proved.

Under Condition~\ref{cond: (A,B) entry-wise zero mean}, $\bmu=\bzero$. Equation~\eqref{eqn: reference quadratic conditional mean bias} then gives
\begin{equation}
\left|\e(Q_n\mid\bB)-V_n\right|=o_{\mathbb P}(n).
\label{eqn: conditional mean absolute variance error}
\end{equation}
Using \eqref{eqn: positive reference conditional mean} and \eqref{eqn: conditional mean absolute variance error} gives
\[
\frac{V_n}{Q_n}
=\frac{V_n}{\e(Q_n\mid\bB)}\,\frac{\e(Q_n\mid\bB)}{Q_n}
=\{1+o_{\mathbb P}(1)\}\{1+o_{\mathbb P}(1)\}
=1+o_{\mathbb P}(1),
\]
which proves \eqref{eqn: exact score variance ratio}.
}
\end{proof}

\begin{proof}[Proof of Theorem \ref{Thm: general dual validity}]
We start by proving \ref{thm: general asymptotic validity}.
The theorem assumes Condition~\ref{cond: approximation general} and Conditions~\ref{cond: conditional score CLT}--\ref{cond: joint approximation rate}, so \eqref{eqn: score variance over reference denominator} in Lemma~\ref{lemma: score variance over reference denominator} applies.
{
By \eqref{eqn: reference score and conditional variance}, \eqref{eqn: hat(eta)}, and \eqref{eqn: hat(zeta)},
\begin{equation}
\begin{aligned}
S_n
 &=\{\bX_\perp+\bZ(\widehat{\boldsymbol{\eta}}-\boldsymbol{\eta})\}\mt
   \{\bepsilon_\perp+\bZ(\widehat{\bzeta}-\bzeta)\}\\
 &=\widehat S_n
   +\underbrace{\bX_\perp\mt\bZ}_{\bzero_d\mt}(\widehat{\bzeta}-\bzeta)
   +(\widehat{\boldsymbol{\eta}}-\boldsymbol{\eta})\mt
      \underbrace{\bZ\mt\bepsilon_\perp}_{\bzero_d}
   +(\widehat{\boldsymbol{\eta}}-\boldsymbol{\eta})\mt
              \bZ\mt\bZ(\widehat{\bzeta}-\bzeta).
\end{aligned}
\label{eqn: general score expansion}
\end{equation}
{
Define
\begin{equation}
R_n=1+\lambda_{\max}(\bZ\mt\bZ/n)
+\frac{\max\{\|\widetilde{\bX}_\perp\|_\infty,\|\widetilde{\bepsilon}_\perp\|_\infty,\|\bZ\|_{2\to\infty}\}}{m_n}.
\label{eqn: design and residual norm envelope}
\end{equation}
Conditions~\ref{cond: approximation general}\ref{cond: approximation Gram bound} and \ref{cond: approximation general}\ref{cond: approximation upper norms} give
\begin{equation}
R_n=O_{\mathbb P}(1).
\label{eqn: design and residual norm envelope rate}
\end{equation}
}
By \eqref{eqn: general score expansion}, \eqref{eqn: design and residual norm envelope rate}, and Condition~\ref{cond: joint approximation rate}\ref{cond: projection error product rate},
\begin{equation}
|\widehat S_n-S_n|/\sqrt n
 \leq R_n\sqrt n\,\|\widehat{\boldsymbol{\eta}}-\boldsymbol{\eta}\|_2\,\|\widehat{\bzeta}-\bzeta\|_2=\convPzero.
\label{eqn: general score approximation}
\end{equation}
}
{
Since $\kappa_n\geq1$ and $m_n$ is bounded below, Condition~\ref{cond: joint approximation rate}\ref{cond: operator norm projection rates} gives $\max\{\|\widehat{\boldsymbol{\eta}}-\boldsymbol{\eta}\|_2,\|\widehat{\bzeta}-\bzeta\|_2\}=\convPzero$. By \eqref{eqn: general score approximation},
\begin{equation}
\frac{\sqrt{\kappa_n}m_n|\widehat S_n|}{n}
\leq \frac{\sqrt{\kappa_n}m_n|S_n|}{n}
   +R_n(\sqrt{\kappa_n}m_n\|\widehat{\boldsymbol{\eta}}-\boldsymbol{\eta}\|_2)\|\widehat{\bzeta}-\bzeta\|_2=\convPzero.
\label{eqn: general weighted score rate}
\end{equation}
The bound in \eqref{eqn: general weighted score rate} uses Condition~\ref{cond: joint approximation rate}\ref{cond: operator norm projection rates} and \ref{cond: operator norm alignment}.
Multiplying the third bound of \eqref{eqn: |Xperp dast epshat - Xperptilde dast epsperptilde| over rootn} in Lemma~\ref{lemma: |Xperp dast epshat - Xperptilde dast epsperptilde| over rootn} by $\sqrt{\kappa_n}$ gives
\begin{equation}
\begin{aligned}
&\frac{\sqrt{\kappa_n}\|\bX_\perp\odot\widehat{\bepsilon}
 -\widetilde{\bX}_\perp\odot\widetilde{\bepsilon}_\perp\|_2}{\sqrt n}\\
&\quad\leq O_{\mathbb P}(1)\left(
 \sqrt{\kappa_n}m_n\|\widehat{\boldsymbol{\eta}}-\boldsymbol{\eta}\|_2
 +\sqrt{\kappa_n}m_n\|\widehat{\bzeta}-\bzeta\|_2
 +\frac{\sqrt{\kappa_n}m_n|\widehat S_n|}{n}\right)\\
&\quad=O_{\mathbb P}(1)\bigl(\convPzero+\convPzero+\convPzero\bigr)
 =\convPzero.
\end{aligned}
\label{eqn: general weighted residual product rate}
\end{equation}
In \eqref{eqn: general weighted residual product rate}, the first two terms in parentheses are $\convPzero$ by Condition~\ref{cond: joint approximation rate}\ref{cond: operator norm projection rates}, and the third is $\convPzero$ by \eqref{eqn: general weighted score rate}.
}

{
Let $\bdelta=\bX_\perp\odot\widehat{\bepsilon}-\bA\odot\bB$ and
$\widehat Q_n=(\bX_\perp\odot\widehat{\bepsilon})\mt\bW(\bX_\perp\odot\widehat{\bepsilon})$. By symmetry of $\bW$,
\begin{equation}
\widehat Q_n-Q_n=2\bdelta\mt\bW(\bA\odot\bB)+\bdelta\mt\bW\bdelta.
\label{eqn: general feasible quadratic expansion}
\end{equation}
Condition~\ref{cond: joint approximation rate}\ref{cond: approximation denominator bound} gives $Q_n\geq cn$ with probability $1-o(1)$. On this event, \eqref{eqn: general weighted residual product rate} gives
\begin{equation}
\frac{|\bdelta\mt\bW\bdelta|}{Q_n}
\leq \frac{\kappa_n\|\bdelta\|_2^2}{cn}=\convPzero.
\label{eqn: general quadratic projection error}
\end{equation}
If $\bW$ is positive semidefinite, the Cauchy--Schwarz inequality and \eqref{eqn: reference score quadratic forms} give
\[
\frac{|\bdelta\mt\bW(\bA\odot\bB)|}{Q_n}
\leq \sqrt{\frac{\bdelta\mt\bW\bdelta}{Q_n}}=\convPzero
\]
by \eqref{eqn: general quadratic projection error}. Under the second alternative in Condition~\ref{cond: primitive variance comparison}\ref{cond: feasible residual product rate}, use Condition~\ref{cond: approximation general}\ref{cond: approximation fourth moments} to obtain
\[
\e\|\bA\odot\bB\|_2^2
\leq\sum_i\{\e(A_i^4)\e(B_i^4)\}^{1/2}\leq Cn.
\]
Hence $\|\bA\odot\bB\|_2/\sqrt n=O_{\mathbb P}(1)$ by Markov's inequality, and on $\{Q_n\geq cn\}$,
\[
\frac{|\bdelta\mt\bW(\bA\odot\bB)|}{Q_n}
\leq \frac{1}{c}\frac{\kappa_n\|\bdelta\|_2}{\sqrt n}
                \frac{\|\bA\odot\bB\|_2}{\sqrt n}=\convPzero.
\]
Thus \eqref{eqn: general feasible quadratic expansion} and \eqref{eqn: general quadratic projection error} give
\begin{equation}
\widehat Q_n/Q_n=1+\convPzero.
\label{eqn: general denominator approximation}
\end{equation}
In particular, $\widehat Q_n\geq cn/2$ with probability tending to one.
}

{
{
By Condition~\ref{cond: (A,B) moments}, $\e(S_n\mid\bB)=0$. Taking expectations in Condition~\ref{cond: conditional score CLT} gives
\begin{equation}
\sup_x|\p(S_n/\sqrt{V_n}\leq x)-\Phi(x)|
\leq \e\!\left[\sup_x|\p(S_n/\sqrt{V_n}\leq x\mid\bB)-\Phi(x)|\right]\longrightarrow0,
\label{eqn: marginal score limit}
\end{equation}
since the conditional error is bounded by one and tends to zero in probability.
} With \eqref{eqn: score variance over reference denominator} in Lemma~\ref{lemma: score variance over reference denominator},
\begin{equation}
|\tilde t_{\mathcal A}|
=|S_n/\sqrt{V_n}|\sqrt{V_n/Q_n}
\leq |S_n/\sqrt{V_n}|\{1+(V_n/Q_n-1)_+\}
=O_{\mathbb P}(1).
\label{eqn: general reference statistic tightness}
\end{equation}
}
By \eqref{eqn: FWL t_mathcalA = inner product over quadratic form} in Proposition~\ref{prop: FWL form of t_star},
\eqref{eqn: general score approximation}, {\eqref{eqn: general denominator approximation}, and \eqref{eqn: general reference statistic tightness}},
\begin{equation}
t_{\mathcal A}-\tilde t_{\mathcal A}
=\frac{\widehat S_n-S_n}{\sqrt{\widehat Q_n}}
+\tilde t_{\mathcal A}\left(\sqrt{Q_n/\widehat Q_n}-1\right)
=\convPzero.
\label{eqn: general t approximation}
\end{equation}
By \eqref{eqn: general t approximation} and \eqref{eqn: score variance over reference denominator} in Lemma~\ref{lemma: score variance over reference denominator}, Lemma~\ref{lemma: coverage from variance comparison} with $q_n=Q_n$ gives asymptotic validity. This proves \ref{thm: general asymptotic validity}.

For \ref{thm: general asymptotic exactness}, assume Condition~\ref{cond: (A,B) entry-wise zero mean}. It implies Condition~\ref{cond: (A,B) moments}, so \eqref{eqn: marginal score limit} and \eqref{eqn: general t approximation} hold as in \ref{thm: general asymptotic validity}. By \eqref{eqn: exact score variance ratio} in Lemma~\ref{lemma: score variance over reference denominator}, $V_n/Q_n\xrightarrow{\mathbb P}1$. Lemma~\ref{lemma: coverage from variance comparison} with $q_n=Q_n$ now gives $t_{\mathcal A}\overset{d}{\longrightarrow}N(0,1)$ and asymptotically exact coverage.
\end{proof}
\par

\section{Proofs of other results in Section \ref*{sec: theoretical overview}}
\label{sec: proofs}

Recalling that Condition~\ref{cond: (A,B) entry-wise zero mean} implies Condition~\ref{cond: (A,B) moments}, we have $\e(S_n\mid\bB)=0$ in both parts of each theorem. {
We use $S_n,V_n$ from \eqref{eqn: reference score and conditional variance} and $Q_n,Q_n^c$ from \eqref{eqn: reference score quadratic forms}.
} Each theorem assumes Condition~\ref{cond: approximation general}. For each standard error, we establish the conditional CLT, compare its denominator with $V_n$, and bound the error from estimating the projections.

\subsection{Proof of Theorem \ref{Thm: AN of tLZ}}
\label{subsec: proofs of conclusions for tLZ}

\subsubsection{Verification of Condition \ref{cond: conditional score CLT}}
\label{subsec: proofs of conclusion of AN of tLZ}

Let $s_g=\bB_g\mt\bA_g$ and $s_g^c=s_g-\e(s_g\mid\bB)$. By assumption~\ref{cond: (A,B) conditional indep clusters} of Theorem~\ref{Thm: AN of tLZ}, the pairs $(\bA_g,\bB_g)$ are independent across $g$. Hence, given $\bB$, the $\bA_g$ are independent across $g$, and so are the $s_g^c$. {
By Condition~\ref{cond: (A,B) moments},
\begin{equation}
\sum_g s_g^c=S_n-\e(S_n\mid\bB)=S_n.
\label{eqn: cluster centered score sum}
\end{equation}
Conditional independence gives
\begin{equation}
V_n=\var\!\left(\sum_g s_g^c\,\middle|\,\bB\right)
   =\sum_g\e\{(s_g^c)^2\mid\bB\}.
\label{eqn: cluster centered score sum and variance}
\end{equation}
By the Cauchy--Schwarz inequality and Condition~\ref{cond: approximation general}\ref{cond: approximation conditional moments},
}
\begin{equation}
\e(s_g^2\mid\bB)\leq C n_g\|\bB_g\|_2^2.
\label{eqn: cluster score second moment}
\end{equation}
{
Jensen's inequality gives
\begin{equation}
\e((s_g^c)^4\mid\bB)
\leq8\e(s_g^4\mid\bB)+8|\e(s_g\mid\bB)|^4
\leq16\e(s_g^4\mid\bB).
\label{eqn: cluster centered fourth moment}
\end{equation}
}
By \eqref{eqn: cluster centered fourth moment} and Condition~\ref{cond: approximation general}\ref{cond: approximation conditional moments},
\begin{equation}
\e\{(s_g^c)^4+s_g^4\mid\bB\}
\leq17\|\bB_g\|_2^4\e(\|\bA_g\|_2^4\mid\bB)
\leq Cn_g^2\|\bB_g\|_2^4.
\label{eqn: cluster score fourth moment}
\end{equation}
{
Since $\|\bB_g\|_2^2\leq L_n\|\bB\|_\infty^2$ and $n_g\leq L_n$,
\begin{equation}
\sum_g n_g^2\|\bB_g\|_2^4
\leq L_n^3\|\bB\|_\infty^2\sum_g\|\bB_g\|_2^2
=L_n^3\|\bB\|_\infty^2\|\bB\|_2^2.
\label{eqn: cluster fourth moment summation}
\end{equation}
}
Summing \eqref{eqn: cluster score fourth moment} and applying \eqref{eqn: cluster fourth moment summation} and \eqref{eqn: conditional score variance lower bound} in Lemma~\ref{lemma: conditional moment and norm event} gives
\begin{equation}
\sum_g\e\{(s_g^c)^4+s_g^4\mid\bB\}
\leq CL_n^3\|\bB\|_\infty^2\|\bB\|_2^2
\leq CnL_n^3m_n^2.
\label{eqn: cluster score moments}
\end{equation}
Applying Proposition~\ref{prop: Bobkov refined BEB} with $\delta_0=1$ and the Cauchy--Schwarz inequality {to \eqref{eqn: cluster centered score sum}, \eqref{eqn: cluster centered score sum and variance}, and \eqref{eqn: cluster score moments}} gives
\begin{equation}
\begin{aligned}
&\sup_x\bigl|\p(S_n/\sqrt{V_n}\leq x\mid\bB)-\Phi(x)\bigr|\\
&\quad\leq C\frac{\sum_g\e(|s_g^c|^3\mid\bB)}{V_n^{3/2}}
\leq C\frac{\{\sum_g\e((s_g^c)^4\mid\bB)\}^{1/2}}{V_n}
\leq C\frac{L_n^{3/2}m_n}{\sqrt n}=o(1).
\end{aligned}
\label{eqn: cluster normal approximation}
\end{equation}
The last rate follows from assumption~\ref{cond: approximation lzt} of Theorem~\ref{Thm: AN of tLZ}. Equation~\eqref{eqn: cluster normal approximation} proves Condition~\ref{cond: conditional score CLT}.

\subsubsection{Verification of Condition~\ref{cond: primitive variance comparison}}
\label{subsubsec: proofs of tLZ var approx}

{
By the definition of $\bW$,
\begin{equation}
Q_n=\sum_g s_g^2.
\label{eqn: cluster quadratic form score sum}
\end{equation}
Within clusters, $\bW_{ij}=1$. Across clusters, $\Sigma_{ij}=0$ by conditional independence given $\bB$. Thus
\begin{equation}
(1-\bW_{ij})\Sigma_{ij}=0.
\label{eqn: cluster covariance matching}
\end{equation}
Equation~\eqref{eqn: cluster covariance matching} gives Condition~\ref{cond: primitive variance comparison}\ref{cond: variance covariance matching}.
} By \eqref{eqn: cluster quadratic form score sum} and \eqref{eqn: cluster centered score sum and variance},
\begin{equation}
\e(Q_n\mid\bB)=V_n+\sum_g\{\e(s_g\mid\bB)\}^2.
\label{eqn: cluster quadratic form mean}
\end{equation}
By conditional independence, \eqref{eqn: cluster score moments}, and assumption~\ref{cond: approximation lzt} of Theorem~\ref{Thm: AN of tLZ},
\begin{equation}
\var(Q_n\mid\bB)\leq\sum_g\e(s_g^4\mid\bB)\leq Cn L_n^3m_n^2=o(n^2).
\label{eqn: cluster quadratic form moments}
\end{equation}
{
Applying Chebyshev's inequality with \eqref{eqn: cluster quadratic form mean} and \eqref{eqn: cluster quadratic form moments}, we obtain
\begin{equation}
Q_n=V_n+\sum_g\{\e(s_g\mid\bB)\}^2+o_{\mathbb P}(n).
\label{eqn: cluster quadratic form approximation}
\end{equation}
{
By \eqref{eqn: cluster quadratic form mean}, $\e(Q_n\mid\bB)\geq V_n\geq c_0n$ on $\mathcal E_n$. Subtracting \eqref{eqn: cluster quadratic form mean} from \eqref{eqn: cluster quadratic form approximation} gives $Q_n-\e(Q_n\mid\bB)=o_{\mathbb P}(n)$. Hence
\[
\left|\frac{Q_n}{\e(Q_n\mid\bB)}-1\right|
\leq\frac{|Q_n-\e(Q_n\mid\bB)|}{c_0n}=o_{\mathbb P}(1)
\]
on $\mathcal E_n$, verifying Condition~\ref{cond: primitive variance comparison}\ref{cond: reference quadratic form concentration}.

Each diagonal block of $\bW$ in \eqref{eqn: bWn diag blk for Liang-Zeger} is $\bone_{n_g}\bone_{n_g}\mt$, so $\bW$ is positive semidefinite. Hence the negative part in Condition~\ref{cond: primitive variance comparison}\ref{cond: relative mean quadratic negative part} is zero, and the first alternative in Condition~\ref{cond: primitive variance comparison}\ref{cond: feasible residual product rate} holds.
}

}

\subsubsection{Verification of Condition \ref{cond: joint approximation rate}}
\label{subsubsec: proofs of tLZ approx}

{
The Cauchy--Schwarz inequality and Condition~\ref{cond: approximation general}\ref{cond: approximation Gram bound}, \ref{cond: approximation fourth moments} give
\begin{equation}
\max\{\e\|\bZ_i A_i\|_2^2,\e\|\bZ_i B_i\|_2^2\}
\leq \{\e\|\bZ_i\|_2^4\,\max\{\e(A_i^4),\e(B_i^4)\}\}^{1/2}\leq C .
\label{eqn: cluster projection score moment}
\end{equation}
By \eqref{eqn: population OLS first-order conditions} and cluster independence,
\begin{equation}
\e\|\bZ\mt\bA/n\|_2^2
=n^{-2}\sum_g\e\left\|\sum_{i\in g}\{\bZ_iA_i-\e(\bZ_iA_i)\}\right\|_2^2.
\label{eqn: cluster pooled score variance identity}
\end{equation}
The Cauchy--Schwarz inequality and \eqref{eqn: cluster projection score moment} give
\begin{equation}
\e\|\bZ\mt\bA/n\|_2^2\leq n^{-2}\sum_g n_g\sum_{i\in g}\e\|\bZ_i A_i\|_2^2
\leq CL_n/n .
\label{eqn: cluster pooled score second moment}
\end{equation}
Similarly, $\e\|\bZ\mt\bB/n\|_2^2\leq CL_n/n$ by the calculation in \eqref{eqn: cluster pooled score second moment}.
}
From \eqref{eqn: hat(eta)},
\begin{equation}
\widehat{\boldsymbol{\eta}}-\boldsymbol{\eta}
=(\bZ\mt\bZ/n)^{-1}\bZ\mt\widetilde{\bX}_\perp/n.
\label{eqn: cluster regressor projection identity}
\end{equation}
From \eqref{eqn: hat(zeta)},
\begin{equation}
\widehat{\bzeta}-\bzeta
=(\bZ\mt\bZ/n)^{-1}\bZ\mt\widetilde{\bepsilon}_\perp/n.
\label{eqn: cluster projection error identities}
\end{equation}
{
Applying Markov's inequality to \eqref{eqn: cluster pooled score second moment} and using \eqref{eqn: cluster regressor projection identity} and \eqref{eqn: cluster projection error identities} gives
\begin{equation}
\max\{\|\widehat{\boldsymbol{\eta}}-\boldsymbol{\eta}\|_2,\|\widehat{\bzeta}-\bzeta\|_2\}
\leq \|(\bZ\mt\bZ/n)^{-1}\|_{\mathrm{op}}\!
     \max\{\|\bZ\mt\bA/n\|_2,\|\bZ\mt\bB/n\|_2\}
=O_{\mathbb P}(\sqrt{L_n/n}).
\label{eqn: cluster projection error rates}
\end{equation}
Above, the bound on $\|(\bZ\mt\bZ/n)^{-1}\|_{\mathrm{op}}$ is given by Condition~\ref{cond: approximation general}\ref{cond: approximation Gram bound}. Equations~\eqref{eqn: cluster centered score sum and variance} and \eqref{eqn: cluster score second moment} give $V_n\leq CL_n\|\bB\|_2^2$ on $\mathcal E_n$ from Lemma~\ref{lemma: conditional moment and norm event}. By Chebyshev's inequality, for $M>0$,
\begin{equation}
\p(|S_n|>M\sqrt{nL_n})
\leq \p(\mathcal E_n^c)+C/M^2 .
\label{eqn: cluster score rate by Chebyshev}
\end{equation}
Thus $S_n=O_{\mathbb P}(\sqrt{nL_n})$. Assumption~\ref{cond: approximation lzt} of Theorem~\ref{Thm: AN of tLZ} gives $L_n^2m_n/\sqrt n=o(1)$. Since $L_n\geq1$, we have $L_nm_n/\sqrt n=o(1)$. Condition~\ref{cond: approximation general}\ref{cond: approximation upper norms}--\ref{cond: approximation lower norms} gives $c\leq\|\widetilde{\bX}_\perp\|_2/\sqrt n\leq\|\widetilde{\bX}_\perp\|_\infty\leq Cm_n$ with probability $1-o(1)$, so $m_n\geq c/C$ for all sufficiently large $n$. Hence $L_n/\sqrt n=o(1)$, and \eqref{eqn: cluster projection error rates} gives
}
\begin{equation}
\sqrt n\,\|\widehat{\boldsymbol{\eta}}-\boldsymbol{\eta}\|_2\,\|\widehat{\bzeta}-\bzeta\|_2=O_{\mathbb P}(L_n/\sqrt n)=\convPzero.
\label{eqn: cluster projection product rate}
\end{equation}
Using $\kappa_n=L_n$ and $L_nm_n/\sqrt n=o(1)$ with \eqref{eqn: cluster projection error rates} and \eqref{eqn: cluster score rate by Chebyshev} gives
\begin{equation}
\sqrt{\kappa_n}m_n\max\{\|\widehat{\boldsymbol{\eta}}-\boldsymbol{\eta}\|_2,\|\widehat{\bzeta}-\bzeta\|_2,|S_n|/n\}
=O_{\mathbb P}(L_nm_n/\sqrt n)=\convPzero.
\label{eqn: cluster weighted projection error rates}
\end{equation}
{
{
By definition, we have $\bW_{ii}=1$. By \eqref{eqn: cluster quadratic form mean} and \eqref{eqn: conditional score variance lower bound} in Lemma~\ref{lemma: conditional moment and norm event},
\begin{equation}
\e(Q_n\mid\bB)\geq V_n\geq c_0n\quad\text{on }\mathcal E_n.
\label{eqn: cluster conditional mean lower bound}
\end{equation}
By Condition~\ref{cond: primitive variance comparison}\ref{cond: reference quadratic form concentration}, $Q_n\geq\e(Q_n\mid\bB)/2$ with probability $1-o(1)$. Thus
}
\begin{equation}
\max_i\bW_{ii}=1,\qquad \p(Q_n\geq c_0n/2)=1-o(1).
\label{eqn: cluster diagonal and denominator regularity}
\end{equation}
Equation~\eqref{eqn: cluster diagonal and denominator regularity} verifies Condition~\ref{cond: joint approximation rate}\ref{cond: variance diagonal bound} and \ref{cond: approximation denominator bound}.
}

\subsection{Proof of Theorem \ref{Thm: AN of tHAC}}
\label{subsec: proof of HAC}

\subsubsection{Verification of Condition \ref{cond: conditional score CLT}}
\label{subsubsec: HAC conditional CLT}

Fix $\bb$ satisfying Condition~\ref{cond: (A,B) moments}, assumption~\ref{cond: (A, B) mixing and moments} of Theorem~\ref{Thm: AN of tHAC}, and the bounds of Lemma~\ref{lemma: conditional moment and norm event}. Since $t^{-a}\leq t^{-\min\{a,11/5\}}$ for $t\geq1$, we may take $2<a\leq11/5$ throughout this proof. For $i\ne j$, let $U$ and $V$ be functions of $A_i$ and $A_j$, respectively, with conditional fourth moments bounded by $C$. H\"older's inequality gives
\begin{equation}
|\cov_{\bb}(U,V)|
\leq \bigl\{\e_{\bb}\bigl(|U-\e_{\bb}U|^4\bigr)\bigr\}^{1/4}
       \bigl\{\e_{\bb}\bigl(|\e_{\bb}(V\mid A_i)-\e_{\bb}V|^{4/3}\bigr)\bigr\}^{3/4}.
\label{eqn: HAC conditional covariance Holder bound}
\end{equation}
Applying \eqref{eqn: alpha mixing conditional expectation bound} in Proposition~\ref{prop: Lemma 2.1 in Mcleish1975maximal} with $(p,r)=(4/3,4)$ and using the bound on $\alpha_{\bb}$ in \eqref{eqn: HAC alpha mixing} gives
\begin{equation}
|\cov_{\bb}(U,V)|\leq C\alpha_{\bb}(|i-j|)^{1/2}
\leq C(1+|i-j|)^{-a/2}.
\label{eqn: HAC fourth moment coordinate covariance}
\end{equation}
For $i=j$, the Cauchy--Schwarz inequality gives the final bound in \eqref{eqn: HAC fourth moment coordinate covariance}.

Set $\omega_i=b_i A_i^c(\bb)$. By \eqref{eqn: centered coordinates under conditional law},
\begin{equation}
\e_{\bb}(\omega_i)
=b_i\{\e_{\bb}(A_i)-\e_{\bb}(A_i)\}=0.
\label{eqn: HAC summand centering}
\end{equation}
Condition~\ref{cond: (A,B) moments} gives
\begin{equation}
\sum_{i=1}^n\omega_i
=\bb\mt\bA-\bb\mt\e_{\bb}(\bA)=S_n.
\label{eqn: HAC centered summand sum}
\end{equation}
By the triangle inequality, Jensen's inequality, and Condition~\ref{cond: approximation general}\ref{cond: approximation conditional moments},
\begin{equation}
\{\e_{\bb}|\omega_i|^4\}^{1/4}\leq 2|b_i|\{\e_{\bb}|A_i|^4\}^{1/4}\leq Cm_n.
\label{eqn: HAC summand centering and moments}
\end{equation}
Since $\sigma(\omega_i)\subseteq\sigma(A_i)$, \eqref{eqn: conditional lag mixing coefficient} and assumption~\ref{cond: (A, B) mixing and moments} of Theorem~\ref{Thm: AN of tHAC} give
\begin{equation}
\max_{1\leq s\leq n-t}\alpha_{\p_{\bb}}
\bigl(\sigma(\omega_1,\ldots,\omega_s),\,\sigma(\omega_{s+t},\ldots,\omega_n)\bigr)
\leq\alpha_{\bb}(t)\leq Ct^{-a}.
\label{eqn: HAC summand mixing}
\end{equation}
By Proposition~\ref{prop: eigenvalue bound by row sums} and \eqref{eqn: HAC fourth moment coordinate covariance},
\begin{equation}
\|\bSigma(\bb)\|_{\mathrm{op}}
\leq \max_i\sum_j|\Sigma_{ij}(\bb)|
\leq C\sum_{t=0}^{\infty}(1+t)^{-a/2}<\infty.
\label{eqn: HAC conditional covariance norm}
\end{equation}
By \eqref{eqn: HAC centered summand sum} and \eqref{eqn: conditional score variance lower bound} in Lemma~\ref{lemma: conditional moment and norm event},
\begin{equation}
c_0n\leq \var_{\bb}\!\left(\sum_{i=1}^n\omega_i\right)
=V_n(\bb)=\bb\mt\bSigma(\bb)\bb.
\label{eqn: HAC conditional score variance lower bound}
\end{equation}
Applying \eqref{eqn: HAC conditional covariance norm} and the bound on $\|\bb\|_2$ in \eqref{eqn: conditional score variance lower bound} in Lemma~\ref{lemma: conditional moment and norm event} gives
\begin{equation}
V_n(\bb)\leq \|\bSigma(\bb)\|_{\mathrm{op}}\|\bb\|_2^2\leq Cn.
\label{eqn: HAC conditional score variance}
\end{equation}
Since $a>2$, choose $u$ and $v$ such that $1/(a+1)<u<1/3$ and $(1-u)/a<v<u$. Set $p=\lfloor n^u\rfloor$, $q=\lfloor n^v\rfloor$, and $k=\lfloor n/(p+q)\rfloor$. For $j=1,\ldots,k$, let $I_j$ contain the first $p$ indices in the $j$th consecutive group of $p+q$ indices. Let $H$ contain the indices outside $I_1,\ldots,I_k$. By \eqref{eqn: HAC centered summand sum},
\begin{equation}
S_n=\sum_{j=1}^k U_j+S_{n,H},\qquad
U_j=\sum_{i\in I_j}\omega_i,\qquad S_{n,H}=\sum_{i\in H}\omega_i.
\label{eqn: HAC block score decomposition}
\end{equation}
Since $|H|\leq kq+p+q$, \eqref{eqn: HAC conditional covariance norm} gives
\begin{equation}
\var_{\bb}(S_{n,H})\leq\|\bSigma(\bb)\|_{\mathrm{op}}\sum_{i\in H}b_i^2
\leq C m_n^2(n^{1-u+v}+n^u)=o(n).
\label{eqn: HAC omitted block variance}
\end{equation}
The rate in \eqref{eqn: HAC omitted block variance} follows from $v<u<1$ and assumption~\ref{cond: approximation hact} of Theorem~\ref{Thm: AN of tHAC}. By \eqref{eqn: HAC block score decomposition} and the Cauchy--Schwarz inequality,
\begin{equation}
\left|\var_{\bb}\!\left(\sum_j U_j\right)-V_n(\bb)\right|
\leq \var_{\bb}(S_{n,H})+2\{V_n(\bb)\var_{\bb}(S_{n,H})\}^{1/2}=o(n),
\label{eqn: HAC retained block variance}
\end{equation}
where the last equality uses \eqref{eqn: HAC conditional score variance} and \eqref{eqn: HAC omitted block variance}.

For $j\ne j'$, indices in $I_j$ and $I_{j'}$ are separated by at least $q$. Applying \eqref{eqn: HAC fourth moment coordinate covariance} and $2|b_i b_l|\leq b_i^2+b_l^2$ gives
\begin{equation}
\begin{aligned}
\sum_{j\ne j'}|\cov_{\bb}(U_j,U_{j'})|
&\leq C\sum_{|i-l|\geq q}|b_i b_l|(1+|i-l|)^{-a/2}\\
&\leq C\|\bb\|_2^2\sum_{h\geq q}(1+h)^{-a/2}=o(n).
\end{aligned}
\label{eqn: HAC covariance across blocks}
\end{equation}
The last equality in \eqref{eqn: HAC covariance across blocks} uses $\|\bb\|_2^2\leq Cn$, $a>2$, and $q\to\infty$. Set $s_n^2=\sum_j\var_{\bb}(U_j)$. Subtracting the covariances in \eqref{eqn: HAC covariance across blocks} from the variance in \eqref{eqn: HAC retained block variance} gives $s_n^2=V_n(\bb)+o(n)$. Thus $s_n^2/V_n(\bb)\to1$ by \eqref{eqn: HAC conditional score variance lower bound}.

For fixed $t$, let $f_j(t)=e^{\sqrt{-1}tU_j/s_n}$. By H\"older's inequality and \eqref{eqn: HAC summand centering and moments},
\begin{equation}
\frac{1}{s_n^4}\sum_j\e_{\bb}|U_j|^4
\leq \frac{p^3}{s_n^4}\sum_j\sum_{i\in I_j}\e_{\bb}|\omega_i|^4
\leq Cn^{3u-1}m_n^4=o(1).
\label{eqn: HAC independent block Lyapunov bound}
\end{equation}
The rate in \eqref{eqn: HAC independent block Lyapunov bound} uses assumption~\ref{cond: approximation hact} with $\kappa=(1-3u)/4>0$. Since $\e_{\bb}U_j=0$ by \eqref{eqn: HAC summand centering}, the Lyapunov CLT applied to independent variables with distributions as $U_j$'s gives
\begin{equation}
\prod_{j=1}^k\e_{\bb}f_j(t)\longrightarrow e^{-t^2/2}.
\label{eqn: HAC independent block characteristic limit}
\end{equation}
The product $\prod_{l<j} f_l(t)$ and $f_j(t)$ are functions of blocks separated by $q$ indices, and both have modulus one. Applying \eqref{eqn: alpha mixing conditional expectation bound} with exponents $1$ and $\infty$ to their real and imaginary parts, and using \eqref{eqn: HAC summand mixing}, gives
\begin{equation}
\begin{aligned}
\left|\e_{\bb}\prod_{j=1}^k f_j(t)-\prod_{j=1}^k\e_{\bb} f_j(t)\right|
&\leq \sum_{j=2}^k\left|\e_{\bb}\prod_{l=1}^j f_l(t)
 -\left(\e_{\bb}\prod_{l<j} f_l(t)\right)\e_{\bb} f_j(t)\right|\\
&\leq Ck\alpha_{\bb}(q)\leq Cn^{1-u-av}=o(1).
\end{aligned}
\label{eqn: HAC block characteristic functions}
\end{equation}
Here $1-u-av<0$ by the choice of $v$. Equations \eqref{eqn: HAC independent block characteristic limit} and \eqref{eqn: HAC block characteristic functions} give
\begin{equation}
\e_{\bb}\exp\!\left(\frac{\sqrt{-1}t}{s_n}\sum_{j=1}^k U_j\right)
=\e_{\bb}\prod_{j=1}^k f_j(t)\longrightarrow e^{-t^2/2}.
\label{eqn: HAC retained block characteristic limit}
\end{equation}
By \eqref{eqn: HAC omitted block variance} and Chebyshev's inequality,
\begin{equation}
\frac{S_{n,H}}{\sqrt{V_n(\bb)}}\longrightarrow 0
\quad\text{in $\p_{\bb}$-probability}.
\label{eqn: HAC omitted block probability limit}
\end{equation}
Using \eqref{eqn: HAC block score decomposition}, \eqref{eqn: HAC retained block characteristic limit}, \eqref{eqn: HAC omitted block probability limit}, and $s_n^2/V_n(\bb)\to1$, L\'evy's theorem and Slutsky's theorem give the standard normal limit for $S_n/\sqrt{V_n(\bb)}$. Since $\Phi$ is continuous,
\begin{equation}
\sup_x\left|\p_{\bb}\!\left(S_n/\sqrt{V_n(\bb)}\leq x\right)-\Phi(x)\right|\longrightarrow 0.
\label{eqn: HAC conditional normal approximation}
\end{equation}
Equation~\eqref{eqn: HAC conditional normal approximation} holds for every sequence of $\bb$ on the event of Lemma~\ref{lemma: conditional moment and norm event}. This event has probability $1-o(1)$, which gives Condition~\ref{cond: conditional score CLT}.
Equation~\eqref{eqn: HAC conditional score variance} gives $S_n=O_{\mathbb P}(\sqrt n)$ by Chebyshev's inequality.

\subsubsection{Verification of Condition~\ref{cond: primitive variance comparison}}
\label{subsubsec: hac conditional LLN}

\noindent\textbf{Verifying Condition~\ref{cond: primitive variance comparison}\ref{cond: variance covariance matching}}\enspace Set
\[
M_n=n^{(a-2)/16},\qquad
D_i=A_i^c(\bb)\mathbb I(|A_i^c(\bb)|>M_n),\qquad
A_i^\star=A_i^c(\bb)-D_i+\e_{\bb}D_i.
\]
{
Since $A_i^\star$ is the centered version of $A_i^c(\bb)\mathbb I(|A_i^c(\bb)|\leq M_n)$,
\begin{equation}
\e_{\bb}(A_i^\star)=0,\qquad |A_i^\star|\leq 2M_n.
\label{eqn: HAC truncated centering and support}
\end{equation}
By Jensen's inequality and Condition~\ref{cond: approximation general}\ref{cond: approximation conditional moments},
\begin{equation}
\{\e_{\bb}(|A_i^\star|^4)\}^{1/4}
   \leq 2\{\e_{\bb}(|A_i^c(\bb)|^4)\}^{1/4}\leq C.
\label{eqn: HAC truncated fourth moment}
\end{equation}
Since $D_i^2\leq M_n^{-2}|A_i^c(\bb)|^4$,
\begin{equation}
\e_{\bb}(D_i^2)\leq M_n^{-2}\e_{\bb}(|A_i^c(\bb)|^4)\leq C/M_n^2.
\label{eqn: HAC truncation moments}
\end{equation}
} Write $\Sigma_{ij}^\star=\cov_{\bb}(A_i^\star,A_j^\star)$.
Then
\begin{equation}
\begin{aligned}
\Sigma_{ij}^\star-\Sigma_{ij}(\bb)
&=\cov_{\bb}(A_i^\star,A_j^\star)-\cov_{\bb}(A_i^c(\bb),A_j^c(\bb))\\
&=\cov_{\bb}(A_i^\star-A_i^c(\bb),A_j^\star)
  +\cov_{\bb}(A_i^c(\bb),A_j^\star-A_j^c(\bb))\\
&=-\cov_{\bb}(D_i,A_j^\star)-\cov_{\bb}(A_i^c(\bb),D_j).
\end{aligned}
\label{eqn: HAC truncation covariance identity}
\end{equation}
The Cauchy--Schwarz inequality with \eqref{eqn: HAC truncated fourth moment} and \eqref{eqn: HAC truncation moments} bounds each term by $C/M_n$. Equation~\eqref{eqn: HAC fourth moment coordinate covariance} also bounds it by $C(1+|i-j|)^{-a/2}$. Thus, for every $\varepsilon>0$ and all sufficiently large $n$,
\begin{equation}
\max_i\sum_j|\Sigma_{ij}^\star-\Sigma_{ij}(\bb)|
\leq C\sum_{t\geq0}\min\{M_n^{-1},(1+t)^{-a/2}\}\leq\varepsilon.
\label{eqn: HAC truncated covariance difference}
\end{equation}
\begingroup
\setlength{\abovedisplayskip}{6pt plus 2pt minus 2pt}
\setlength{\belowdisplayskip}{6pt plus 2pt minus 2pt}
Above, the last inequality is implied by the dominated convergence theorem. Define
\[
Q^\star=(\bA^\star\odot\bb)\mt\bW(\bA^\star\odot\bb).
\]
By \eqref{eqn: HAC truncated centering and support} and \eqref{eqn: HAC conditional score variance lower bound},
\[
\e_{\bb}Q^\star-V_n(\bb)
=\sum_{i,j}b_i b_j\bigl\{\bW_{ij}\Sigma_{ij}^\star-\Sigma_{ij}(\bb)\bigr\}.
\]
Since $\bW_{ij}\Sigma_{ij}^\star-\Sigma_{ij}(\bb)$ is symmetric in $i,j$, the sums weighted by $b_i^2$ and $b_j^2$ agree after interchanging $i$ and $j$. Using $2|b_i b_j|\leq b_i^2+b_j^2$ gives
\[
\begin{aligned}
|\e_{\bb}Q^\star-V_n(\bb)|
&\leq \tfrac12\sum_{i,j}(b_i^2+b_j^2)
        |\bW_{ij}\Sigma_{ij}^\star-\Sigma_{ij}(\bb)|\\
&=\sum_i b_i^2\sum_j|\bW_{ij}\Sigma_{ij}^\star-\Sigma_{ij}(\bb)|\\
&\leq \|\bb\|_2^2\max_i\sum_j|\bW_{ij}\Sigma_{ij}^\star-\Sigma_{ij}(\bb)|.
\end{aligned}
\]
Adding and subtracting $\bW_{ij}\Sigma_{ij}(\bb)$ and using $|\bW_{ij}|\leq C$ from assumption~\ref{cond: hac weight} of Theorem~\ref{Thm: AN of tHAC} gives
\begin{equation}
\frac{|\e_{\bb}Q^\star-V_n(\bb)|}{\|\bb\|_2^2}
\leq C\max_i\sum_j|\Sigma^\star_{ij}-\Sigma_{ij}(\bb)|
+\max_i\sum_j|1-\bW_{ij}|\,|\Sigma_{ij}(\bb)|.
\label{eqn: HAC truncated quadratic expectation decomposition}
\end{equation}
Set $K_{L_n}(t)=0$ for $t>L_n$, so $\bW_{ij}=K_{L_n}(|i-j|)$ for all $i,j$. For each $i$ and each lag $t\geq0$, at most two indices $j$ satisfy $|i-j|=t$. By \eqref{eqn: HAC fourth moment coordinate covariance},
\[
\sum_{\substack{1\leq j\leq n\\ |i-j|=t}}|\Sigma_{ij}(\bb)|
\leq 2C(1+t)^{-a/2}.
\]
Since \eqref{eqn: HAC truncated covariance difference} bounds the first term on the right of \eqref{eqn: HAC truncated quadratic expectation decomposition} by $o(1)$, grouping the second term by lag gives
\begin{equation}
\begin{aligned}
\frac{|\e_{\bb}Q^\star-V_n(\bb)|}{\|\bb\|_2^2}
&\leq o(1)+\max_i\sum_{t=0}^{n-1}|1-K_{L_n}(t)|
       \sum_{\substack{1\leq j\leq n\\ |i-j|=t}}|\Sigma_{ij}(\bb)|\\
&\leq o(1)+2C\sum_{t=0}^{\infty}|1-K_{L_n}(t)|(1+t)^{-a/2}.
\end{aligned}
\label{eqn: HAC truncated quadratic form expectation}
\end{equation}
\endgroup
By assumption~\ref{cond: hac weight} of Theorem~\ref{Thm: AN of tHAC}, $L_n\to\infty$. Thus for each fixed $t$, eventually $t\leq L_n$, and $K_{L_n}(t)=\omega_t^{(n)}\to1$. The same assumption gives $|K_{L_n}(t)|\leq C$ for $t\leq L_n$, and the zero extension preserves this bound for $t>L_n$. Hence
\[
0\leq |1-K_{L_n}(t)|(1+t)^{-a/2}\leq(1+C)(1+t)^{-a/2}.
\]
Since $a>2$, the bound is summable because
\[
\sum_{t=0}^{\infty}(1+t)^{-a/2}
\leq 1+\int_1^\infty x^{-a/2}\,dx
=1+\frac{2}{a-2}<\infty.
\]
The dominated convergence theorem therefore gives
\[
\lim_{n\to\infty}\sum_{t=0}^\infty |1-K_{L_n}(t)|(1+t)^{-a/2}
=\sum_{t=0}^\infty\lim_{n\to\infty}|1-K_{L_n}(t)|(1+t)^{-a/2}=0.
\]
It follows from \eqref{eqn: HAC truncated quadratic form expectation} that $|\e_{\bb}Q^\star-V_n(\bb)|/\|\bb\|_2^2=o(1)$. {
By symmetry and the kernel bound used in \eqref{eqn: HAC truncated quadratic form expectation},
\begin{equation}
\frac{1}{n}\sum_{i,j}|1-\bW_{ij}|\,|b_i b_j\Sigma_{ij}(\bb)|
\leq \frac{\|\bb\|_2^2}{n}\max_i\sum_j|1-\bW_{ij}|\,|\Sigma_{ij}(\bb)|
=o(1).
\label{eqn: HAC conditional covariance matching}
\end{equation}
Equation~\eqref{eqn: HAC conditional covariance matching} gives Condition~\ref{cond: primitive variance comparison}\ref{cond: variance covariance matching}.
}

\noindent\textbf{Verifying Condition~\ref{cond: primitive variance comparison}\ref{cond: reference quadratic form concentration}}\enspace To bound the conditional variance of $Q^\star$, we use the mixing bound in \eqref{eqn: HAC alpha mixing}. Since $Q^\star=\sum_{i,j}\bW_{ij}b_i b_j A_i^\star A_j^\star$, bilinearity of covariance gives
\[
\var_{\bb}(Q^\star)
=\sum_{i,j,k,l}\bW_{ij}\bW_{kl}\,b_i b_j b_k b_l\,
  \cov_{\bb}(A_i^\star A_j^\star,A_k^\star A_l^\star).
\]
{
By \eqref{eqn: HAC truncated centering and support}, $\e_{\bb}(A_i^\star A_j^\star)=\Sigma_{ij}^\star$. Define the fourth cumulant by
\[
\Gamma_{ijkl}^\star
=\e_{\bb}(A_i^\star A_j^\star A_k^\star A_l^\star)
 -\Sigma_{ij}^\star\Sigma_{kl}^\star
 -\Sigma_{ik}^\star\Sigma_{jl}^\star
 -\Sigma_{il}^\star\Sigma_{jk}^\star.
\]
}
Then,
\begin{equation}
\begin{aligned}
\cov_{\bb}(A_i^\star A_j^\star,A_k^\star A_l^\star)
&=\e_{\bb}(A_i^\star A_j^\star A_k^\star A_l^\star)
  -\e_{\bb}(A_i^\star A_j^\star)\,\e_{\bb}(A_k^\star A_l^\star)\\
&=\e_{\bb}(A_i^\star A_j^\star A_k^\star A_l^\star)
  -\Sigma_{ij}^\star\Sigma_{kl}^\star\\
&=\Gamma_{ijkl}^\star+\Sigma_{ik}^\star\Sigma_{jl}^\star
                       +\Sigma_{il}^\star\Sigma_{jk}^\star.
\end{aligned}
\label{eqn: HAC truncated product covariance decomposition}
\end{equation}
We derive a bound on the sum of the absolute fourth cumulants in the following lemma and leave its proof to Section~\ref{subsubsec: HAC fourth cumulant proof}.

\begin{lemma}
\label{lemma: HAC fourth cumulant sum}
Fix $\bb$ satisfying assumption~\ref{cond: (A, B) mixing and moments} of Theorem~\ref{Thm: AN of tHAC} with $2<a<3$. Then
\begin{equation}
\sum_{i,j,k,l}|\Gamma_{ijkl}^\star|
\leq CnM_n^4\sum_{s=0}^{n-1}(1+s)^{2-a}
\leq C M_n^4 n^{4-a}.
\label{eqn: HAC fourth cumulant sum}
\end{equation}
\end{lemma}

{
By \eqref{eqn: HAC fourth moment coordinate covariance}, for each $(i,j)$,
\begin{equation}
\sum_{k,l}\bigl(|\Sigma_{ik}^\star\Sigma_{jl}^\star|
              +|\Sigma_{il}^\star\Sigma_{jk}^\star|\bigr)
\leq 2\left(\max_i\sum_k|\Sigma_{ik}^\star|\right)^2\leq C.
\label{eqn: HAC paired covariance sums}
\end{equation}
By \eqref{eqn: hac kernel weights}, $\bW_{ij}=0$ for $|i-j|>L_n$. Since $L_n\geq1$, the number of ordered pairs with nonzero weight satisfies
\[
\sum_{i=1}^n\sum_{j=1}^n\mathbb I(\bW_{ij}\ne0)
\leq\sum_{i=1}^n\#\{1\leq j\leq n:|i-j|\leq L_n\}
\leq n(2L_n+1)\leq 3nL_n.
\]
Assumption~\ref{cond: hac weight} of Theorem~\ref{Thm: AN of tHAC} and \eqref{eqn: conditional score variance lower bound} in Lemma~\ref{lemma: conditional moment and norm event} give
\[
\max_{i,j}|\bW_{ij}b_i b_j|
\leq \max_{i,j}|\bW_{ij}|\,\|\bb\|_\infty^2
\leq C m_n^2.
\]
Then,
\[
\begin{aligned}
&\sum_{i,j,k,l}|\bW_{ij}b_i b_j\,\bW_{kl}b_k b_l|
  \bigl(|\Sigma_{ik}^\star\Sigma_{jl}^\star|+|\Sigma_{il}^\star\Sigma_{jk}^\star|\bigr)\\
&\quad\leq C m_n^4\sum_{i,j:\,\bW_{ij}\ne0}\sum_{k,l}
  \bigl(|\Sigma_{ik}^\star\Sigma_{jl}^\star|+|\Sigma_{il}^\star\Sigma_{jk}^\star|\bigr)
 \leq C m_n^4 nL_n,
\end{aligned}
\]
where \eqref{eqn: HAC paired covariance sums} bounds the inner sum for each $(i,j)$. For the fourth cumulants, \eqref{eqn: HAC fourth cumulant sum} in Lemma~\ref{lemma: HAC fourth cumulant sum} gives
\[
\sum_{i,j,k,l}|\bW_{ij}b_i b_j\,\bW_{kl}b_k b_l\,\Gamma_{ijkl}^\star|
\leq C m_n^4\sum_{i,j,k,l}|\Gamma_{ijkl}^\star|
\leq C m_n^4 M_n^4 n^{4-a}.
\]
Adding the two bounds and using $V_n(\bb)\geq c_0n$ from \eqref{eqn: HAC conditional score variance lower bound} gives
\begin{equation}
\frac{\var_{\bb}(Q^\star)}{V_n(\bb)^2}
\leq \frac{Cm_n^4}{n^2}\{nL_n+M_n^4 n^{4-a}\}.
\label{eqn: HAC truncated variance contributions}
\end{equation}
Substituting $L_n=O(\sqrt n)$ and $M_n^4=n^{(a-2)/4}$ and using assumption~\ref{cond: approximation hact} of Theorem~\ref{Thm: AN of tHAC} gives
\begin{equation}
\frac{\var_{\bb}(Q^\star)}{V_n(\bb)^2}\leq C m_n^4\{n^{-1/2}+n^{-3(a-2)/4}\}=o(1).
\label{eqn: HAC truncated quadratic form variance}
\end{equation}
Indeed, $m_n^4=o_n(n^{(a-2)/4})$, where $(a-2)/4\leq1/20<1/2$ and $(a-2)/4<3(a-2)/4$.
By the Chebyshev inequality, \eqref{eqn: HAC truncated quadratic form variance}, and \eqref{eqn: HAC truncated quadratic form expectation}, $Q^\star/V_n=1+\convPzero$.
}

To remove the truncation, define $p_n(\bb)=\p_{\bb}(\|\bA^c(\bb)\|_\infty>M_n)$. Then, almost surely,
\[
p_n(\bB)=\p(\|\bA^c(\bB)\|_\infty>M_n\mid\bB).
\] {
The norm and moment bounds give
\begin{equation}
\|\bA^c(\bB)\|_\infty
\leq\|\bA\|_\infty+\max_i|\e(A_i\mid\bB)|=O_{\mathbb P}(m_n).
\label{eqn: HAC centered coordinate maximum}
\end{equation}
Since $m_n=o_n(M_n)$ by assumption~\ref{cond: approximation hact} of Theorem~\ref{Thm: AN of tHAC}, integrating over the law $\mathcal L(\bB)$ of $\bB$ gives
\begin{equation}
\e[p_n(\bB)]
=\int_{\mathbb R^n}p_n(\bb)\,\mathcal L(\bB)(d\bb)
=\p(\|\bA^c(\bB)\|_\infty>M_n)=o(1).
\label{eqn: HAC truncation probability}
\end{equation}
} For any unit vector $\bu_0$, $\bu_0\mt\bD$ vanishes outside the event $\{\|\bA^c(\bb)\|_\infty>M_n\}$. By the conditional Cauchy--Schwarz inequality and the covariance row-sum bound from \eqref{eqn: HAC fourth moment coordinate covariance},
\begin{equation}
|\e_{\bb}(\bu_0\mt\bD)|^2
\leq p_n(\bb)\{\var_{\bb}(\bu_0\mt\bD)+|\e_{\bb}(\bu_0\mt\bD)|^2\}
\leq p_n(\bb)\{C+|\e_{\bb}(\bu_0\mt\bD)|^2\}.
\label{eqn: HAC truncation mean bound}
\end{equation}
{
Taking the supremum over $\|\bu_0\|_2=1$ in \eqref{eqn: HAC truncation mean bound} gives
\begin{equation}
(1-p_n(\bb))\|\e_{\bb}\bD\|_2^2\leq Cp_n(\bb).
\label{eqn: HAC truncation correction norm}
\end{equation}
On the complement of $\{\|\bA^c(\bb)\|_\infty>M_n\}$, $\bA^\star=\bA^c(\bb)+\e_{\bb}\bD$. Since $\bW$ is positive semidefinite, the triangle inequality gives
\[
\begin{aligned}
\sqrt{Q^\star}
&=\bigl\|\bW^{1/2}(\bb\odot\bA^c(\bb))
       +\bW^{1/2}(\bb\odot\e_{\bb}\bD)\bigr\|_2\\
&\leq \sqrt{Q_n^c}+\|\bW^{1/2}(\bb\odot\e_{\bb}\bD)\|_2,\\
\sqrt{Q_n^c}
&=\bigl\|\bW^{1/2}(\bb\odot\bA^\star)
       -\bW^{1/2}(\bb\odot\e_{\bb}\bD)\bigr\|_2\\
&\leq \sqrt{Q^\star}+\|\bW^{1/2}(\bb\odot\e_{\bb}\bD)\|_2.
\end{aligned}
\]
Thus both $\sqrt{Q^\star}-\sqrt{Q_n^c}$ and $\sqrt{Q_n^c}-\sqrt{Q^\star}$ are at most $\|\bW^{1/2}(\bb\odot\e_{\bb}\bD)\|_2$. Assumption~\ref{cond: hac weight} of Theorem~\ref{Thm: AN of tHAC} gives $\|\bW\|_{\mathrm{op}}\leq\max_i\sum_j|\bW_{ij}|\leq C(2L_n+1)$. Using \eqref{eqn: conditional score variance lower bound} in Lemma~\ref{lemma: conditional moment and norm event} gives
\begin{equation}
\begin{aligned}
\left|\sqrt{Q^\star/V_n}-\sqrt{Q_n^c/V_n}\right|
&\leq\frac{\|\bW^{1/2}(\bb\odot\e_{\bb}\bD)\|_2}{\sqrt{V_n}}\\
&\leq\frac{\|\bW\|_{\mathrm{op}}^{1/2}\|\bb\|_\infty}{\sqrt{V_n}}\,
       \|\e_{\bb}\bD\|_2
 \leq C m_n\sqrt{L_n/n}\,\|\e_{\bb}\bD\|_2.
\end{aligned}
\label{eqn: HAC truncation transfer}
\end{equation}
By \eqref{eqn: HAC truncation probability}, averaging the conditional probability of the event $\{\|\bA^c(\bb)\|_\infty>M_n\}$ over the law of $\bB$ gives $o(1)$, and Markov's inequality gives $p_n(\bB)=\convPzero$. Equations~\eqref{eqn: HAC truncation correction norm} and \eqref{eqn: HAC truncation transfer}, with $m_n\sqrt{L_n/n}\leq m_n L_n/\sqrt n=o(1)$, give $Q_n^c/V_n=1+\convPzero$.
}

Let $\boldsymbol{\vartheta}=\e_{\bb}(\bA)\odot\bb$ and $J_n=(\bA^c(\bb)\odot\bb)\mt\bW\boldsymbol{\vartheta}$. The conditional mean of $J_n$ is zero. By the covariance row-sum bound and $\|\boldsymbol{\vartheta}\|_2\leq C\|\bb\|_2$,
\begin{equation}
\var_{\bb}(J_n)
=(\bb\odot\bW\boldsymbol{\vartheta})\mt\bSigma(\bb)
 (\bb\odot\bW\boldsymbol{\vartheta})
\leq C m_n^2 L_n^2\|\bb\|_2^2=o(n^2).
\label{eq:HAC-cross-term-improved-bound}
\end{equation}
Thus $J_n=o_{\mathbb P}(n)$ by \eqref{eq:HAC-cross-term-improved-bound} and Chebyshev's inequality. {
Since $\bW$ is positive semidefinite,
\begin{equation}
Q_n=Q_n^c+2J_n+\boldsymbol{\vartheta}\mt\bW\boldsymbol{\vartheta}
\geq Q_n^c-2|J_n|=V_n+o_{\mathbb P}(n).
\label{eqn: HAC quadratic form lower bound}
\end{equation}
{
By \eqref{eqn: HAC conditional covariance matching},
\[
|\e(Q_n^c\mid\bB)-V_n|
=\left|\sum_{i,j}(\bW_{ij}-1)B_iB_j\Sigma_{ij}\right|=o_{\mathbb P}(n).
\]
By \eqref{eqn: HAC truncation transfer} and \eqref{eqn: HAC conditional score variance}, $Q_n^c-V_n=V_n\,o_{\mathbb P}(1)=o_{\mathbb P}(n)$. Since $\e(J_n\mid\bB)=0$, the decomposition in \eqref{eqn: HAC quadratic form lower bound} gives
\[
Q_n-\e(Q_n\mid\bB)
=(Q_n^c-V_n)-\{\e(Q_n^c\mid\bB)-V_n\}+2J_n=o_{\mathbb P}(n).
\]
Since $\bW$ is positive semidefinite,
\begin{equation}
\e(Q_n\mid\bB)\geq\e(Q_n^c\mid\bB)=V_n+o_{\mathbb P}(n).
\label{eqn: HAC conditional quadratic form mean lower bound}
\end{equation}
By \eqref{eqn: HAC conditional quadratic form mean lower bound} and \eqref{eqn: HAC conditional score variance lower bound}, $\e(Q_n\mid\bB)\geq c_0n/2$ with probability $1-o(1)$. We then prove Condition~\ref{cond: primitive variance comparison}\ref{cond: reference quadratic form concentration} by
\[
\left|\frac{Q_n}{\e(Q_n\mid\bB)}-1\right|
=\frac{|Q_n-\e(Q_n\mid\bB)|}{\e(Q_n\mid\bB)}
\leq\frac{2|Q_n-\e(Q_n\mid\bB)|}{c_0n}
=o_{\mathbb P}(1)
\]
on this event.

By assumption~\ref{cond: hac weight} of Theorem~\ref{Thm: AN of tHAC}, $\bW$ is positive semidefinite. Hence the negative part in Condition~\ref{cond: primitive variance comparison}\ref{cond: relative mean quadratic negative part} is zero, and the first alternative in Condition~\ref{cond: primitive variance comparison}\ref{cond: feasible residual product rate} holds.
}

}

\subsubsection{Verification of Condition \ref{cond: joint approximation rate}}
\label{subsubsec: HAC approximation rates}

{
Let $\bU_i$ denote either $\bZ_i\widetilde X_{i,\perp}$ or $\bZ_i\widetilde\epsilon_{i,\perp}$. By \eqref{eqn: bY = bX beta + bZ bgamma + beps} and \eqref{eqn: tilde(X)perp and tilde(epsilon)perp}, $\bU_i$ is a function of $(Y_i,X_i,\bZ_i)$ with deterministic coefficients. Thus for $i<j$, $\alpha_{\p}(\sigma(\bU_i),\sigma(\bU_j))\leq\alpha(j-i)$. Write $U_{ik}$ for the $k$th coordinate of $\bU_i$, $1\leq k\leq d$. By H\"older's inequality and \eqref{eqn: alpha mixing conditional expectation bound} with $(p,r)=(4/3,4)$,
\begin{align}
|\cov(U_{ik},U_{jk})|
&\leq \|U_{ik}\|_{L_4}\,\|\e(U_{jk}\mid\bU_i)-\e U_{jk}\|_{L_{4/3}}\nonumber\\
&\leq C\|U_{ik}\|_{L_4}\|U_{jk}\|_{L_4}\,\alpha(j-i)^{1/2}
\leq C(j-i)^{-a/2},
\label{eqn: HAC observed score covariance decay}
\end{align}
where \eqref{eqn: HAC alpha mixing} bounds the unconditional coefficient $\alpha(j-i)$ and assumption~\ref{cond: HAC observed data mixing} of Theorem~\ref{Thm: AN of tHAC} bounds $\|U_{ik}\|_{L_4}$ uniformly in $i,n$. Since $\var(U_{ik})\leq\|U_{ik}\|_{L_4}^2$, \eqref{eqn: HAC observed score covariance decay} gives, uniformly in $i,n$,
\[
\sum_j|\cov(U_{ik},U_{jk})|
\leq C\left(1+2\sum_{t=1}^{\infty}t^{-a/2}\right)<\infty.
\]
Summing the covariance bound over the $d$ coordinates and using \eqref{eqn: population OLS first-order conditions} gives
\begin{equation}
\begin{aligned}
\e\|\bZ\mt\bA/n\|_2^2
&=n^{-2}\sum_{i,j}\tr\{\cov(\bZ_iA_i,\bZ_jA_j)\}\leq C/n,\\
\e\|\bZ\mt\bB/n\|_2^2
&=n^{-2}\sum_{i,j}\tr\{\cov(\bZ_iB_i,\bZ_jB_j)\}\leq C/n .
\end{aligned}
\label{eqn: HAC pooled projection score second moment}
\end{equation}
Applying Markov's inequality to \eqref{eqn: HAC pooled projection score second moment} and using \eqref{eqn: cluster regressor projection identity} and \eqref{eqn: cluster projection error identities} gives
\begin{equation}
\max\{\|\widehat{\boldsymbol{\eta}}-\boldsymbol{\eta}\|_2,\|\widehat{\bzeta}-\bzeta\|_2\}
\leq\|(\bZ\mt\bZ/n)^{-1}\|_{\mathrm{op}}\!
    \max\{\|\bZ\mt\bA/n\|_2,\|\bZ\mt\bB/n\|_2\}
=O_{\mathbb P}(n^{-1/2}).
\label{eqn: HAC projection error rates}
\end{equation}
The last step in \eqref{eqn: HAC projection error rates} uses Condition~\ref{cond: approximation general}\ref{cond: approximation Gram bound}.
}
Equation~\eqref{eqn: HAC projection error rates} gives
\begin{equation}
\sqrt n\,\|\widehat{\boldsymbol{\eta}}-\boldsymbol{\eta}\|_2\,\|\widehat{\bzeta}-\bzeta\|_2=O_{\mathbb P}(n^{-1/2}).
\label{eqn: HAC projection product rate}
\end{equation}
Using $\kappa_n=O_n(L_n)$ and $S_n=O_{\mathbb P}(\sqrt n)$ from \eqref{eqn: HAC conditional score variance} also gives
\begin{equation}
\sqrt{\kappa_n}m_n\max\{\|\widehat{\boldsymbol{\eta}}-\boldsymbol{\eta}\|_2,\|\widehat{\bzeta}-\bzeta\|_2,|S_n|/n\}
=O_{\mathbb P}(m_n\sqrt{L_n/n})=\convPzero .
\label{eqn: HAC weighted projection error rates}
\end{equation}
The last rate in \eqref{eqn: HAC weighted projection error rates} follows from assumption~\ref{cond: approximation hact} of Theorem~\ref{Thm: AN of tHAC}. {
Assumption~\ref{cond: hac weight} of Theorem~\ref{Thm: AN of tHAC} and \eqref{eqn: HAC quadratic form lower bound} give
\begin{equation}
\max_i\bW_{ii}=K_{L_n}(0)\leq C,\qquad
\p(Q_n\geq c_0n/2)=1-o(1).
\label{eqn: HAC diagonal and denominator regularity}
\end{equation}
Equation~\eqref{eqn: HAC diagonal and denominator regularity} verifies Condition~\ref{cond: joint approximation rate}\ref{cond: variance diagonal bound} and \ref{cond: approximation denominator bound}.
}

\subsubsection{Proof of Lemma~\ref{lemma: HAC fourth cumulant sum}}
\label{subsubsec: HAC fourth cumulant proof}
{
The definition of $\Gamma_{ijkl}^\star$ is invariant under permutations of $i,j,k,l$. Write these indices in nondecreasing order as $t_1\leq t_2\leq t_3\leq t_4$, and set
\[
s=\max\{t_2-t_1,\ t_3-t_2,\ t_4-t_3\}.
\]
For $s>0$, choose any $r\in\{1,2,3\}$ with $t_{r+1}-t_r=s$. Split $(t_1,\ldots,t_r)$ from $(t_{r+1},\ldots,t_4)$. For $r=1,2$, take $(i,j,k,l)=(t_1,t_2,t_3,t_4)$. For $r=3$, take $(i,j,k,l)=(t_4,t_3,t_2,t_1)$. If $r=1$ or $r=3$, then $\min\{|i-j|,|i-k|,|i-l|\}=s$. Since $\e_{\bb}A_i^\star=0$,
\begin{equation}
\Gamma_{ijkl}^\star
=\cov_{\bb}(A_i^\star,A_j^\star A_k^\star A_l^\star)
 -\Sigma_{ij}^\star\Sigma_{kl}^\star
 -\Sigma_{ik}^\star\Sigma_{jl}^\star
 -\Sigma_{il}^\star\Sigma_{jk}^\star.
\label{eqn: HAC singleton gap decomposition}
\end{equation}
If $r=2$, then $\min_{u\in\{i,j\},\,v\in\{k,l\}}|u-v|=k-j=s$. By \eqref{eqn: HAC truncated product covariance decomposition},
\begin{equation}
\Gamma_{ijkl}^\star
 =\cov_{\bb}(A_i^\star A_j^\star,A_k^\star A_l^\star)
        -\Sigma_{ik}^\star\Sigma_{jl}^\star
        -\Sigma_{il}^\star\Sigma_{jk}^\star.
\label{eqn: HAC cumulant gap decomposition}
\end{equation}
For $s>0$, let $U$ and $V$ be functions of the coordinates in the two respective blocks, with $|U|\leq u$ and $|V|\leq v$. The blocks are separated by $s$, so \eqref{eqn: conditional lag mixing coefficient} gives $\alpha_{\p_{\bb}}(\sigma(U),\sigma(V))\leq\alpha_{\bb}(s)$. Applying \eqref{eqn: alpha mixing conditional expectation bound} in Proposition~\ref{prop: Lemma 2.1 in Mcleish1975maximal} with $(p,r)=(1,\infty)$ gives
\begin{equation}
\begin{aligned}
|\cov_{\bb}(U,V)|
&=\bigl|\e_{\bb}\{U[\e_{\bb}(V\mid U)-\e_{\bb}V]\}\bigr|\\
&\leq u\,\e_{\bb}\bigl|\e_{\bb}(V\mid U)-\e_{\bb}V\bigr|
 \leq 6uv\,\alpha_{\bb}(s).
\end{aligned}
\label{eqn: HAC separated block covariance}
\end{equation}
By \eqref{eqn: HAC truncated centering and support}, $|A_h^\star|\leq 2M_n$ for every $h$. In \eqref{eqn: HAC singleton gap decomposition}, take $U=A_i^\star$ and $V=A_j^\star A_k^\star A_l^\star$. Then
\[
|U|\leq 2M_n,\qquad
|V|=|A_j^\star|\,|A_k^\star|\,|A_l^\star|\leq(2M_n)^3.
\]
Applying \eqref{eqn: HAC separated block covariance} gives
\[
\bigl|\cov_{\bb}(A_i^\star,A_j^\star A_k^\star A_l^\star)\bigr|
\leq 6(2M_n)(2M_n)^3\alpha_{\bb}(s)
=6(2M_n)^4\alpha_{\bb}(s).
\]
In \eqref{eqn: HAC cumulant gap decomposition}, take $U=A_i^\star A_j^\star$ and $V=A_k^\star A_l^\star$. Then
\[
|U|=|A_i^\star|\,|A_j^\star|\leq(2M_n)^2,\qquad
|V|=|A_k^\star|\,|A_l^\star|\leq(2M_n)^2.
\]
Applying \eqref{eqn: HAC separated block covariance} gives
\[
\bigl|\cov_{\bb}(A_i^\star A_j^\star,A_k^\star A_l^\star)\bigr|
\leq 6(2M_n)^2(2M_n)^2\alpha_{\bb}(s)
=6(2M_n)^4\alpha_{\bb}(s).
\]

For any $h,m$, \eqref{eqn: HAC truncated centering and support} gives $\e_{\bb}A_h^\star=\e_{\bb}A_m^\star=0$. Hence
\[
\begin{aligned}
|\Sigma_{hm}^\star|
&=\bigl|\e_{\bb}(A_h^\star A_m^\star)
         -\e_{\bb}(A_h^\star)\e_{\bb}(A_m^\star)\bigr|
 =\bigl|\e_{\bb}(A_h^\star A_m^\star)\bigr|\\
&\leq \e_{\bb}(|A_h^\star|\,|A_m^\star|)
 \leq (2M_n)^2.
\end{aligned}
\]
For $h,m\in\{t_1,t_2,t_3,t_4\}$, the indices lie in different blocks precisely when
\[
h\leq t_r<t_{r+1}\leq m
\qquad\text{or}\qquad
m\leq t_r<t_{r+1}\leq h.
\]
In either case, $|h-m|=\max\{h,m\}-\min\{h,m\}\geq t_{r+1}-t_r=s>0$.
Applying \eqref{eqn: HAC separated block covariance} with $U=A_h^\star$, $V=A_m^\star$, and $u=v=2M_n$ gives
\[
|\Sigma_{hm}^\star|
=|\cov_{\bb}(U,V)|
\leq 6(2M_n)(2M_n)\alpha_{\bb}(s).
\]
For $r=1$ or $r=3$, the two blocks are $\{i\}$ and $\{j,k,l\}$, with $\min\{|i-j|,|i-k|,|i-l|\}=s$. Thus
\[
\max\{|\Sigma_{ij}^\star|,|\Sigma_{ik}^\star|,|\Sigma_{il}^\star|\}
\leq 6(2M_n)^2\alpha_{\bb}(s),\qquad
\max\{|\Sigma_{kl}^\star|,|\Sigma_{jl}^\star|,|\Sigma_{jk}^\star|\}
\leq (2M_n)^2.
\]
Applying these bounds to the three products in \eqref{eqn: HAC singleton gap decomposition} gives
\[
\begin{aligned}
&|\Sigma_{ij}^\star\Sigma_{kl}^\star|
 +|\Sigma_{ik}^\star\Sigma_{jl}^\star|
 +|\Sigma_{il}^\star\Sigma_{jk}^\star|\\
&\quad\leq 6(2M_n)^2\alpha_{\bb}(s)
 \bigl(|\Sigma_{kl}^\star|+|\Sigma_{jl}^\star|+|\Sigma_{jk}^\star|\bigr)
 \leq 18(2M_n)^4\alpha_{\bb}(s).
\end{aligned}
\]
For $r=2$, both factors in each remaining product cross the gap. Applying \eqref{eqn: HAC separated block covariance} to the factor containing $i$ gives
\[
|\Sigma_{ik}^\star\Sigma_{jl}^\star|
+|\Sigma_{il}^\star\Sigma_{jk}^\star|
\leq 2\cdot 6(2M_n)^2\alpha_{\bb}(s)\,(2M_n)^2.
\]
Thus \eqref{eqn: HAC singleton gap decomposition}, \eqref{eqn: HAC cumulant gap decomposition}, and assumption~\ref{cond: (A, B) mixing and moments} of Theorem~\ref{Thm: AN of tHAC} give, for $s\geq1$,
\[
|\Gamma_{ijkl}^\star|\leq 24(2M_n)^4\alpha_{\bb}(s)
\leq C M_n^4 s^{-a}\leq C 2^a M_n^4(1+s)^{-a}.
\]
If $s=0$, then $i=j=k=l$. The definition of the fourth cumulant gives
\[
|\Gamma_{iiii}^\star|
=\bigl|\e_{\bb}\{(A_i^\star)^4\}-3(\Sigma_{ii}^\star)^2\bigr|
\leq (2M_n)^4+3(2M_n)^4.
\]

To count the quadruples, set $d_h=t_{h+1}-t_h$ for $h=1,2,3$. The $d_h$ are nonnegative integers and $s=\max\{d_1,d_2,d_3\}$. For $s\geq1$, the gap triples with maximum exactly $s$ form the set
\[
\{(d_1,d_2,d_3)\in\{0,\ldots,s\}^3:\max\{d_1,d_2,d_3\}=s\}
=\{0,\ldots,s\}^3\setminus\{0,\ldots,s-1\}^3.
\]
Each of the three coordinates has $s+1$ choices in the first cube and $s$ choices in the excluded cube. Thus the number of such triples is
\[
\underbrace{(s+1)(s+1)(s+1)}_{\max_h d_h\leq s}
-\underbrace{s\cdot s\cdot s}_{\max_h d_h<s}
=(s+1)^3-s^3.
\]
For $s=0$, the only triple is $(0,0,0)$, and the formula gives $1^3-0^3=1$. Given $t_1$ and the gaps, the sorted indices are
\[
(t_1,t_2,t_3,t_4)=(t_1,\ t_1+d_1,\ t_1+d_1+d_2,\ t_1+d_1+d_2+d_3).
\]
There are at most $n$ choices for $t_1$ and at most $4!$ permutations, including when indices coincide. Hence the number of quadruples with largest gap $s$ is at most
\[
4!\,n\{(s+1)^3-s^3\}=24n(3s^2+3s+1)\leq 72n(1+s)^2.
\]
Summing over $s$ gives the first inequality in \eqref{eqn: HAC fourth cumulant sum}. For the second, $2<a<3$ gives
\[
\sum_{s=0}^{n-1}(1+s)^{2-a}
\leq 1+\int_1^n x^{2-a}\,dx
=1+\frac{n^{3-a}-1}{3-a}
\leq Cn^{3-a}. \tag*{\qedsymbol}
\]
}

\subsection{Proof of Theorem \ref{Thm: two-way cluster dual validity}}
\label{subsec: proof of two-way cluster dual validity}

Let
\[
N_i=\{j:g_j=g_i\text{ or }h_j=h_i\}
\qquad\text{and}\qquad
r_{ij}=\mathbb I(j\in N_i).
\]
By \eqref{eqn: two-way cluster weights} and \eqref{eqn: two-way cluster neighborhood size}, each $N_i$ and each row support of $\bW$ have at most $D_n$ elements. Assumption~\ref{cond: local neighborhood rates} of Theorem~\ref{Thm: two-way cluster dual validity} imposes \eqref{eqn: local dependence approximation rates} for this $D_n$.

\subsubsection{Verification of Condition \ref{cond: conditional score CLT}}
\label{subsubsec: two-way conditional CLT}

By assumption~\ref{cond: two-way conditional independence} of Theorem~\ref{Thm: two-way cluster dual validity}, $\Sigma_{ij}=0$ for $j\notin N_i$. On $\mathcal E_n$, Lemma~\ref{lemma: conditional moment and norm event} gives
\begin{equation}
\max_k\e(A_k^4\mid\bB)\leq C.
\label{eqn: two-way conditional fourth moment bound}
\end{equation}
For $j\in N_i$, the Cauchy--Schwarz inequality gives
\begin{equation}
\begin{aligned}
|\Sigma_{ij}|
&=|\cov(A_i,A_j\mid\bB)|
\leq \{\var(A_i\mid\bB)\var(A_j\mid\bB)\}^{1/2}\\
&\leq \{\e(A_i^2\mid\bB)\e(A_j^2\mid\bB)\}^{1/2}\\
&\leq \{\e(A_i^4\mid\bB)\e(A_j^4\mid\bB)\}^{1/4}
\leq C^{1/2}.
\end{aligned}
\label{eqn: two-way conditional covariance fourth moment bound}
\end{equation}
Combining \eqref{eqn: two-way conditional covariance fourth moment bound} with $\Sigma_{ij}=0$ for $j\notin N_i$ gives
\[
|\Sigma_{ij}|\leq C^{1/2}r_{ij}
\qquad\text{and}\qquad
\max_i\sum_j r_{ij}=\max_i|N_i|\leq D_n.
\]
{
By symmetry and $2|B_iB_j|\leq B_i^2+B_j^2$,
\begin{equation}
V_n=\bB\mt\bSigma\bB
\leq C\sum_{i,j}|B_iB_j|r_{ij}
\leq C\sum_i B_i^2\sum_j r_{ij}\leq C D_n\|\bB\|_2^2.
\label{eqn: local score conditional variance}
\end{equation}
The bound from Chebyshev's inequality in \eqref{eqn: cluster score rate by Chebyshev}, using \eqref{eqn: local score conditional variance} with $D_n$ in place of $L_n$, gives
\begin{equation}
S_n=O_{\mathbb P}(\sqrt{nD_n}).
\label{eqn: local score magnitude}
\end{equation}
}
We bound two quadratic sums using the same estimate. Let $P_{ij}$ be $A_iA_j$ or $(A_i-\mu_i)(A_j-\mu_j)$, where $\mu_i=\e(A_i\mid\bB)$, and let $a_{ij}$ be $\bB$-measurable with at most $D_n$ nonzero entries per row and column. The H\"{o}lder's inequality gives $\e(P_{ij}^2\mid\bB)\leq C$.

If $k,l\notin N_i\cup N_j$, assumption~\ref{cond: two-way conditional independence} of Theorem~\ref{Thm: two-way cluster dual validity} gives
\begin{equation}
\cov(P_{ij},P_{kl}\mid\bB)=0.
\label{eqn: two way separated product covariance}
\end{equation}
Otherwise the Cauchy--Schwarz inequality gives
\begin{equation}
|\cov(P_{ij},P_{kl}\mid\bB)|
\leq\{\e(P_{ij}^2\mid\bB)\e(P_{kl}^2\mid\bB)\}^{1/2}\leq C.
\label{eqn: local nearby product covariance}
\end{equation}
In this case at least one of $r_{ik},r_{il},r_{jk},r_{jl}$ equals one. Thus \eqref{eqn: two way separated product covariance} and \eqref{eqn: local nearby product covariance} give
\begin{equation}
|\cov(P_{ij},P_{kl}\mid\bB)|
\leq C(r_{ik}+r_{il}+r_{jk}+r_{jl}).
\label{eqn: local pair product covariance bound}
\end{equation}
Since $(a_{kl})$ has at most $D_n$ nonzero entries per row and column, \eqref{eqn: local pair product covariance bound} gives
\begin{equation}
\sum_{(k,l):a_{kl}\ne0}|\cov(P_{ij},P_{kl}\mid\bB)|
\leq4CD_n\max_i\sum_j r_{ij}\leq CD_n^2.
\label{eqn: local truncated product covariance sum}
\end{equation}
Summing over the at most $nD_n$ nonzero coefficients gives
\begin{equation}
\var\!\left(\sum_{i,j}a_{ij}P_{ij}\,\middle|\,\bB\right)
\leq C(nD_n)D_n^2\max_{i,j}|a_{ij}|^2 .
\label{eqn: local truncated product variance}
\end{equation}
By the Cauchy--Schwarz inequality and \eqref{eqn: local truncated product variance},
\begin{equation}
\e\left(\left|\sum_{i,j}a_{ij}\{P_{ij}-\e(P_{ij}\mid\bB)\}\right|\,\middle|\,\bB\right)
\leq C\sqrt{nD_n^3}\max_{i,j}|a_{ij}|.
\label{eqn: local product concentration bound}
\end{equation}

Set
\begin{equation}
\xi_i=\frac{B_i(A_i-\mu_i)}{\sqrt{V_n}},\quad
T_n=\sum_i\xi_i=\frac{S_n}{\sqrt{V_n}},\quad
U_i=\sum_{j\in N_i}\xi_j,\quad
G_n=\sum_i\xi_i U_i.
\label{eqn: local standardized score and neighborhood sums}
\end{equation}
Since $\e(T_n^2\mid\bB)=1$ and $\Sigma_{ij}=0$ for $j\notin N_i$,
\begin{equation}
1-\e(G_n\mid\bB)=V_n^{-1}\sum_i\sum_{j\notin N_i}B_iB_j\Sigma_{ij}=0.
\label{eqn: local CLT omitted covariance sum}
\end{equation}
Applying \eqref{eqn: local product concentration bound} with $a_{ij}=B_iB_j\mathbb I(j\in N_i)/V_n$ gives
\begin{equation}
\e(|G_n-\e(G_n\mid\bB)|\mid\bB)
\leq C\sqrt{nD_n^3}\|\bB\|_\infty^2/V_n=o(1).
\label{eqn: local CLT conditional concentration}
\end{equation}
The rate in \eqref{eqn: local CLT conditional concentration} uses \eqref{eqn: local dependence approximation rates} in Theorem~\ref{Thm: two-way cluster dual validity}.

Let
\begin{equation}
\phi_n(t)=\e(e^{\sqrt{-1}tT_n}\mid\bB),\qquad
F_n(t)=\sqrt{-1}\sum_i\e\{\xi_i e^{\sqrt{-1}t(T_n-U_i)}\mid\bB\}.
\label{eqn: local characteristic function and distant term}
\end{equation}
Since $T_n-U_i$ is a function of $(A_j)_{j\notin N_i}$ given $\bB$, assumption~\ref{cond: two-way conditional independence} of Theorem~\ref{Thm: two-way cluster dual validity} and $\e(\xi_i\mid\bB)=0$ give $F_n(t)=0$.

Since $\e(|T_n|\mid\bB)\leq1$, differentiating under the conditional expectation and substituting $T_n=\sum_i\xi_i$ gives
\begin{equation}
\begin{aligned}
\phi_n'(t)-F_n(t)
&=\sqrt{-1}\sum_i\e\!\left[\xi_i
  \left(e^{\sqrt{-1}tT_n}-e^{\sqrt{-1}t(T_n-U_i)}\right)\,\middle|\,\bB\right]\\
&=\sqrt{-1}\sum_i\e\!\left[\xi_i e^{\sqrt{-1}tT_n}
  \left(1-e^{-\sqrt{-1}tU_i}\right)\,\middle|\,\bB\right].
\end{aligned}
\label{eqn: local characteristic function difference}
\end{equation}
For real $x$, Taylor's formula with integral remainder gives
\begin{equation}
1-e^{-\sqrt{-1}x}=\sqrt{-1}x+R(x),\quad
R(x)=x^2\int_0^1(1-s)e^{-\sqrt{-1}sx}\,ds,\quad
|R(x)|\leq x^2/2.
\label{eqn: exponential Taylor remainder}
\end{equation}
Apply \eqref{eqn: exponential Taylor remainder} at $x=tU_i$ in \eqref{eqn: local characteristic function difference}. Since $(\sqrt{-1})^2=-1$ and $G_n=\sum_i\xi_iU_i$,
\begin{equation}
\begin{aligned}
\phi_n'(t)-F_n(t)
&=-t\sum_i\e\!\left(\xi_iU_i e^{\sqrt{-1}tT_n}\mid\bB\right)
  +\underbrace{\sqrt{-1}\sum_i\e\!\left(\xi_i e^{\sqrt{-1}tT_n}R(tU_i)\mid\bB\right)}_{r_n(t)}\\
&=-t\,\e(G_n e^{\sqrt{-1}tT_n}\mid\bB)+r_n(t).
\end{aligned}
\label{eqn: local characteristic function expansion}
\end{equation}
By \eqref{eqn: exponential Taylor remainder}, $|e^{\sqrt{-1}tT_n}|=1$, and $U_i=\sum_{j\in N_i}\xi_j$, the remainder in \eqref{eqn: local characteristic function expansion} satisfies
\begin{equation}
\begin{aligned}
|r_n(t)|&\leq \frac{t^2}{2}\sum_i\e(|\xi_i|U_i^2\mid\bB)\\
&\leq \frac{t^2}{2}\sum_i\sum_{j,k\in N_i}\e(|\xi_i\xi_j\xi_k|\mid\bB)
\leq C t^2 nD_n^2\|\bB\|_\infty^3/V_n^{3/2}.
\end{aligned}
\label{eqn: local CLT remainder}
\end{equation}
The last inequality in \eqref{eqn: local CLT remainder} uses H\"{o}lder's inequality, the bound \eqref{eqn: two-way conditional fourth moment bound} on $\mathcal E_n$, and $|N_i|\leq D_n$.
{
For fixed $t_0>0$, \eqref{eqn: local characteristic function expansion} gives
\begin{equation}
\sup_{|t|\leq t_0}|\phi_n'(t)+t\phi_n(t)|
\leq \sup_t|F_n(t)|+t_0\e(|G_n-1|\mid\bB)+\sup_{|t|\leq t_0}|r_n(t)|.
\label{eqn: local characteristic function error decomposition}
\end{equation}
Using $F_n(t)=0$, \eqref{eqn: local CLT omitted covariance sum}, \eqref{eqn: local CLT conditional concentration}, and \eqref{eqn: local CLT remainder}, we obtain
\begin{equation}
\sup_{|t|\leq t_0}|\phi_n'(t)+t\phi_n(t)|\leq o(1)+C_{t_0}\frac{D_n^{3/2}m_n^2+D_n^2m_n^3}{\sqrt n}=o(1)
\label{eqn: local characteristic function differential bound}
\end{equation}
by \eqref{eqn: local dependence approximation rates} in Theorem~\ref{Thm: two-way cluster dual validity}. By the product rule,
\begin{equation}
\frac{d}{ds}\{e^{s^2/2}\phi_n(s)\}
=e^{s^2/2}\{\phi_n'(s)+s\phi_n(s)\}.
\label{eqn: local characteristic integrating factor derivative}
\end{equation}
Since $\phi_n(0)=1$, integrating \eqref{eqn: local characteristic integrating factor derivative} from $0$ to $t$ gives
\begin{equation}
\begin{aligned}
e^{t^2/2}\phi_n(t)-1
&=\int_0^t e^{s^2/2}\{\phi_n'(s)+s\phi_n(s)\}\,ds,\\
\phi_n(t)-e^{-t^2/2}
&=\int_0^t e^{(s^2-t^2)/2}\{\phi_n'(s)+s\phi_n(s)\}\,ds.
\end{aligned}
\label{eqn: local characteristic integral identity}
\end{equation}
For $s$ between $0$ and $t$, $|s|\leq |t|$, so $e^{(s^2-t^2)/2}\leq1$. Taking absolute values in \eqref{eqn: local characteristic integral identity} gives
\begin{equation}
|\phi_n(t)-e^{-t^2/2}|
\leq \int_{\min\{0,t\}}^{\max\{0,t\}}|\phi_n'(s)+s\phi_n(s)|\,ds
\leq |t|\sup_{|s|\leq |t|}|\phi_n'(s)+s\phi_n(s)|.
\label{eqn: local characteristic pointwise integral bound}
\end{equation}
Taking the supremum in \eqref{eqn: local characteristic pointwise integral bound} over $|t|\leq t_0$ and applying \eqref{eqn: local characteristic function differential bound} gives
}
\begin{equation}
\sup_{|t|\leq t_0}|\phi_n(t)-e^{-t^2/2}|
\leq t_0\sup_{|t|\leq t_0}|\phi_n'(t)+t\phi_n(t)|=\convPzero .
\label{eqn: local CLT characteristic convergence}
\end{equation}
{
By \eqref{eqn: local CLT characteristic convergence}, every subsequence has a further subsequence with almost sure conditional characteristic function convergence on each compact interval. L\'evy's theorem and continuity of $\Phi$ give uniform CDF convergence there. Thus
\begin{equation}
\sup_x|\p(T_n\leq x\mid\bB)-\Phi(x)|\xrightarrow{\mathbb P}0,
\label{eqn: local conditional normal approximation}
\end{equation}
and \eqref{eqn: local conditional normal approximation} gives Condition~\ref{cond: conditional score CLT}.
}

\subsubsection{Verification of Condition~\ref{cond: primitive variance comparison}}
\label{subsubsec: two-way variance comparison}

\begingroup
\setlength{\abovedisplayskip}{6pt plus 2pt minus 2pt}
\setlength{\belowdisplayskip}{6pt plus 2pt minus 2pt}
For $j\in N_i$, \eqref{eqn: two-way cluster weights} gives $\bW_{ij}=1$. For $j\notin N_i$, $g_j\ne g_i$ and $h_j\ne h_i$, so assumption~\ref{cond: two-way conditional independence} of Theorem~\ref{Thm: two-way cluster dual validity} gives $\Sigma_{ij}=\cov(A_i,A_j\mid\bB)=0$. Splitting the sum over these two sets gives
\begin{equation}
\begin{aligned}
\frac{1}{n}\sum_{i,j=1}^n |1-\bW_{ij}|\,|B_iB_j\Sigma_{ij}|
&=\frac{1}{n}\sum_{i=1}^n\sum_{j\in N_i}
  \underbrace{|1-\bW_{ij}|}_{0}\,|B_iB_j\Sigma_{ij}|\\
&\quad+\frac{1}{n}\sum_{i=1}^n\sum_{j\notin N_i}
  |1-\bW_{ij}|\,|B_iB_j|\,\underbrace{|\Sigma_{ij}|}_{0}
=0.
\end{aligned}
\label{eqn: two-way covariance matching sum}
\end{equation}
Equation~\eqref{eqn: two-way covariance matching sum} verifies Condition~\ref{cond: primitive variance comparison}\ref{cond: variance covariance matching}.

\noindent\textbf{Verifying Condition~\ref{cond: primitive variance comparison}\ref{cond: reference quadratic form concentration}}\enspace Apply \eqref{eqn: local product concentration bound} with $P_{ij}=A_iA_j$ and $a_{ij}=\bW_{ij}B_iB_j$ to obtain
\begin{equation}
n^{-1}\e(|Q_n-\e(Q_n\mid\bB)|\mid\bB)
\leq C D_n^{3/2}m_n^2/\sqrt n=o(1).
\label{eqn: local meat concentration}
\end{equation}
By \eqref{eqn: local meat concentration}, the Markov inequality gives
\begin{equation}
|Q_n-\e(Q_n\mid\bB)|=o_{\mathbb P}(n).
\label{eqn: two-way absolute conditional centering error}
\end{equation}
By \eqref{eqn: reference quadratic conditional mean bias} and \eqref{eqn: two-way covariance matching sum},
\begin{equation}
\begin{aligned}
\e(Q_n\mid\bB)-V_n
&=\underbrace{\sum_{i,j}(\bW_{ij}-1)B_iB_j\Sigma_{ij}}_{0}
  +(\boldsymbol\mu\odot\bB)\mt\bW(\boldsymbol\mu\odot\bB)\\
&=(\boldsymbol\mu\odot\bB)\mt\bW(\boldsymbol\mu\odot\bB).
\end{aligned}
\label{eqn: local meat conditional expectation}
\end{equation}
{
By \eqref{eqn: local meat conditional expectation} and \eqref{eqn: local negative mean contribution} in Theorem~\ref{Thm: two-way cluster dual validity},
\begin{equation}
(V_n-\e(Q_n\mid\bB))_+=o_{\mathbb P}(n).
\label{eqn: two-way conditional mean shortfall}
\end{equation}
Since $V_n\geq c_0n$ on $\mathcal E_n$, $\e(Q_n\mid\bB)\geq c_0n/2$ with probability $1-o(1)$. On this event, \eqref{eqn: two-way absolute conditional centering error} gives
\begin{equation}
\left|\frac{Q_n}{\e(Q_n\mid\bB)}-1\right|
\leq\frac{2|Q_n-\e(Q_n\mid\bB)|}{c_0n}=o_{\mathbb P}(1).
\label{eqn: local reference conditional mean concentration}
\end{equation}
This verifies Condition~\ref{cond: primitive variance comparison}\ref{cond: reference quadratic form concentration}.

\noindent\textbf{Verifying Condition~\ref{cond: primitive variance comparison}\ref{cond: relative mean quadratic negative part}}\enspace Equations~\eqref{eqn: local meat conditional expectation} and \eqref{eqn: two-way conditional mean shortfall} give
\[
\bigl[(\boldsymbol\mu\odot\bB)\mt\bW(\boldsymbol\mu\odot\bB)\bigr]_-
=(V_n-\e(Q_n\mid\bB))_+=o_{\mathbb P}(n).
\]\par
}

\endgroup
\noindent\textbf{Verifying Condition~\ref{cond: primitive variance comparison}\ref{cond: feasible residual product rate}}\enspace Let $\bU_i$ denote either $\bZ_i\widetilde X_{i,\perp}$ or $\bZ_i\widetilde\epsilon_{i,\perp}$. By \eqref{eqn: bY = bX beta + bZ bgamma + beps} and \eqref{eqn: tilde(X)perp and tilde(epsilon)perp}, $\bU_i$ is a function of $(Y_i,X_i,\bZ_i)$. Unconditional independence in assumption~\ref{cond: two-way conditional independence} of Theorem~\ref{Thm: two-way cluster dual validity} gives
\[
\cov(\bU_i,\bU_j)=\bzero\quad\text{for }j\notin N_i.
\]
By \eqref{eqn: cluster projection score moment}, $\e\|\bU_i\|_2^2\leq C$, so Cauchy--Schwarz gives
\[
\left|\tr\{\cov(\bU_i,\bU_j)\}\right|\leq C.
\]
Since $\sum_i\e\bU_i=\bzero$ by \eqref{eqn: population OLS first-order conditions} and $|N_i|\leq D_n$,
\begin{equation}
\e\left\|n^{-1}\sum_i\bU_i\right\|_2^2
=n^{-2}\sum_i\sum_{j\in N_i}\tr\{\cov(\bU_i,\bU_j)\}
\leq CD_n/n.
\label{eqn: two-way projection score second moment}
\end{equation}
By Markov's inequality in \eqref{eqn: two-way projection score second moment}, the OLS identities \eqref{eqn: hat(eta)} and \eqref{eqn: hat(zeta)}, and Condition~\ref{cond: approximation general}\ref{cond: approximation Gram bound},
\begin{equation}
\max\{\|\widehat{\boldsymbol{\eta}}-\boldsymbol{\eta}\|_2,\|\widehat{\bzeta}-\bzeta\|_2\}
\leq \|(\bZ\mt\bZ/n)^{-1}\|_{\mathrm{op}}
\max\{\|\bZ\mt\bA/n\|_2,\|\bZ\mt\bB/n\|_2\}
=O_{\mathbb P}(\sqrt{D_n/n}).
\label{eqn: two-way projection error rates}
\end{equation}
Recall $\kappa_n=\max\{1,\|\bW\|_{\mathrm{op}}\}$ as in \eqref{eqn: weight matrix operator norm}. By Proposition~\ref{prop: eigenvalue bound by row sums} and \eqref{eqn: two-way cluster neighborhood size},
\[
\|\bW\|_{\mathrm{op}}\leq\max_i\sum_j|\bW_{ij}|=D_n.
\]
Since $D_n\geq1$, $\kappa_n\leq D_n$.
{
Equations~\eqref{eqn: general score expansion}, \eqref{eqn: design and residual norm envelope rate}, and \eqref{eqn: two-way projection error rates} give
\begin{equation}
|\widehat S_n-S_n|\leq nR_n\|\widehat{\boldsymbol{\eta}}-\boldsymbol{\eta}\|_2
                    \|\widehat{\bzeta}-\bzeta\|_2=O_{\mathbb P}(D_n).
\label{eqn: local feasible score error}
\end{equation}
By \eqref{eqn: local score magnitude}, \eqref{eqn: local feasible score error}, and $D_n\leq n$,
\[
\frac{|\widehat S_n|}{n}
=O_{\mathbb P}\!\left(\sqrt{D_n/n}+D_n/n\right)
=O_{\mathbb P}\!\left(\sqrt{D_n/n}\right).
\]
Conditions~\ref{cond: approximation general}\ref{cond: approximation upper norms}--\ref{cond: approximation lower norms} bound $m_n$ away from zero, so \eqref{eqn: local dependence approximation rates} in Theorem~\ref{Thm: two-way cluster dual validity} gives $D_n/n=o(1)$.
Thus \eqref{eqn: two-way projection error rates} gives $\|\widehat{\boldsymbol{\eta}}-\boldsymbol{\eta}\|_2=\convPzero$. Applying \eqref{eqn: |Xperp dast epshat - Xperptilde dast epsperptilde| over rootn} in Lemma~\ref{lemma: |Xperp dast epshat - Xperptilde dast epsperptilde| over rootn} yields
\begin{equation}
\begin{aligned}
\frac{\kappa_n}{\sqrt n}
\|\bX_\perp\odot\widehat{\bepsilon}-\bA\odot\bB\|_2
&\leq O_{\mathbb P}(1) D_n m_n
\left(\|\widehat{\boldsymbol{\eta}}-\boldsymbol{\eta}\|_2
+\|\widehat{\bzeta}-\bzeta\|_2+|\widehat S_n|/n\right)\\
&=O_{\mathbb P}(m_nD_n^{3/2}/\sqrt n)=\convPzero.
\end{aligned}
\label{eqn: two-way weighted residual product bound}
\end{equation}
The last rate follows from assumption~\ref{cond: local neighborhood rates} in Theorem~\ref{Thm: two-way cluster dual validity}. This proves Condition~\ref{cond: primitive variance comparison}\ref{cond: feasible residual product rate}.
}

\subsubsection{Verification of Condition \ref{cond: joint approximation rate}}
\label{subsubsec: two-way approximation rates}

Since $m_n$ is bounded away from zero by Condition~\ref{cond: approximation general}\ref{cond: approximation upper norms}--\ref{cond: approximation lower norms}, \eqref{eqn: local dependence approximation rates} gives $D_n(1+m_n)/\sqrt n=o_n(1)$. Then,
\begin{equation}
\sqrt n\,\|\widehat{\boldsymbol{\eta}}-\boldsymbol{\eta}\|_2\,\|\widehat{\bzeta}-\bzeta\|_2=O_{\mathbb P}(D_n/\sqrt n)=\convPzero.
\label{eqn: local projection product rate}
\end{equation}
Combining \eqref{eqn: two-way projection error rates} with \eqref{eqn: local score magnitude} and $\kappa_n\leq D_n$ gives
\begin{equation}
\sqrt{\kappa_n}m_n\max\{\|\widehat{\boldsymbol{\eta}}-\boldsymbol{\eta}\|_2,\|\widehat{\bzeta}-\bzeta\|_2,|S_n|/n\}
=O_{\mathbb P}(D_nm_n/\sqrt n)=\convPzero .
\label{eqn: local weighted projection error rates}
\end{equation}
{
Equations \eqref{eqn: local projection product rate} and \eqref{eqn: local weighted projection error rates} give Condition~\ref{cond: joint approximation rate}\ref{cond: projection error product rate}--\ref{cond: operator norm alignment}. {By the bounds \eqref{eqn: two-way conditional mean shortfall} and \eqref{eqn: two-way absolute conditional centering error} on $(V_n-\e(Q_n\mid\bB))_+$ and $|Q_n-\e(Q_n\mid\bB)|$ in Section~\ref{subsubsec: two-way variance comparison},
\begin{equation}
(V_n-Q_n)_+
\leq (V_n-\e(Q_n\mid\bB))_+ + |Q_n-\e(Q_n\mid\bB)|
=o_{\mathbb P}(n).
\label{eqn: local reference variance shortfall}
\end{equation}
Since $\bW_{ii}=1$ and $V_n\geq c_0n$ on $\mathcal E_n$, \eqref{eqn: local reference variance shortfall} gives}
\begin{equation}
\max_i\bW_{ii}=1,\qquad \p(Q_n\geq c_0n/2)=1-o(1).
\label{eqn: local diagonal and denominator regularity}
\end{equation}
Equation~\eqref{eqn: local diagonal and denominator regularity} gives parts~\ref{cond: variance diagonal bound} and \ref{cond: approximation denominator bound}.
}

\subsection{Proof of Theorem \ref{Thm: spatial dual validity}}
\label{subsec: proof of spatial dual validity}

Let $N_i=\{j:d_{ij}\leq\rho_n\}$ and $r_{ij}=e^{-c_1d_{ij}/2}$. Assumption~\ref{cond: spatial neighborhood rates} of Theorem~\ref{Thm: spatial dual validity} imposes \eqref{eqn: local dependence approximation rates} for $D_n$ defined in \eqref{eqn: spatial neighborhood size}. By \eqref{eqn: spatial kernel weights} and \eqref{eqn: spatial neighborhood size},
\begin{equation}
\max_i|N_i|\leq D_n,\qquad
\max_i\#\{j:\bW_{ij}\ne0\}\leq D_n.
\label{eqn: spatial neighborhood and weight support}
\end{equation}
For the conditional bounds, fix $\bb$ satisfying assumption~\ref{cond: spatial alpha mixing} of Theorem~\ref{Thm: spatial dual validity}.

\subsubsection{Verification of Condition \ref{cond: conditional score CLT}}
\label{subsubsec: spatial conditional CLT}

{
On $\mathcal E_n$, Lemma~\ref{lemma: conditional moment and norm event} gives
\begin{equation}
\max_{1\leq i\leq n}\e(A_i^4\mid\bB)\leq C.
\label{eqn: spatial conditional fourth moment bound}
\end{equation}
By \eqref{eqn: alpha mixing conditional expectation bound} in Proposition~\ref{prop: Lemma 2.1 in Mcleish1975maximal} with $(p,r)=(4/3,4)$ and \eqref{eqn: spatial alpha mixing} in Theorem~\ref{Thm: spatial dual validity},
\begin{equation}
|\Sigma_{ij}|\leq C\bar\alpha_{\bb}(d_{ij})^{1/2}
               \leq Ce^{-c_1d_{ij}/2}\qquad(i\ne j).
\label{eqn: spatial coordinate covariance decay}
\end{equation}
By \eqref{eqn: spatial conditional fourth moment bound} and \eqref{eqn: spatial coordinate covariance decay}, we have
\[
|\Sigma_{ij}|\leq Cr_{ij}\quad\text{for all }i,j.
\]
Fix $i$ and $s\geq0$. Let $x_j\in\mathbb R^{d_0}$ be the location of observation $j$ and write $\mathcal B(x,r)=\{y:\|y-x\|_2<r\}$. By assumption~\ref{cond: spatial alpha mixing} of Theorem~\ref{Thm: spatial dual validity}, $d_{jk}=\|x_j-x_k\|_2\geq c_0$ for $j\ne k$. The balls $\mathcal B(x_j,c_0/2)$ are disjoint, since a point $y$ in two such balls would give
\[
c_0\leq d_{jk}\leq\|x_j-y\|_2+\|y-x_k\|_2<c_0/2+c_0/2=c_0.
\]
If $d_{ij}\leq s$ and $y\in\mathcal B(x_j,c_0/2)$, then
\[
\|y-x_i\|_2\leq\|y-x_j\|_2+d_{ij}<c_0/2+s.
\]
Thus $\bigcup_{j:\,d_{ij}\leq s}\mathcal B(x_j,c_0/2)\subseteq\mathcal B(x_i,s+c_0/2)$. Let $v_{d_0}$ be the volume of the unit ball in $\mathbb R^{d_0}$. Then,
\[
\begin{aligned}
\#\{j:d_{ij}\leq s\}\,v_{d_0}(c_0/2)^{d_0}
&=\operatorname{vol}\!\left(\bigcup_{j:\,d_{ij}\leq s}\mathcal B(x_j,c_0/2)\right)\\
&\leq\operatorname{vol}\bigl(\mathcal B(x_i,s+c_0/2)\bigr)
=v_{d_0}(s+c_0/2)^{d_0}.
\end{aligned}
\]
Dividing by $v_{d_0}(c_0/2)^{d_0}$ gives
\begin{equation}
\#\{j:d_{ij}\leq s\}
\leq \left(\frac{s+c_0/2}{c_0/2}\right)^{d_0}=(1+2s/c_0)^{d_0}.
\label{eqn: spatial volume bound}
\end{equation}
For each integer $k\geq0$, \eqref{eqn: spatial volume bound} with $s=k+1$ gives
\[
\#\{j:k\leq d_{ij}<k+1\}
\leq\#\{j:d_{ij}\leq k+1\}
\leq\{1+2(k+1)/c_0\}^{d_0}\leq C(k+2)^{d_0}.
\]
On $k\leq d_{ij}<k+1$, we have $1+d_{ij}\leq k+2$ and $e^{-c_1d_{ij}/4}\leq e^{-c_1k/4}$. Partitioning the sum by these intervals gives
\begin{equation}
\begin{aligned}
\max_i\sum_j(1+d_{ij})e^{-c_1d_{ij}/4}
&=\max_i\sum_{k=0}^{\infty}\sum_{j:\,k\leq d_{ij}<k+1}
  (1+d_{ij})e^{-c_1d_{ij}/4}\\
&\leq\max_i\sum_{k=0}^{\infty}(k+2)e^{-c_1k/4}\,
  \#\{j:k\leq d_{ij}<k+1\}\\
&\leq C\sum_{k=0}^{\infty}(k+2)^{d_0+1}e^{-c_1k/4}<\infty.
\end{aligned}
\label{eqn: spatial exponential row sum}
\end{equation}
Since $d_{ij}\geq0$ and $c_1>0$, we have $e^{-c_1d_{ij}/2}\leq e^{-c_1d_{ij}/4}$ and $1\leq 1+d_{ij}$. Hence \eqref{eqn: spatial exponential row sum} gives
\[
\begin{aligned}
\max_i\sum_j r_{ij}
&=\max_i\sum_j e^{-c_1d_{ij}/2}
\leq\max_i\sum_j e^{-c_1d_{ij}/4}\\
&\leq\max_i\sum_j(1+d_{ij})e^{-c_1d_{ij}/4}\leq C.
\end{aligned}
\]
Using the same argument as in \eqref{eqn: local score conditional variance},
\[
V_n\leq C\|\bB\|_2^2.
\]
Then, Chebyshev's inequality and \eqref{eqn: conditional score variance lower bound} in Lemma~\ref{lemma: conditional moment and norm event} give
\[
S_n=O_{\mathbb P}(\sqrt n).
\]

Let $P_{ij}$ be $A_iA_j$ or $(A_i-\mu_i)(A_j-\mu_j)$, where $\mu_i=\e(A_i\mid\bB)$, and let $a_{ij}$ be $\bB$-measurable with at most $D_n$ nonzero entries per row and column. The H\"{o}lder's inequality gives $\e(P_{ij}^2\mid\bB)\leq C$. Define
\begin{equation}
P_{ij}^\star=P_{ij}\mathbb I(\max\{|A_i|,|A_j|\}\leq n^{1/4}),\qquad
\widetilde r_{ij}=r_{ij}+\mathbb I(j\in N_i).
\label{eqn: spatial truncated product and covariance weights}
\end{equation}
The Markov inequality gives
\begin{equation}
\p(\max\{|A_i|,|A_j|\}>n^{1/4}\mid\bB)
 \leq n^{-1}\e(|A_i|^4+|A_j|^4\mid\bB)\leq C/n.
\label{eqn: spatial product tail probability}
\end{equation}
By \eqref{eqn: spatial product tail probability} and the Cauchy--Schwarz inequality,
\begin{equation}
\e(|P_{ij}-P_{ij}^\star|\mid\bB)
 \leq \{\e(P_{ij}^2\mid\bB)\}^{1/2}(C/n)^{1/2}\leq C/\sqrt n.
\label{eqn: spatial product truncation error}
\end{equation}
When $P_{ij}^\star\ne0$, $|A_i|,|A_j|\leq n^{1/4}$. Since $|\mu_i|\leq\{\e(|A_i|^4\mid\bB)\}^{1/4}$,
\begin{equation}
|P_{ij}^\star|\leq(n^{1/4}+\max_i|\mu_i|)^2\leq C\sqrt n .
\label{eqn: spatial product truncation bounds}
\end{equation}

Write $\rho=d(\{i,j\},\{k,l\})$. For $\rho\leq\rho_n$, the Cauchy--Schwarz inequality and $|P_{ij}^\star|\leq|P_{ij}|$ give
\begin{equation}
|\cov(P_{ij}^\star,P_{kl}^\star\mid\bB)|\leq C,
\label{eqn: spatial nearby pair product covariance}
\end{equation}
and at least one of $\widetilde r_{ik},\widetilde r_{il},\widetilde r_{jk},\widetilde r_{jl}$ is at least one.
For $\rho>\rho_n$, apply \eqref{eqn: alpha mixing conditional expectation bound} in Proposition~\ref{prop: Lemma 2.1 in Mcleish1975maximal} with $(p,r)=(1,\infty)$. By \eqref{eqn: spatial product truncation bounds}, \eqref{eqn: spatial alpha mixing} in Theorem~\ref{Thm: spatial dual validity}, and $ne^{-c_1\rho/2}\leq1$,
\begin{equation}
|\cov(P_{ij}^\star,P_{kl}^\star\mid\bB)|
\leq Cn\bar\alpha_{\bb}(\rho)\leq Ce^{-c_1\rho/2}.
\label{eqn: local pair product covariance cases}
\end{equation}
Since $e^{-c_1\rho/2}=\max\{r_{ik},r_{il},r_{jk},r_{jl}\}$, \eqref{eqn: spatial nearby pair product covariance} and \eqref{eqn: local pair product covariance cases} give
\begin{equation}
|\cov(P_{ij}^\star,P_{kl}^\star\mid\bB)|
\leq C(\widetilde r_{ik}+\widetilde r_{il}+\widetilde r_{jk}+\widetilde r_{jl}).
\label{eqn: spatial truncated pair covariance}
\end{equation}
Equations~\eqref{eqn: spatial exponential row sum}, \eqref{eqn: spatial neighborhood and weight support}, and \eqref{eqn: spatial truncated product and covariance weights} give $\max_i\sum_j\widetilde r_{ij}\leq CD_n$. Applying the counting argument in \eqref{eqn: local truncated product covariance sum}--\eqref{eqn: local truncated product variance} to \eqref{eqn: spatial truncated pair covariance} gives
\begin{equation}
\var\!\left(\sum_{i,j}a_{ij}P_{ij}^\star\,\middle|\,\bB\right)
\leq CnD_n^3\max_{i,j}|a_{ij}|^2.
\label{eqn: spatial truncated product variance}
\end{equation}
For the centered sum of $P_{ij}-P_{ij}^\star$, the triangle inequality gives a conditional absolute first moment of at most $2\sum_{i,j}|a_{ij}|\e(|P_{ij}-P_{ij}^\star|\mid\bB)$. Adding this to the square root of \eqref{eqn: spatial truncated product variance} and using \eqref{eqn: spatial product truncation error} gives
\begin{equation}
\begin{aligned}
\e\left(\left|\sum_{i,j}a_{ij}\{P_{ij}-\e(P_{ij}\mid\bB)\}\right|\,\middle|\,\bB\right)
&\leq C\left(\sqrt{nD_n^3}+nD_n/\sqrt n\right)\max_{i,j}|a_{ij}|\\
&\leq C'\sqrt{nD_n^3}\max_{i,j}|a_{ij}|.
\end{aligned}
\label{eqn: spatial product concentration bound}
\end{equation}

Define $\xi_i,T_n,U_i,G_n$ by \eqref{eqn: local standardized score and neighborhood sums} and $\phi_n,F_n$ by \eqref{eqn: local characteristic function and distant term} in Section~\ref{subsubsec: two-way conditional CLT}, using the spatial neighborhoods $N_i$. Since $\e(T_n^2\mid\bB)=1$, symmetry and \eqref{eqn: spatial coordinate covariance decay} give
\begin{equation}
\begin{aligned}
|1-\e(G_n\mid\bB)|
&=\left|V_n^{-1}\sum_i\sum_{j\notin N_i} B_iB_j\Sigma_{ij}\right|\\
&\leq C\frac{\|\bB\|_2^2}{V_n}\max_i\sum_{j\notin N_i}r_{ij}
\leq Ce^{-c_1\rho_n/4}=o(1).
\end{aligned}
\label{eqn: local CLT conditional mean error}
\end{equation}
The last inequality uses \eqref{eqn: conditional score variance lower bound} in Lemma~\ref{lemma: conditional moment and norm event} and \eqref{eqn: spatial exponential row sum}. Applying \eqref{eqn: spatial product concentration bound} with $a_{ij}=B_iB_j\mathbb I(j\in N_i)/V_n$ gives the bound in \eqref{eqn: local CLT conditional concentration}, which is $o(1)$ by assumption~\ref{cond: spatial neighborhood rates} of Theorem~\ref{Thm: spatial dual validity}.

When $N_i$ contains every index, $T_n-U_i=0$ and $\e(\xi_i\mid\bB)=0$. Otherwise, $\e(\xi_i\mid\bB)=0$ gives
\begin{equation}
\begin{aligned}
&\e\{\xi_i e^{\mathrm{i}t(T_n-U_i)}\mid\bB\}\\
&\quad=\e\!\left[\xi_i\{\e(e^{\mathrm{i}t(T_n-U_i)}\mid\bB,A_i)
                        -\e(e^{\mathrm{i}t(T_n-U_i)}\mid\bB)\}\,\middle|\,\bB\right].
\end{aligned}
\label{eqn: spatial separated term centering}
\end{equation}
Under $\p_{\bb}$, $T_n-U_i=\sum_{j\notin N_i}\xi_j$ is measurable with respect to $\mathcal G_{N_i^c}$. If $N_i^c\ne\varnothing$, then
\[
d(\{i\},N_i^c)=\min_{j\notin N_i}d_{ij}>\rho_n,\quad
\alpha_{\p_{\bb}}(\sigma(A_i),\mathcal G_{N_i^c})\leq\bar\alpha_{\bb}(\rho_n)
\]
by \eqref{eqn: conditional spatial mixing coefficient}. For $h\in\{\cos,\sin\}$, let $H=h(t(T_n-U_i))$. Since $H$ is $\mathcal G_{N_i^c}$-measurable and $|H|\leq1$, \eqref{eqn: alpha mixing conditional expectation bound} in Proposition~\ref{prop: Lemma 2.1 in Mcleish1975maximal} with $(p,r)=(2,\infty)$ gives
\[
\left(\e_{\bb}\!\left[\{\e_{\bb}(H\mid A_i)-\e_{\bb}H\}^2\right]\right)^{1/2}
\leq 2(\sqrt{2}+1)\bar\alpha_{\bb}(\rho_n)^{1/2}.
\]
On $\mathcal E_n$, \eqref{eqn: spatial conditional fourth moment bound} gives
$\var_{\bb}(A_i)\leq\e_{\bb}(A_i^2)\leq\{\e_{\bb}(A_i^4)\}^{1/2}\leq C$.
Since $\xi_i$ is $\sigma(A_i)$-measurable and $\e_{\bb}\xi_i=0$, the Cauchy--Schwarz inequality gives
\[
\begin{aligned}
|\e_{\bb}(\xi_i H)|
&=\left|\e_{\bb}\!\left[\xi_i\{\e_{\bb}(H\mid A_i)-\e_{\bb}H\}\right]\right|\\
&\leq \{\e_{\bb}(\xi_i^2)\}^{1/2}
       \left(\e_{\bb}\!\left[\{\e_{\bb}(H\mid A_i)-\e_{\bb}H\}^2\right]\right)^{1/2}\\
&\leq \frac{|b_i|\sqrt{\var_{\bb}(A_i)}}{\sqrt{V_n(\bb)}}\,
       2(\sqrt{2}+1)\bar\alpha_{\bb}(\rho_n)^{1/2}.
\end{aligned}
\]
The bound is uniform in $t$. At $\bB=\bb$, taking the real and imaginary parts in \eqref{eqn: spatial separated term centering} and summing gives
\begin{equation}
\begin{aligned}
\sup_t|F_n(t)|
&\leq\sum_i\sup_t\left(
  |\e_{\bb}\{\xi_i\cos(t(T_n-U_i))\}|
 +|\e_{\bb}\{\xi_i\sin(t(T_n-U_i))\}|\right)\\
&\leq C\bar\alpha_{\bb}(\rho_n)^{1/2}\sum_i |b_i|/\sqrt{V_n(\bb)}.
\end{aligned}
\label{eqn: spatial separated characteristic function bound}
\end{equation}
Using \eqref{eqn: spatial alpha mixing} and the definition of $\rho_n$ in Theorem~\ref{Thm: spatial dual validity}, followed by the Cauchy--Schwarz inequality, gives
\begin{equation}
\sup_t|F_n(t)|\leq C e^{-c_1\rho_n/2}\,\sqrt n\,\|\bB\|_2/\sqrt{V_n}
\leq C\sqrt n/(n+1)=o(1).
\label{eqn: spatial CLT distant terms}
\end{equation}
By \eqref{eqn: conditional score variance lower bound} in Lemma~\ref{lemma: conditional moment and norm event}, $\|\bB\|_2/\sqrt{V_n}\leq C_0/\sqrt{c_0}$ on $\mathcal E_n$. Substituting this bound and $c_1\rho_n/2=\log(n+1)$ gives the last inequality in \eqref{eqn: spatial CLT distant terms}.

By \eqref{eqn: local CLT remainder}, \eqref{eqn: spatial neighborhood and weight support}, and assumption~\ref{cond: spatial neighborhood rates} of Theorem~\ref{Thm: spatial dual validity}, $\sup_{|t|\leq t_0}|r_n(t)|=O(D_n^2m_n^3/\sqrt n)\allowbreak=o(1)$ on $\mathcal E_n$ for fixed $t_0>0$. Substituting this bound, \eqref{eqn: local CLT conditional mean error}, \eqref{eqn: local CLT conditional concentration}, and \eqref{eqn: spatial CLT distant terms} into \eqref{eqn: local characteristic function error decomposition} gives $\sup_{|t|\leq t_0}|\phi_n'(t)+t\phi_n(t)|=o(1)$ there. Integration and L\'evy's theorem as in \eqref{eqn: local CLT characteristic convergence}--\eqref{eqn: local conditional normal approximation} give Condition~\ref{cond: conditional score CLT}.
}

\subsubsection{Verification of Condition~\ref{cond: primitive variance comparison}}
\label{subsubsec: spatial variance comparison}

{
By assumption~\ref{cond: spatial weights} of Theorem~\ref{Thm: spatial dual validity}, $|1-\bW_{ij}|\leq C d_{ij}/h_n$. Equations~\eqref{eqn: spatial coordinate covariance decay} and \eqref{eqn: spatial exponential row sum}, symmetry, and $2|B_iB_j|\leq B_i^2+B_j^2$ give
\begin{equation}
n^{-1}\sum_{i,j}|1-\bW_{ij}|\,|B_iB_j\Sigma_{ij}|
\leq\frac{C\|\bB\|_2^2}{nh_n}\max_i\sum_j d_{ij}r_{ij}=o(1).
\label{eqn: spatial covariance weight matching}
\end{equation}
Since $h_n\to\infty$, \eqref{eqn: spatial covariance weight matching} verifies Condition~\ref{cond: primitive variance comparison}\ref{cond: variance covariance matching}.

Take $P_{ij}=A_iA_j$ and $a_{ij}=\bW_{ij}B_iB_j$. Assumption~\ref{cond: spatial weights} of Theorem~\ref{Thm: spatial dual validity} gives $0\leq\bW_{ij}=\bW_{ji}\leq1$. By \eqref{eqn: spatial neighborhood and weight support}, we have
\[
\begin{aligned}
\max_j\#\{i:a_{ij}\ne0\}
&=\max_i\#\{j:a_{ij}\ne0\}
\leq\max_i\#\{j:\bW_{ij}\ne0\}\leq D_n,\\
|a_{ij}|&=|\bW_{ij}B_iB_j|\leq|B_iB_j|\leq\|\bB\|_\infty^2.
\end{aligned}
\]
By \eqref{eqn: spatial product concentration bound} and assumption~\ref{cond: spatial neighborhood rates} of Theorem~\ref{Thm: spatial dual validity},
\begin{equation}
n^{-1}\e(|Q_n-\e(Q_n\mid\bB)|\mid\bB)
\leq CD_n^{3/2}m_n^2/\sqrt n=o(1)
\label{eqn: spatial variance comparison inputs}
\end{equation}
on $\mathcal E_n$. Since $\p(\mathcal E_n)\to1$, Markov's inequality gives
\begin{equation}
Q_n-\e(Q_n\mid\bB)=o_{\mathbb P}(n).
\label{eqn: spatial quadratic centering error}
\end{equation}
{
By \eqref{eqn: spatial covariance weight matching} and the triangle inequality,
\begin{equation}
\left|\sum_{i,j}(\bW_{ij}-1)B_iB_j\Sigma_{ij}\right|
\leq\sum_{i,j}|1-\bW_{ij}|\,|B_iB_j\Sigma_{ij}|=o_{\mathbb P}(n).
\label{eqn: spatial signed covariance error}
\end{equation}
With $\bmu=\e(\bA\mid\bB)$ and $[x]_-=-\min\{x,0\}$, assumption~\ref{cond: spatial conditional mean quadratic} of Theorem~\ref{Thm: spatial dual validity} gives
\begin{equation}
\bigl[(\bmu\odot\bB)\mt\bW(\bmu\odot\bB)\bigr]_-
=-\min\bigl\{(\bmu\odot\bB)\mt\bW(\bmu\odot\bB),0\bigr\}=o_{\mathbb P}(n).
\label{eqn: spatial mean quadratic negative part}
\end{equation}
Applying $[-(x+y)]_+\leq |x|+[y]_-$ to \eqref{eqn: reference quadratic conditional mean bias}, then using \eqref{eqn: spatial signed covariance error} and \eqref{eqn: spatial mean quadratic negative part}, gives
\begin{equation}
\begin{aligned}
(V_n-\e(Q_n\mid\bB))_+
&\leq \left|\sum_{i,j}(\bW_{ij}-1)B_iB_j\Sigma_{ij}\right|
+\bigl[(\bmu\odot\bB)\mt\bW(\bmu\odot\bB)\bigr]_-\\
&=o_{\mathbb P}(n).
\end{aligned}
\label{eqn: spatial conditional mean shortfall}
\end{equation}
If $V_n\geq c_0n$ and $\e(Q_n\mid\bB)<c_0n/2$, then $(V_n-\e(Q_n\mid\bB))_+>c_0n/2$. Hence \eqref{eqn: conditional score variance lower bound} in Lemma~\ref{lemma: conditional moment and norm event} and \eqref{eqn: spatial conditional mean shortfall} give
\[
\p\{\e(Q_n\mid\bB)<c_0n/2\}
\leq \p(V_n<c_0n)+\p\{(V_n-\e(Q_n\mid\bB))_+>c_0n/2\}=o(1).
\]
On $\{\e(Q_n\mid\bB)\geq c_0n/2\}$, which has probability $1-o(1)$, \eqref{eqn: spatial quadratic centering error} gives
\begin{equation}
\left|\frac{Q_n}{\e(Q_n\mid\bB)}-1\right|
\leq\frac{2|Q_n-\e(Q_n\mid\bB)|}{c_0n}=o_{\mathbb P}(1),
\label{eqn: spatial reference conditional mean concentration}
\end{equation}
which proves Condition~\ref{cond: primitive variance comparison}\ref{cond: reference quadratic form concentration}.
}
}

{
Equation~\eqref{eqn: spatial mean quadratic negative part} proves Condition~\ref{cond: primitive variance comparison}\ref{cond: relative mean quadratic negative part}.}

By $0\leq K\leq1$, $K(0)=1$, and \eqref{eqn: spatial neighborhood and weight support},
\begin{equation}
\max_i\bW_{ii}=1,\qquad \|\bW\|_{\mathrm{op}}\leq
\max_i\sum_j|\bW_{ij}|\leq D_n.
\label{eqn: spatial weight norm and diagonal}
\end{equation}
Let $S_i$ be one coordinate of $\bZ_i\widetilde X_{i,\perp}$ or $\bZ_i\widetilde\epsilon_{i,\perp}$. By \eqref{eqn: bY = bX beta + bZ bgamma + beps} and \eqref{eqn: tilde(X)perp and tilde(epsilon)perp}, $S_i$ is a function of $(Y_i,X_i,\bZ_i)$. By \eqref{eqn: cluster projection score moment}, $\e S_i^2\leq C$. Write $S_i=T_i+R_i$, where $T_i=S_i\mathbb I(|S_i|\leq\sqrt n)$. Since $|R_i|\leq S_i^2/\sqrt n$,
\begin{equation}
\e\left|n^{-1}\sum_i(R_i-\e R_i)\right|
\leq 2n^{-1}\sum_i\e|R_i|\leq C/\sqrt n.
\label{eqn: spatial projection score tail}
\end{equation}
By the Cauchy--Schwarz inequality, for $d_{ij}\leq\rho_n$ we have
\begin{equation}
|\cov(T_i,T_j)|
\leq \{\var(T_i)\var(T_j)\}^{1/2}
\leq (\e T_i^2\,\e T_j^2)^{1/2}\leq C.
\label{eqn: spatial nearby truncated score covariance}
\end{equation}
For $d_{ij}>\rho_n$, apply \eqref{eqn: alpha mixing conditional expectation bound} with $(p,r)=(1,\infty)$ under $\p$. Since $T_i$ is a function of $(Y_i,X_i,\bZ_i)$ and $\|T_i\|_{L_\infty}\leq\sqrt n$, the unconditional bound on $\bar\alpha$ in \eqref{eqn: spatial alpha mixing} gives
\begin{equation}
\begin{aligned}
|\cov(T_i,T_j)|
&\leq \|T_i\|_{L_\infty}\,\|\e(T_j\mid T_i)-\e T_j\|_{L_1}
\leq Cn\bar\alpha(d_{ij})\\
&\leq Cn e^{-c_1\rho_n}=Cn/(n+1)^2\leq C/n.
\end{aligned}
\label{eqn: spatial truncated score covariance}
\end{equation}
By \eqref{eqn: spatial neighborhood size}, at most $nD_n$ ordered pairs satisfy $d_{ij}\leq\rho_n$. There are at most $n^2$ ordered pairs with $d_{ij}>\rho_n$. Using \eqref{eqn: spatial nearby truncated score covariance} for the first sum and \eqref{eqn: spatial truncated score covariance} for the second gives
\begin{equation}
\begin{aligned}
\var\left(\frac{1}{n}\sum_i T_i\right)
&=\frac{1}{n^2}\sum_{i,j}\cov(T_i,T_j)\\
&\leq \frac{1}{n^2}\sum_{d_{ij}\leq\rho_n}|\cov(T_i,T_j)|
     +\frac{1}{n^2}\sum_{d_{ij}>\rho_n}|\cov(T_i,T_j)|\\
&\leq \frac{nD_n}{n^2}\,C+\frac{n^2}{n^2}\,\frac{C}{n}
 \leq \frac{2CD_n}{n},
\end{aligned}
\label{eqn: spatial truncated score variance}
\end{equation}
where $D_n\geq1$. Since $\sum_i\e S_i=0$ by \eqref{eqn: population OLS first-order conditions}, Markov's inequality in \eqref{eqn: spatial projection score tail} and Chebyshev's inequality in \eqref{eqn: spatial truncated score variance} give
\begin{equation}
\frac{1}{n}\sum_i S_i=O_{\mathbb P}\!\left(\sqrt{D_n/n}\right).
\label{eqn: spatial projection score average}
\end{equation}
Applying \eqref{eqn: spatial projection score average} to each of the $d$ coordinates in the OLS identities \eqref{eqn: hat(eta)} and \eqref{eqn: hat(zeta)}, Condition~\ref{cond: approximation general}\ref{cond: approximation Gram bound} gives
\begin{equation}
\max\{\|\widehat{\boldsymbol{\eta}}-\boldsymbol{\eta}\|_2,\|\widehat{\bzeta}-\bzeta\|_2\}
=O_{\mathbb P}(\sqrt{D_n/n}).
\label{eqn: spatial projection error rates}
\end{equation}
{
Equations~\eqref{eqn: general score expansion} and \eqref{eqn: spatial projection error rates} give $|\widehat S_n-S_n|=O_{\mathbb P}(D_n)$. Since $S_n=O_{\mathbb P}(\sqrt n)$ and $1\leq D_n\leq n$,
\begin{equation}
\frac{|\widehat S_n|}{n}
\leq \frac{|S_n|}{n}+\frac{|\widehat S_n-S_n|}{n}
=O_{\mathbb P}\!\left(n^{-1/2}+D_n/n\right)
=O_{\mathbb P}\!\left(\sqrt{D_n/n}\right).
\label{eqn: spatial feasible score rate}
\end{equation}
Substituting \eqref{eqn: spatial feasible score rate}, \eqref{eqn: spatial projection error rates}, and $\kappa_n\leq D_n$ from \eqref{eqn: spatial weight norm and diagonal} into \eqref{eqn: |Xperp dast epshat - Xperptilde dast epsperptilde| over rootn} in Lemma~\ref{lemma: |Xperp dast epshat - Xperptilde dast epsperptilde| over rootn} gives
\[
\frac{\kappa_n}{\sqrt n}\|\bX_\perp\odot\widehat{\bepsilon}-\bA\odot\bB\|_2
=O_{\mathbb P}(m_nD_n^{3/2}/\sqrt n)=\convPzero
\]
by assumption~\ref{cond: spatial neighborhood rates} of Theorem~\ref{Thm: spatial dual validity}. This verifies Condition~\ref{cond: primitive variance comparison}\ref{cond: feasible residual product rate}.
}

\subsubsection{Verification of Condition \ref{cond: joint approximation rate}}
\label{subsubsec: spatial approximation rates}

{
Section~\ref{subsubsec: spatial conditional CLT} gives
\[
S_n=O_{\mathbb P}(\sqrt n).
\]
Substituting this rate, \eqref{eqn: spatial projection error rates}, and $\kappa_n\leq D_n$ from \eqref{eqn: spatial weight norm and diagonal} and $D_n\geq1$ into \eqref{eqn: local projection product rate} and \eqref{eqn: local weighted projection error rates} verifies parts~\ref{cond: projection error product rate}--\ref{cond: operator norm alignment} of Condition~\ref{cond: joint approximation rate}. Equation~\eqref{eqn: spatial weight norm and diagonal} gives part~\ref{cond: variance diagonal bound}. {Section~\ref{subsubsec: spatial variance comparison} gives
\[
(V_n-\e(Q_n\mid\bB))_+=o_{\mathbb P}(n)
\quad\text{and}\quad
Q_n-\e(Q_n\mid\bB)=o_{\mathbb P}(n).
\]
The inequality in \eqref{eqn: local reference variance shortfall} therefore gives
\[
(V_n-Q_n)_+=o_{\mathbb P}(n).
\]
}By \eqref{eqn: conditional score variance lower bound} in Lemma~\ref{lemma: conditional moment and norm event},
\[
\p(Q_n\geq c_0n/2)=1-o(1),
\]
giving part~\ref{cond: approximation denominator bound}.
}

\subsection{Proof of Theorem \ref{Thm: AN of tnr}}
\label{subsec: proof of tols}

Take one observation per cluster. Independence across observations gives assumption~\ref{cond: (A,B) conditional indep clusters} of Theorem~\ref{Thm: AN of tLZ}. Since $L_n=1$, assumption~\ref{cond: approximation lzt} reduces to $m_n=o_n(\sqrt n)$ by Condition~\ref{cond: approximation general}\ref{cond: approximation upper norms}. Thus Theorem~\ref{Thm: AN of tLZ} applies to $\lzt$ with $\bW=\bI_n$.

For these weights, $Q_n=\sum_i B_i^2 A_i^2$. By assumption~\ref{cond: (A,B) homoskedasticity} of Theorem~\ref{Thm: AN of tnr},
\begin{equation}
\e(Q_n\mid\bB)=\sigma^2(\bB)\|\bB\|_2^2,\qquad
\e(\|\bA\|_2^2/n\mid\bB)=\sigma^2(\bB).
\label{eqn: non-robust conditional second moment identities}
\end{equation}
{Equations \eqref{eqn: cluster quadratic form mean} and \eqref{eqn: cluster quadratic form approximation} give
\[
Q_n-\e(Q_n\mid\bB)=o_{\mathbb P}(n).
\]}
The $A_i$ are independent given $\bB$ by the singleton case of Section~\ref{subsec: proofs of conclusion of AN of tLZ}. By Condition~\ref{cond: approximation general}\ref{cond: approximation conditional moments}, with probability $1-o(1)$,
\[
\var(\|\bA\|_2^2/n\mid\bB)=n^{-2}\sum_i\var(A_i^2\mid\bB)\leq C/n.
\]
{Hence \eqref{eqn: non-robust conditional second moment identities}, Chebyshev's inequality, and Condition~\ref{cond: approximation general}\ref{cond: approximation lower norms} give}
\begin{equation}
\frac{nQ_n}{\|\bA\|_2^2\|\bB\|_2^2}-1
=\frac{Q_n/\|\bB\|_2^2-\sigma^2(\bB)
       +\sigma^2(\bB)-\|\bA\|_2^2/n}{\|\bA\|_2^2/n}
=\convPzero .
\label{eqn: non-robust reference scaling}
\end{equation}

By \eqref{eqn: cluster projection error rates}, we have
\[
\max\{\|\widehat{\boldsymbol{\eta}}-\boldsymbol{\eta}\|_2,\|\widehat{\bzeta}-\bzeta\|_2\}
=O_{\mathbb P}(\sqrt{L_n/n})=O_{\mathbb P}(n^{-1/2}),
\]
since $L_n=1$. Equation~\eqref{eqn: cluster score rate by Chebyshev} gives $S_n=O_{\mathbb P}(\sqrt n)$. Thus \eqref{eqn: general score approximation} gives $\widehat S_n=S_n+O_{\mathbb P}(1)=O_{\mathbb P}(\sqrt n)$. By \eqref{eqn: |Xperp dast epshat - Xperptilde dast epsperptilde| over rootn} and Condition~\ref{cond: approximation general}\ref{cond: approximation lower norms},
\begin{equation}
\frac{\|\bX_\perp\|_2}{\|\widetilde{\bX}_\perp\|_2}
=1+O_{\mathbb P}(n^{-1/2}),\qquad
\frac{\|\widehat{\bepsilon}\|_2}{\|\widetilde{\bepsilon}_\perp\|_2}
=1+O_{\mathbb P}(n^{-1/2}).
\label{eqn: non-robust residual norm ratios}
\end{equation}
The two statistics have the same numerator in \eqref{eqn: FWL t_mathcalA = inner product over quadratic form} and \eqref{eqn: tOLS FWL}. Using $\widehat Q_n/Q_n=1+\convPzero$ from \eqref{eqn: general denominator approximation} for singleton clusters, \eqref{eqn: non-robust reference scaling}, and \eqref{eqn: non-robust residual norm ratios}, we obtain
\begin{equation}
\olst=\lzt\frac{\sqrt{n\widehat Q_n}}{\|\bX_\perp\|_2\|\widehat{\bepsilon}\|_2}
=\lzt\{1+\convPzero\}.
\label{eqn: non-robust singleton statistic difference}
\end{equation}
By \eqref{eqn: non-robust singleton statistic difference}, Theorem~\ref{Thm: AN of tLZ} at cutoffs $z_{\alpha/2}/(1+\varepsilon)$, followed by $\varepsilon\downarrow0$, gives validity. Under Condition~\ref{cond: (A,B) entry-wise zero mean}, Slutsky's theorem gives exactness.

\section{Auxiliary propositions}
\label{sec: useful propositions and lemmas}

\begin{proposition}[Equation (1.4) of \citet{bobkov2023refinements}]
For any independent mean-zero random
variables $V_1,\dots,V_n$ and $\delta_0 \in (0,1]$,
\beq
d_K
\lsk
\frac{\sum_{i=1}^n V_i}{\sqrt{\sum_{i=1}^n \e [V_i^2]}},
N(0,1)
\rsk
\leq
C
\frac{\sum_{i=1}^n \e [ |V_i|^{2+\delta_0}]}{ \lsk \sum_{i=1}^n \e [V_i^2] \rsk^{ 1 + \delta_0/2} },
\eeq
where $d_K$ denotes the Kolmogorov distance and $C$ is an absolute constant.
\label{prop: Bobkov refined BEB}
\end{proposition}

\begin{proposition}
[Lemma (2.1) in \citet{mcleish1975maximal}]
\label{prop: Lemma 2.1 in Mcleish1975maximal}
Suppose that $\mathcal{F}$ and $\mathcal{A}$ are two $\sigma$-fields.
Suppose that $X$ is a random variable measurable with respect to $\mathcal{A}$ and $1 \leq p \leq r \leq \infty$.
Then
\begin{equation}
\| \e (X | \mathcal{F}) - \e (X)  \|_{L_p}
\leq
2 (2^{1/p}+1)\{\alpha_{\p}(\mathcal{F},\mathcal{A})\}^{1/p-1/r}\|X\|_{L_r},
\label{eqn: alpha mixing conditional expectation bound}
\end{equation}
where $\alpha_{\p}(\mathcal{F},\mathcal{A})$ is as in Definition~\ref{def: mixing} and $\|\cdot\|_{L_q}$ denotes the $L_q(\p)$ norm for $q\geq 1$.
\end{proposition}

We use the Frisch--Waugh--Lovell theorem for a single regressor of interest \citep[Chapter~7, Theorem~7.1 and Lemmas~7.1--7.2]{Ding2024}.

\begin{proposition}
\label{prop: FWL Thm}
Suppose $\bM=[\bX,\bZ]$ has full column rank. Let $\widehat{\beta}$ be the coefficient of $\bX$ in the regression of $\bY$ on $\bM$, and let $\bX_\perp=\bX-\bZ\widehat{\boldsymbol{\eta}}$ be the residual from regressing $\bX$ on $\bZ$.
Then $\bX_\perp\mt\bX_\perp>0$ and
\begin{align}
\widehat{\beta}
&=(\bX_\perp\mt\bX_\perp)\inverse\bX_\perp\mt\bY,
\label{eqn: FWL single regressor coefficient}\\
(\bM\mt\bM)\inverse\bfe_1
&=(\bX_\perp\mt\bX_\perp)\inverse(1,-\widehat{\boldsymbol{\eta}}\mt)\mt,
\label{eqn: FWL inverse Gram first column}\\
\bP_M-\bP_Z&=\bP_{\bX_\perp}.
\label{eqn: FWL projection decomposition}
\end{align}
\end{proposition}

\begin{proposition}[Theorem~6.1.1 in \citet{horn2012matrix}]
Let $\bSigma=(\Sigma_{ij})_{i,j=1}^n \in \mathbb{ R}^{n\times n}$ be a symmetric matrix.
Then,
$
\|\bSigma\|_{\mathrm{op}}
\leq
\max_{1\leq i\leq n} \sum_{j=1}^n|\Sigma_{ij}|
$.
\label{prop: eigenvalue bound by row sums}
\end{proposition}

\end{document}